\documentclass[double]{article}
\usepackage{times}
\usepackage{algorithm}
\usepackage{algorithmic}
\usepackage{wrapfig}
\usepackage{verbatim}
\usepackage{amsmath}
\usepackage{graphicx}
\usepackage{subcaption}
\usepackage[active]{srcltx}
\usepackage{color}
\usepackage{lineno}
\usepackage{dirtytalk}
\usepackage{amsthm}
\usepackage{authblk}
\usepackage{listings}
\usepackage{tikz}
\usepackage{longtable}
\usepackage{float}
\usepackage[section]{placeins} 
\usetikzlibrary{shapes.geometric, arrows, arrows.meta, positioning, calc}

\usepackage{epsfig,graphicx,amsfonts}
\usepackage{amsmath,amsthm,amssymb}
\usepackage{xcolor}

\usepackage{adjustbox}
\usepackage{multirow}
\usepackage{setspace}
\usepackage{hyperref}
\usepackage{comment}

\long\def\comment #1\commentend{}

\begin{document}

\title{\Large Who Co-authors Intensively? Dyadic Lifecycle Patterns of Co-authorship Intensity}

\author{Amit Bengiat$^{1,*}$, Ariel Rosenfeld$^{1,x}$, Teddy Lazebnik$^{2,3,x}$\\
\(^1\) Department of Information Science and Applied Artificial Intelligence, Bar-Ilan University, Ramat Gan 5290002, Israel\\
\(^2\) Department of Information Science, University of Haifa, 199 Aba Khoushy Ave., Mount Carmel, Haifa 3498838, Israel\\
\(^3\) Department of Computing, School of Engineering, J\"onk\"oping University, P.O. Box 1026, SE-551 11 J\"onk\"oping, Sweden \\
\(^*\) Corresponding author: \url{amit.bengiat10@gmail.com}\\
\(^x\) These authors contributed equally. 
}

\date{ }

\maketitle

\begin{abstract}
\noindent
Academic collaboration is mostly studied through 
co-authored publications. For pairs of researchers (dyads), co-authorship
intensity is the share of the partners' co-authored output that they publish
together, and is commonly read as a property of their relationship, for
instance when weighting the ties of co-authorship networks. Yet intensity is
relative to the partners' evolving output, so high intensity may be reflected through different temporal patterns. In this work, we explore the prominent patterns in which intensity evolves over a dyad's lifetime, and the characteristics of researchers who form these intensive co-authorship relationships. Using a co-authorship network comprising nearly three million researchers and over 5.5 million dyads, we find three predominant patterns that share a common temporal shape characterized by an initial increase followed by a decline, but differ primarily in their baseline intensity levels. Intensive co-authorship is found to occur primarily between researchers with limited recorded academic experience and is more prevalent among researchers associated with smaller co-authorship teams. The partners' bibliometric characteristics and start year can fairly predict their dyad's lifecycle pattern (balanced accuracy of 0.75, three classes), whereas co-authorship intensity in the first year of co-authorship alone offers a strong predictor (0.85), which weakens as the prediction window extends. The results further highlight a pronounced decline in the prevalence of high-intensity dyads over recent decades.
\end{abstract}

\maketitle \thispagestyle{empty}
\pagestyle{plain}
\setcounter{page}{1}

\section{Introduction}
\label{sec:introduction}
Scientific research is increasingly carried out by teams
\cite{wuchty2007increasing,lariviere2015team}. Academic collaboration takes
many forms, such as joint grants, patents, student exchanges, and informal
advice, and only part of it results in co-authored publications
\cite{katz1997research,laudel2002what,kahn2018coauthorship}. Nevertheless, co-authorship is often considered to be a strong signal of academic collaboration; hence, it has been instrumental in studying various aspects of collaborative scientific activity such as production and persistence
\cite{glanzel2004analysing,lee2005impact,cugmas2016stability}. Co-authored publications record who worked with whom, and when, for
millions of researchers over decades, and they are the part of collaboration
through which researchers are typically credited and evaluated. 

Researchers' work is rarely evenly balanced across their co-authors.
Most pairs of co-authors publish together once or for a short period of time,
whereas a few co-authors publish for years, accounting for a large share of their individual body of work. The latter type is typically associated with higher productivity and
citation impact \cite{arnaboldi2016analysis,abbasi2011identifying}. Indeed, dyadic co-authorship has been argued to be a particularly
effective way of generating new scientific ideas \cite{yanai2024takes}. The share of two researchers' co-authored output 
is often referred to as the \textit{intensity} of their co-authorship
\cite{salton1983introduction,luukkonen1993measurement}. Specifically, intensity is high when the
dyad's co-authored publications make up a large share of the work of both partners,
and low when they make up a small share thereof. 
Co-authorship intensity is commonly treated as a property of the relationship between partners and is used, for instance, to weight the ties of co-authorship networks \cite{barrat2004architecture,liu2005coauthorship}. Yet, intensity depends not only on the partners' co-authorship activity but also on their respective publication output, which typically grows over their careers \cite{way2017misleading}. The first co-authored publication between a novice researcher and an established researcher may constitute all of the novice's output yet only a small fraction of the established researcher's. Years later, the two may continue to publish together at the same annual frequency, while their co-authored publications account for a diminishing share of the novice's growing body of work. Thus, co-authorship intensity may decline even when the frequency of co-authorship remains unchanged. Conversely, some co-authorship relationships may retain high intensity over extended periods, remaining central to the partners' co-authorship activity. Understanding the distinction between the persistence of a collaboration and the evolution of its intensity is particularly relevant to stakeholders such as funding agencies and research institutions that seek to foster new collaborations, for example, through bi-national funding schemes \cite{bengiat2025binational}. For these stakeholders, an important question is not merely whether a supported collaboration persists, but also whether, and for how long, it remains a substantial component of the partners' research activity. Similarly, as teams grow and researchers co-author with more partners \cite{leahey2016sole}, intensive co-authorship may also have become infrequent altogether, so that the same intensity score may carry a different meaning in different periods and contexts.

Previous studies have compared normalized measures of tie strength across co-authorship networks and examined how the number of co-authored publications between pairs of researchers evolves over time \cite{chinchilla2021empirical,wang2020early}. However, to the best of our knowledge, little attention has been devoted to how the relative contribution of these publications to the partners' co-authored output evolves over the lifecycle of their co-authorship relationship. It thus remains unclear whether high co-authorship intensity is a lasting characteristic of particular co-authorship relationships or a transient feature associated with the career stages and co-authorship practices of the partners. Addressing this question poses two methodological challenges. First, measuring co-authorship intensity requires a comprehensive account of each partner's co-authored output over time, whereas co-authorship networks often capture only the subset of a researcher's co-authorship relationships that falls within the boundaries of the network under investigation. Second, given the expected scarcity of sustained, intensive co-authorship relationships, identifying characteristic lifecycle trajectories requires a sufficiently large population of co-author dyads observed over extended periods.

In this study, we investigate the formation and lifecycle of intensive co-authorship relationships. Drawing on a large-scale longitudinal co-authorship network, we examine how co-authorship intensity evolves from the onset of a co-authorship relationship and identify characteristic trajectories of intensity among sustained co-authorship relationships. We further investigate whether intensive co-authorship relationships are more likely to emerge under particular career circumstances, considering the partners' prior publication activity, academic age, and co-authorship practices, and whether their prevalence has changed over time. In doing so, we seek to characterize not merely the persistence of co-authorship relationships, but the extent to which they remain central to the partners' collaborative scientific activity throughout their lifetime.

The remainder of this article is organized as follows.
Section~\ref{sec:rw} reviews related work. Section~\ref{sec:methods}
describes the data and methods. Section~\ref{sec:experiments_results}
presents the results, and Section~\ref{sec:discussion} discusses their
implications and the study's limitations.

\section{Related Work}
\label{sec:rw}

In this section, we first review how co-authorship intensity is commonly measured, then turn to studies that follow co-authorship over time, and finally consider how the partners' characteristics relate to their co-authorship. 

\subsection{Measuring co-authorship intensity}
\label{sec:rw_measure}
In co-authorship networks, the strength of a tie is commonly measured through the
volume of co-authored publications. Newman~\cite{newman2001scientific} weighted each co-authored publication by the
inverse of the number of its co-authors minus one, so that every publication
carries the same total weight, a scheme that has been argued to be
preferable to full counting for the construction of bibliometric networks
\cite{perianes2016constructing}. As the accumulated weight grows with the
partners' productivity, it is commonly normalized by their total output.
Salton's cosine, which divides the joint weight by the geometric mean of the
two totals, has been recommended over the Jaccard index and Pearson's
correlation for the normalization of co-occurrence data
\cite{leydesdorff2008normalization}. The probabilistic association strength,
which divides it by the product of the two totals, has been argued to
correct well for differences in size \cite{vaneck2009normalize}.
Comparing such normalizations on co-authorship networks, Matveeva et al.~\cite{matveeva2023scientific}
and Bouabid~\cite{bouabid2024empirical} found that the choice among them changes the resulting picture of co-authorship. In these studies, a normalized weight describes the
structure of a network over a given period rather than the course of a single
dyad's co-authorship. In this work, we adopt Newman's weighting and Salton's cosine, the normalization recommended for co-occurrence data \cite{leydesdorff2008normalization}, and follow the resulting intensity of each dyad over time.

\subsection{Co-authorship over time}
\label{sec:rw_time}
Temporal analyses of co-authorship networks have characterized the evolving
network through its unweighted connectivity or raw co-authorship counts
\cite{barabasi2002evolution,sarigol2014predicting}. At the dyadic level, Dahlander and McFarland~\cite{dahlander2013ties} found that the factors associated with whether two researchers begin to co-author differ from those associated with whether their co-authorship persists. Bu et al.\ measured the persistence \cite{bu2018persistent} and the stability
\cite{bu2018stability} of co-authorship ties as continuous quantities, and
found that partners who differed in academic age or impact measures benefited more
from persistent co-authorship. Petersen~\cite{petersen2015quantifying} followed the yearly number of co-authored publications of each pair of researchers from their first co-authored publication,
and found that it decays roughly exponentially in typical dyads and far more
slowly in the strongest ones. Brand\~ao et al.~\cite{brandao2017tie} followed the strength of
co-authorship ties over the years and found that most ties, even strong ones,
eventually perish. Similarly, Rosenfeld and Maksimov have grouped longitudinal co-authorship behavior between computer scientists and their doctoral advisors after graduation \cite{rosenfeld2022should}. Closely related approaches were also adopted in a study of the co-authorship of doctoral students and their mentors before and after graduation \cite{cugmas2024longitudinal}, and in a study of the rate at which scholars publish alone over their careers \cite{lazebnik2025lonewolf}. 
Common to these studies is the temporal analysis of co-authored publications or the persistence of the co-authorship activity, i.e., whether and for how long the partners keep publishing together, or the analysis of the co-authorship behavior of particular relationships, chiefly doctoral supervision. Here, we focus on the co-authorship \textit{intensity} and its temporal patterns using a large number of dyads observed from their first co-authored publication onward. Methodologically, our analysis relies on established temporal data analytics tools, including temporal clustering, as is common in prior literature. 

\subsection{Partners' characteristics and co-authorship}
\label{sec:rw_who}
The choice of partners has been studied mostly through the number and
composition of a researcher's co-authors. Co-authorship patterns vary
systematically with academic age \cite{wang2017scientific} and rank
\cite{abramo2014variation}. Beyond each partner's own characteristics, the relation between the partners seems to matter as well, at least for the junior partner's later career. For instance, early co-authorship with highly cited scientists partially predicts later success \cite{li2019early}. Similar studies describe with whom researchers should or are expected to co-author and what results from such co-authorship \cite{sekara2018chaperone,amjad2017standing,qi2017standing}. Whether the partners' characteristics, individually and relative to each other, can adequately predict the intensity of their co-authorship and its course has, to our knowledge, yet to be systematically explored.

\section{Methods and Materials}
\label{sec:methods}

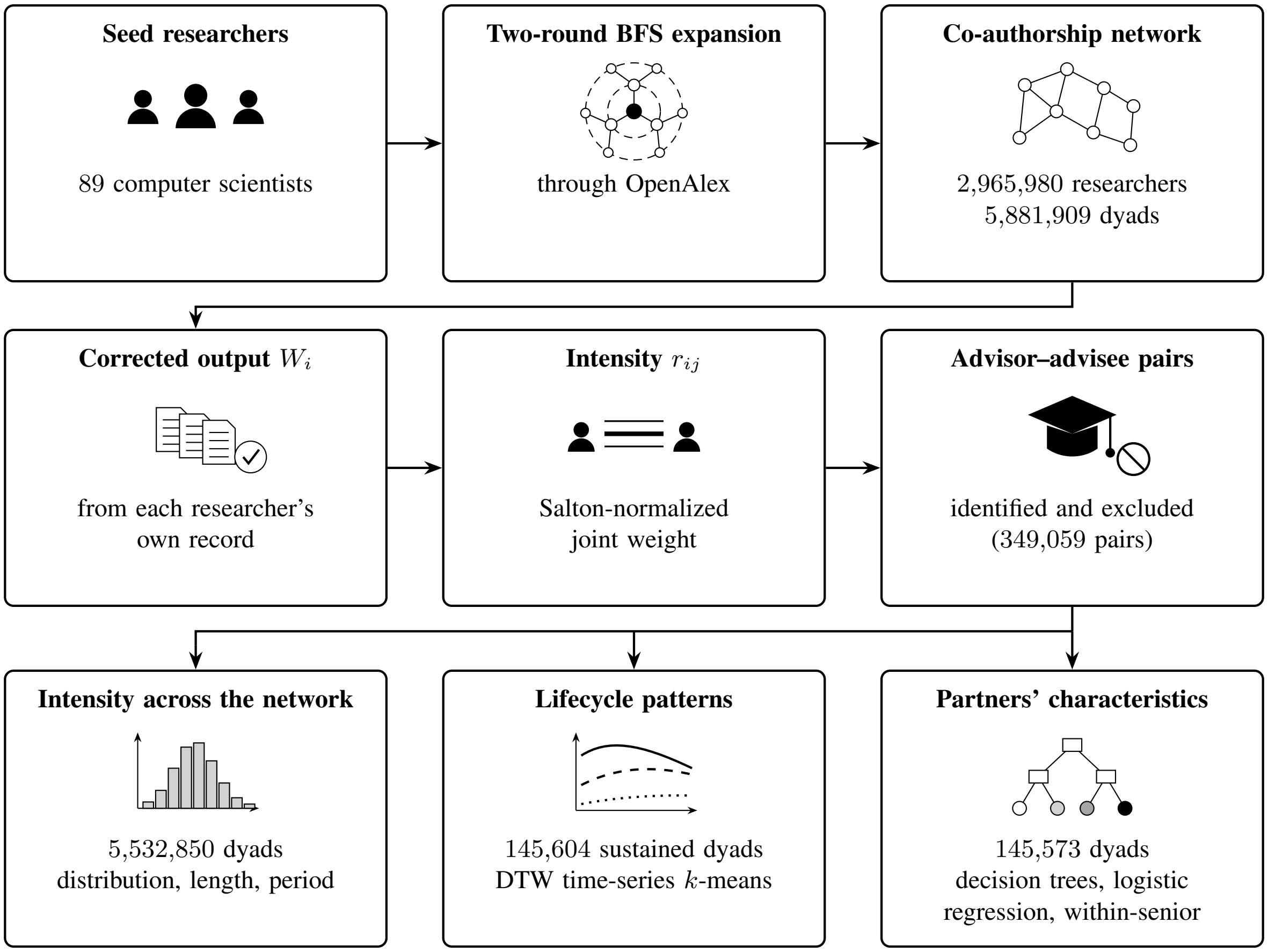
\begin{figure}[!htbp]
\centering
\tikzset{
  person/.pic={\fill (0,0.27) circle (0.095);
    \fill (-0.165,0) arc (180:0:0.165) -- cycle;},
  ic seed/.pic={\pic[scale=1.15] at (-0.5,-0.12) {person}; \pic[scale=1.15] at (0.5,-0.12) {person};
    \pic[scale=1.5] at (0,-0.16) {person};},
  ic bfs/.pic={\draw[densely dashed] (0,0) circle (0.25); \draw[densely dashed] (0,0) circle (0.46);
    \foreach \a in {90,210,330} {\draw (0,0) -- (\a:0.25);
      \foreach \b in {-28,28} \draw (\a:0.25) -- (\a+\b:0.46);}
    \fill (0,0) circle (0.075);
    \foreach \a in {90,210,330} {\filldraw[fill=white] (\a:0.25) circle (0.055);
      \foreach \b in {-28,28} \filldraw[fill=white] (\a+\b:0.46) circle (0.045);}},
  ic net/.pic={\coordinate (na) at (-0.45,0.25); \coordinate (nb) at (-0.05,0.4); \coordinate (nc) at (-0.15,0);
    \coordinate (nd) at (0.3,0.22); \coordinate (ne) at (0.2,-0.2); \coordinate (nf) at (0.58,0.05);
    \coordinate (ng) at (0.55,-0.32); \coordinate (nh) at (-0.5,-0.25);
    \draw (na) -- (nb) -- (nc) -- (na) -- (nh) -- (nc) -- (ne) -- (nd) -- (nb) (nd) -- (nf) -- (ng) -- (ne);
    \foreach \n in {na,nb,nc,nd,ne,nf,ng,nh} \filldraw[fill=white] (\n) circle (0.06);},
  ic doc/.pic={\filldraw[fill=white] (-0.2,-0.27) -- (-0.2,0.27) -- (0.1,0.27) -- (0.2,0.17) -- (0.2,-0.27) -- cycle;
    \foreach \y in {0.12,0.02,-0.08,-0.18} \draw[line width=0.4pt] (-0.12,\y) -- (0.12,\y);},
  ic output/.pic={\pic at (-0.22,0.06) {ic doc}; \pic at (0,0) {ic doc}; \pic at (0.22,-0.06) {ic doc};
    \filldraw[fill=white] (0.52,-0.2) circle (0.15); \draw[thick] (0.45,-0.2) -- (0.5,-0.26) -- (0.6,-0.13);},
  ic intensity/.pic={\pic at (-0.5,-0.15) {person}; \pic at (0.5,-0.15) {person};
    \draw[line width=1.6pt] (-0.28,0.02) -- (0.28,0.02);
    \draw[line width=0.6pt] (-0.28,0.14) -- (0.28,0.14); \draw[line width=0.6pt] (-0.28,-0.1) -- (0.28,-0.1);},
  ic advisor/.pic={\fill (-0.42,0.2) -- (0,0.38) -- (0.42,0.2) -- (0,0.02) -- cycle;
    \fill (-0.24,0.1) -- (-0.24,-0.12) .. controls (-0.1,-0.22) and (0.1,-0.22) .. (0.24,-0.12) -- (0.24,0.1) -- (0,0.02) -- cycle;
    \draw[thick] (0.36,0.18) -- (0.36,-0.12); \fill (0.36,-0.16) circle (0.045);
    \filldraw[fill=white, thick] (0.58,-0.22) circle (0.15); \draw[thick] (0.475,-0.115) -- (0.685,-0.325);},
  ic rq1/.pic={\draw[-{Stealth[length=1.2mm]}] (-0.55,-0.3) -- (0.6,-0.3); \draw[-{Stealth[length=1.2mm]}] (-0.55,-0.3) -- (-0.55,0.42);
    \foreach \x/\h in {-0.45/0.06,-0.33/0.17,-0.21/0.38,-0.09/0.58,0.03/0.62,0.15/0.45,0.27/0.24,0.39/0.1,0.51/0.04}
      \filldraw[fill=gray!35, line width=0.4pt] (\x-0.05,-0.3) rectangle (\x+0.05,-0.3+\h);},
  ic rq2/.pic={\draw[-{Stealth[length=1.2mm]}] (-0.55,-0.32) -- (0.6,-0.32); \draw[-{Stealth[length=1.2mm]}] (-0.55,-0.32) -- (-0.55,0.42);
    \draw[thick] (-0.5,0.2) .. controls (-0.25,0.36) and (0.05,0.32) .. (0.55,0.08);
    \draw[thick, dashed] (-0.5,-0.08) .. controls (-0.15,0.1) and (0.2,0.1) .. (0.55,0.02);
    \draw[thick, dotted] (-0.5,-0.26) .. controls (-0.2,-0.2) and (0.2,-0.17) .. (0.55,-0.18);},
  ic rq3/.pic={\draw (0,0.3) -- (-0.32,0) (0,0.3) -- (0.32,0) (-0.32,0) -- (-0.5,-0.3) (-0.32,0) -- (-0.14,-0.3)
      (0.32,0) -- (0.14,-0.3) (0.32,0) -- (0.5,-0.3);
    \foreach \p in {(0,0.3),(-0.32,0),(0.32,0)} \filldraw[fill=white] \p ++(-0.09,-0.06) rectangle ++(0.18,0.12);
    \foreach \x/\c in {-0.5/white,-0.14/gray!35,0.14/gray!70,0.5/black} \filldraw[fill=\c] (\x,-0.3) circle (0.065);},
  stage/.style={rectangle, rounded corners=3pt, draw=black, thick, fill=white,
    minimum width=4.7cm, minimum height=3.4cm, inner sep=0pt},
  lab/.style={align=center, font=\small, anchor=north, text width=4.5cm},
  arr/.style={-{Stealth[length=2.2mm]}, thick}}
\newcommand{\stage}[5]{%
\node[stage] (#1) at (#2) {};
\node[lab] at ($(#1.north)+(0,-0.12)$) {\textbf{#4}};
\pic[scale=1.3] at ($(#1.north)+(0,-1.32)$) {#3};
\node[lab] at ($(#1.north)+(0,-1.97)$) {#5};}
\begin{tikzpicture}
\stage{seed}{0,0}{ic seed}{Seed researchers}{$89$ computer scientists}
\stage{bfs}{5.4,0}{ic bfs}{Two-round BFS expansion}{through OpenAlex}
\stage{net}{10.8,0}{ic net}{Co-authorship network}{$2{,}965{,}980$ researchers\\$5{,}881{,}909$ dyads}
\stage{w}{0,-4.0}{ic output}{Corrected output $W_i$}{from each researcher's\\own record}
\stage{r}{5.4,-4.0}{ic intensity}{Intensity $r_{ij}$}{Salton-normalized\\joint weight}
\stage{adv}{10.8,-4.0}{ic advisor}{Advisor--advisee pairs}{identified and excluded\\($349{,}059$ pairs)}
\stage{rq1}{0,-8.2}{ic rq1}{Intensity across the network}{$5{,}532{,}850$ dyads\\distribution, length, period}
\stage{rq2}{5.4,-8.2}{ic rq2}{Lifecycle patterns}{$145{,}604$ sustained dyads\\DTW time-series $k$-means}
\stage{rq3}{10.8,-8.2}{ic rq3}{Partners' characteristics}{$145{,}573$ dyads\\decision trees, logistic\\regression, within-senior}
  \draw[arr] (seed) -- (bfs);
  \draw[arr] (bfs) -- (net);
  \draw[arr] (net.south) -- ++(0,-0.3) -| (w.north);
  \draw[arr] (w) -- (r);
  \draw[arr] (r) -- (adv);
  \draw[thick] (adv.south) -- ++(0,-0.3) coordinate (b3);
  \draw[thick] (b3) -| ($(rq1.north)+(0,0.3)$) coordinate (b1);
  \draw[arr] (b1) -- (rq1.north);
  \draw[arr] (b3 -| rq2.north) -- (rq2.north);
  \draw[arr] (b3) -- (rq3.north);
\end{tikzpicture}
\caption{Schematic view of the study design.}
\label{fig:pipeline}
\end{figure}

In this study, we followed a five-step methodological process. First, we constructed a co-authorship network from OpenAlex. Second, we defined the co-authorship intensity of each dyad. Third, we measured each partner's co-authored output. Fourth, we excluded advisor--advisee pairs. Finally, we analyzed the intensity across the network, its lifecycle patterns, and their relation to the partners' characteristics. Figure~\ref{fig:pipeline} presents a schematic view of the study design. 

\subsection{Data collection}
\label{sec:data_collection}


In order to construct a co-authorship network, we use snowball sampling, i.e., a breadth-first expansion from a set of seed researchers along the co-authorship ties \cite{goodman1961snowball}. Specifically, we build on the dataset produced by Zargari et al.~\cite{zargari2023online}, who mapped the personal webpages of $359$ researchers in biology, psychology, computer science, and philosophy, and which has previously served as a seed set for co-authorship-based research (e.g., \cite{alexi2024scientometrics}). From this dataset, we extracted the $101$ computer scientists and manually matched them to their OpenAlex author record. The $89$ researchers for whom a manually verified matching record was found serve as the seed researchers for the co-authorship network construction. Indeed, examining these researchers'  \textit{CS-relevance score}, (the strength of the association that OpenAlex assigns between a researcher and the research concept \textit{Computer science}, ranging between 0 and 100), exceeds $90$ for $74$ of them (median $98.8$, minimum $76.8$).

Starting from these $89$ seed computer scientists as nodes, we apply a two-round breadth-first search (BFS)
expansion, where we retrieved all co-authors of every seed researcher, and all co-authors of their co-authors. These researchers are introduced to the network, and their extracted publication lists inform their node representations and the edges within the co-authorship network such that an edge represents all jointly co-authored publications between a pair of researchers \cite{newman2001structure}. The round in which a researcher first enters the
network is its \textit{BFS depth}, $d(v) \in \{0, 1, 2\}$. By definition, the network does not account for the full set of co-authors associated with BFS depth-2 researchers.
The resulting network is an undirected graph stored in a graph-based
database \cite{neo4j}, whose vertices are researchers, identified by their
OpenAlex author IDs, and whose edges $\{i,j\}$ connect two researchers who
have co-authored at least one publication \cite{newman2001structure}. Each
edge stores the pair's co-authored set of publications, $\mathcal{P}_{ij}$, each with its year of publication
$t_k$ and the number of co-authors listed in its byline $n_k$. 

The network is naturally not limited to computer science. Indeed, depth-2 researchers, i.e., the co-authors of the seed researchers' co-authors who make up $99.2\%$ of the network, show modest CS-relevance scores (median of $39.7$, minimum of $0$) compared to depth-1 researchers (median $94.9$, minimum of $0$).  We therefore use the CS-relevance scores as a feature of our analyses (Section~\ref{sec:rq3_methods}), and repeat the analysis within quartiles of the partners' scores and among the dyads of researchers with high computer science scores alone for robustness (Section~\ref{sec:results_robustness}).


To characterize the researchers' primary fields beyond the seed computer scientists, we retrieved the research topics listed in each researcher's OpenAlex record. OpenAlex does not assign a researcher to a single field. Instead, it lists the topics on which the researcher has published most, each with the number of the researcher's publications on it and each mapped to one of $26$ fields and four domains \cite{priem2022openalex}. We assign each researcher the field and the domain of their most frequent topic. A field was successfully assigned to $90.9\%$ of the researchers, whereas the remaining researchers had no topics in OpenAlex or incomplete data. Of these researchers, $51.1\%$ were assigned to the physical sciences, $24.3\%$ to the health sciences, $16.4\%$ to the life sciences, and $8.2\%$ to the social sciences. The largest fields are medicine ($22.6\%$), engineering ($14.8\%$), and computer science ($14.3\%$). 


A \textit{dyad} in the network is a pair of researchers with at least one co-authored publication (i.e., with a connecting edge), and its \textit{active years} are the calendar years, consecutive or not, in which the partners have at least one co-authored publication. A dyad with at least five active years is deemed \textit{sustained}. The CS-relevance score of every researcher serves as a static indicator of their disciplinary orientation. Table~\ref{tab:data_overview} summarizes the
data and the samples used in each analysis.
All data were retrieved in May 2025.

\begin{table}[!htbp]
\centering
\small
\caption{Overview of the data used in the study.}
\label{tab:data_overview}
\begin{tabular}{lcl}
\hline
\textbf{Sample} & $\boldsymbol{n}$ & \textbf{Remarks} \\
\hline
Researchers                                          & 2{,}965{,}980 & \\
\quad seed researchers (BFS depth 0)                 & 89 & \\
\quad added in the first round (depth 1)             & 24{,}419 & \\
\quad added in the second round (depth 2)            & 2{,}941{,}472 & \\
Co-authorship edges                                  & $\approx$ 6.18M & \\
Dyads with a dated co-authored publication                 & 5{,}881{,}909 & \\
\quad identified as advisor--advisee pairs           & 349{,}059 & excluded from all analyses \\
Remaining dyads                                      & 5{,}532{,}850 & \begin{tabular}[t]{@{}l@{}}Intensity across the network:\\ career-wide intensity\end{tabular} \\
\quad began 1950--2024                              & 5{,}390{,}910 & \begin{tabular}[t]{@{}l@{}}Intensity across the network:\\ initial intensity\end{tabular} \\
\quad with at least 5 / 8 / 10 active years          & 145{,}604 / 42{,}310 / 21{,}434 & Lifecycle patterns: clusters \\
\quad\quad $\tau = 5$, began 1950 onward            & 145{,}573 & Partners' characteristics \\
\quad began 1950--2020 with $\geq 3$ active years \\\quad among their first five years & 309{,}092 & \begin{tabular}[t]{@{}l@{}}Lifecycle patterns:\\ start period\end{tabular} \\
\hline
\end{tabular}
\end{table}

\subsection{Co-authorship intensity}
\label{sec:metrics}

Following Newman~\cite{newman2001scientific}, each co-authored publication
$p^{(k)}_{ij} \in \mathcal{P}_{ij}$ contributes a weight of $1/(n_k - 1)$
to the dyad of $i$ and $j$, so that a two-author publication
contributes a full unit. The joint weight of
the dyad is
\begin{equation}
  w_{ij} \;=\; \sum_{k \,:\, p^{(k)}_{ij} \in \mathcal{P}_{ij}} \frac{1}{n_k - 1},
  \label{eq:newman_weight}
\end{equation}
and its intensity is the Salton (cosine) measure,
\begin{equation}
  r_{ij} \;=\; \frac{w_{ij}}{\sqrt{W_i \cdot W_j}},
  \label{eq:salton}
\end{equation}
where \(W_i \;=\; \sum_{j' \neq i} w_{ij'}\) is researcher $i$'s total co-authored output. Since every co-authored
publication contributes a total weight of one, $W_i$ equals the number of
$i$'s co-authored publications when all of their co-authors are observed. As this is not the case for most researchers in the network, we measure $W_i$ from each researcher's own publication record.
Intensity ranges from $0$ to $1$. 


To track intensity over time, we compute the \textit{cumulative intensity}. For year $t$,
\begin{equation}
  r_{ij}(\leq t) \;=\; \frac{w_{ij}(\leq t)}{\sqrt{W_i(\leq t) \cdot W_j(\leq t)}},
  \label{eq:cumulative}
\end{equation}
where $w_{ij}(\leq t)$ and $W_i(\leq t)$ are computed over the
publications up to and including year $t$. Because this series changes in
discrete steps whenever a new publication by either partner enters the
record, we smooth it exponentially \cite{brown1959statistical,
holt2004forecasting, gardner1985exponential},
\begin{equation}
  \tilde{r}_{ij}(t) \;=\; \alpha\, r_{ij}(\leq t) \;+\; (1-\alpha)\, \tilde{r}_{ij}(t-1),
  \label{eq:exp_smoothing}
\end{equation}
with $\alpha = 0.3$ in the main analysis (for robustness, alternative values are explored in the Appendix, providing roughly the same downstream outcomes). 

Finally, we summarize each dyad by two values. The \textit{initial intensity}, $r_{ij}(0) = r_{ij}(\leq t_0^{ij})$, is the intensity at the end of the dyad's \textit{start year}, $t_0^{ij}$, i.e., the year of its first co-authored publication. The \textit{career-wide intensity} is Eq.~\eqref{eq:salton} over the partners' entire publication histories up to the last year of the data, $Y_{\max} = 2025$.
\subsection{Measuring co-authored output under partial network coverage}
\label{sec:w_correction}

Summed over the network's edges, $W_i$ includes only the co-authors of $i$ who are themselves part of $G$. For depth-2 researchers, this \textit{in-graph} output omits all their co-authors outside the network and amounts, in a sample of dyads, to a median of only $6.5\%$ of the co-authored publications in their records. Such missing nodes are known to distort the measured properties of a network \cite{kossinets2006effects,lee2006statistical}; here, they would inflate the intensity of the dyads of depth-2 researchers and make it depend on the round of the expansion in which a researcher entered the network (as quantified in Appendix~\ref{app:w_correction}). We therefore measure the co-authored output of every researcher, at every BFS depth, from their own publication record rather than from the network.

These records contain duplicated entries and entries that are not publications, and they miss part of a researcher's publications \cite{alperin2024analysis}. We count duplicated entries once and leave out entries that are not publications, such as datasets and errata. To account for the missing publications, we checked, for a sample of researchers, which of the co-authored publications stored on their edges appear in their own record. Each co-authored publication is then counted with the inverse of the share found for its publication period and for the researcher's BFS depth, i.e., with a weight between $1.15$ and $1.82$ (Appendix~\ref{app:w_correction} details the estimation of these weights and their validation). We refer to the result as the \textit{corrected co-authored output} and use it in all the analyses. The partners' other bibliometric characteristics (Section~\ref{sec:rq3_methods}) are computed from the same cleaned records. The joint weight $w_{ij}$ needs no such correction, as it is taken directly from the co-authored publications stored on the edge. The in-graph output and the corrected output without the completeness weights are used only in robustness checks (Section~\ref{sec:results_robustness}).

\subsection{Advisor--advisee pairs}
\label{sec:advisor}
We exclude dyads whose co-authorship patterns are indicative of supervisory relationships, as their formation, intensity, and subsequent evolution may be shaped by the inherent asymmetry between supervisors and their students rather than by the dynamics of co-authorship relationships between independent researchers \cite{rosenfeld2022should,cugmas2024longitudinal}. We use the empirically tested two-stage method of Wang et al.~\cite{wang2010mining}, which offers a simple and efficient publication-based algorithm to single out likely supervision relationships. 
We validate the algorithm's applicability to our data using the established advisor--advisee pairs of the MENTORSHIP
dataset \cite{ke2022mentorship} (the identification and its validation are detailed in Appendix~\ref{app:rob_advisor}). 

\subsection{Analytical approach}
\label{sec:analysis}
We examine co-authorship intensity through three analyses. We first
describe how intensity is distributed across all dyads in the network and how it has changed over the decades. We then examine whether sustained dyads follow
any characteristic lifecycle patterns, and whether these patterns differ in
their baseline levels or in their course. Finally, we relate the patterns to the
career stage of the two partners immediately before the dyad's first co-authored publication.

For quality control, analyses considering a dyad's start year use only dyads who first co-authored between 1950 and 2024, since the records before 1950 are sparse and seem to be partly misdated and the year 2025 is incomplete in our data snapshot. Furthermore, the lifecycle analysis is applied to sustained dyads only to avoid biasing the outcomes towards the significantly more prevalent short-lived co-authorship relationship such as a single co-authored publication alone. 
All analyses were implemented using the Python programming language
\cite{vanrossum1995python}, and statistical significance was set at $p < 0.05$.

\subsubsection{Intensity across the network}
\label{sec:rq1_methods}

We compare the initial intensity across start years, and describe the distribution of the career-wide intensity across all the dyads on a logarithmic scale, fitting a Gaussian distribution to $\log_{10} r_{ij}$ and reporting the coefficient of determination $R^2$ of the fit over $45$ equal-width bins.

\subsubsection{Lifecycle patterns}
\label{sec:lifecycle_clustering}

The \textit{lifecycle trajectory} of a dyad is its smoothed cumulative
intensity, $\tilde{r}_{ij}(a)$, in each \textit{relationship year}, $a = t - t_0^{ij}$, i.e., the number of calendar years that have passed since the dyad's start year, starting at $\tilde{r}_{ij}(0) = r_{ij}(0)$. Note that relationship years count every calendar year since the start year, whereas active years count only those with a co-authored publication. For example, a dyad with co-authored publications in 2010, 2011, and 2015 has three active years, and 2015 is its relationship year $5$. We cluster
the trajectories of the sustained dyads, i.e., those with at least
$\tau = 5$ active years (Appendix~\ref{app:tau} repeats the analysis with $\tau \in \{8, 10\}$ for robustness). If one partner stops publishing altogether, $w_{ij}$ is frozen while the other partner's output keeps growing. Following the common operationalization of leaving science as ceasing to publish \cite{milojevic2018changing}, we consider a researcher \textit{retired} if no publication by them is observed for at least three consecutive years up to $Y_{\max}$. Each trajectory ends at relationship year $15$, at the last year of the data, or at the year of the last publication of a retired partner, whichever comes first, and dyads whose trajectory is shorter than three years are excluded. A trajectory that reaches relationship year $15$ is referred to as \textit{complete}. Aligned with prior
temporal analyses in our context (reviewed in Section~\ref{sec:rw_time}), we use time-series
$k$-means \cite{aghabozorgi2015time} with Dynamic Time Warping (DTW) \cite{sakoe1978dynamic} as the distance between trajectories, where the center of each cluster is the trajectory that minimizes the sum of the squared DTW distances to the cluster's members \cite{petitjean2011global,tavenard2020tslearn}. We select the number of clusters using the elbow method \cite{bholowalia2014ebk} (Appendix~\ref{app:elbow} describes the criterion and inertia curves). As reported in Section~\ref{sec:lifecycle_results}, this procedure yields three clusters. We refer to them as the \textit{lifecycle patterns} and name them after their level: \textit{low-intensity} (LI), \textit{moderate-intensity} (MI), and \textit{high-intensity} (HI).

\paragraph{Level and shape.}
\label{sec:lifecycle_level_shape}
To assess whether the clusters differ in the level or in the shape of their
trajectories, we use the dyads with complete trajectories and
write the logarithm of their smoothed intensity as
\begin{equation}
  \log \tilde{r}_{ij}(a) \;=\; \mu \;+\; \lambda_{ij} \;+\; \gamma_a \;+\; \epsilon_{ij}(a),
  \label{eq:level_shape}
\end{equation}
where $\mu$ is the grand mean, $\lambda_{ij}$ the deviation of the dyad's
mean from it (its \textit{level}), $\gamma_a$ the average course of all dyads over the relationship years (the \textit{common course}), and $\epsilon_{ij}(a)$ the dyad's deviation from this course (its \textit{shape}). Splitting the level and the shape each into a cluster mean
and a dyad-specific deviation yields five orthogonal components, whose
shares of the total sum of squares sum to one. The level-free trajectories, $\log \tilde{r}_{ij}(a) - \mu - \lambda_{ij}$, are clustered with the same procedure as before.

\paragraph{Start period.}
\label{sec:lifecycle_period}
To compare the patterns across start periods, we consider the dyads that began between 1950 and 2020 and have at least three active years within relationship years $0$--$4$. Each of these dyads is assigned to the pattern whose mean trajectory over these relationship years is closest, in Euclidean distance, to its own.

\subsubsection{Partners' characteristics and lifecycle patterns}
\label{sec:rq3_methods}

We relate the lifecycle patterns to the characteristics of the two partners immediately before the dyad's first co-authored publication, i.e., up to the year $t_0^{ij} - 1$. The partner with the larger corrected co-authored output by then is referred to as the \textit{senior} partner and the other as the \textit{junior} partner, with ties broken by academic age (and otherwise at random). For each partner, we compute the corrected co-authored output, the number of publications, the academic age (the number of years since the first publication), the mean \textit{team size} (the mean number of authors of their co-authored publications; zero for a partner without any), the share of the publications written alone, the CS-relevance score, and the BFS depth. As researchers' output typically grows over the decades, the output, the number of publications, the academic age, and the team size are converted into percentiles within the \textit{cohort} of the start year, i.e., among the partners of all the dyads that began in the same year. Start years with fewer than $500$ partners are merged with consecutive years, resulting in $44$ cohorts. The relation between the partners is captured by the natural logarithms of the ratios of their outputs and of their numbers of co-authored publications, each increased by one, and by the gaps in their academic ages and in their CS-relevance scores. Finally, we record whether the junior partner, or both partners, had no prior co-authored output, and the start year. Note that a junior partner whose first year of publication is the dyad's start year has, by definition, no prior output. We use no citation-based measures, since the citation counts were retrieved at the time of data collection and thus include the citations received after the dyad began. The field of a researcher (Section~\ref{sec:data_collection}) reflects their entire record rather than their record up to the year $t_0^{ij} - 1$, and we therefore do not use it as a characteristic. Instead, we compare the patterns across the fields of the senior partner with the $\chi^2$ test and Cram\'{e}r's $V$ (small $\geq 0.07$, medium $\geq 0.21$, large $\geq 0.35$ for three patterns), and add the senior partner's field to the linear probability models as fixed effects (Appendix~\ref{app:rq3} reports these models).

We first compare the patterns in these characteristics with the
Kruskal--Wallis test \cite{kruskal1952use}, with effect size
$\eta^2 = (H - k + 1)/(n - k)$ (small $\geq 0.01$, medium $\geq 0.06$,
large $\geq 0.14$), followed by pairwise Mann--Whitney tests with
Bonferroni correction and the rank-biserial correlation $r$ (small
$\geq 0.1$, medium $\geq 0.3$, large $\geq 0.5$).

Next, we examine how well the lifecycle pattern of a dyad can be predicted. Two considerations guide the choice of predictors. First, limited prior output implies a high initial intensity by definition (Eq.~\eqref{eq:salton}), so that part of any association between the partners' characteristics and the pattern is mechanical. Second, the initial intensity becomes known only at the end of the start year, whereas the partners' characteristics are known before the dyad begins. Accordingly, we compare four sets of predictors:
\begin{enumerate}
\item \textit{Prior output}: the percentiles of the two partners' outputs, the logarithm of their ratio, and the two indicators of no prior co-authored output. This set captures the mechanical link between prior output and intensity and serves as a baseline.
\item \textit{All characteristics}: the prior output together with all the other characteristics listed above. Compared with the first set, it shows what the partners' other characteristics add to their prior output.
\item \textit{Initial intensity}: the initial intensity alone, which shows how well the pattern can be predicted once the start year has ended.
\item \textit{Initial intensity and characteristics}: the third set together with the second, which shows whether the characteristics known before the dyad began add to the initial intensity.
\end{enumerate}
The start year is added to the second and the fourth sets in a separate step, in order to separate its contribution from that of the partners' characteristics. In addition, the second set is also fitted with the logarithms of the raw values instead of the percentiles, to examine how the conversion into percentiles affects the contribution of the start year.

For each set of predictors, we fit a decision tree (using the CART algorithm
\cite{breiman1984classification, lazebnik2023decision}) and a multinomial
logistic regression \cite{hosmer2013applied}, both weighted inversely to the
frequency of each pattern. The models are fitted on $80\%$ of the dyads, with the hyperparameters
of the trees selected by five-fold cross-validation \cite{kohavi1995study},
and evaluated on the remaining $20\%$, with no senior partner in both
(Appendix~\ref{app:rq3} details the split and the selection of the hyperparameters). We report the balanced accuracy, i.e., the mean recall over
the three patterns, for which a majority-class prediction scores $1/3$, the
macro-averaged F1 score, and the recall and the precision of the
HI pattern, and assess the importance of each
characteristic by permutation. The contribution of each set is tested by
comparing nested multinomial logistic regressions, fitted without weights on
the entire sample, with likelihood-ratio tests and McFadden's pseudo-$R^2$
\cite{mcfadden1974conditional}. As dyads that share a partner are not
independent, these $p$-values are optimistic, and we interpret them together
with the effect sizes.

\paragraph{Within the same senior partner.} Many senior partners are associated with several dyads. Comparing the dyads of the same senior partner shows whether a dyad's characteristics are associated with its pattern beyond everything that is fixed for that senior partner, such as their field, institution, or working habits. We therefore restrict this analysis to the senior partners associated with at least two dyads and fit linear probability models, i.e., ordinary least squares regressions of a binary outcome on the dyad's characteristics, with senior fixed effects (a separate intercept for each senior partner) and with standard errors clustered by the senior partner. The two outcomes are whether a dyad follows MI or HI rather than LI, and whether it follows HI. We report the share of the variance of each outcome that lies between senior partners, the within-senior $R^2$ of the sets of predictors, and the coefficients of a core set of weakly correlated characteristics (listed in Appendix~\ref{app:rq3}).

\paragraph{Persistence of the initial intensity.} Since the trajectories are cumulative, the start year enters every later point of a dyad's trajectory. We describe the start year by the share of the partners' co-authored publications in it that have only the two partners as authors. To examine whether the initial intensity persists in the partners' later co-authorship, we compute the \textit{window intensity}, i.e., Eq.~\eqref{eq:salton}
restricted to the publications within each of three windows that exclude the start year, relationship years $1$--$4$, $5$--$9$, and $10$--$14$. A dyad enters a window if its trajectory reaches the end of the window and both partners have output in it. We relate the window intensity to the initial intensity through
Spearman's $\rho$ and through the bands of the initial intensity defined by
the thresholds of the tree that uses it alone. Its rank is predicted with
ordinary least squares and gradient boosting (out-of-sample $R^2$ of
five-fold cross-validation grouped by the senior partner).

\section{Results}
\label{sec:experiments_results}

\subsection{Intensity across the network}
\label{sec:results_population}

\begin{figure}[!htbp]
    \centering
    \includegraphics[width=0.85\textwidth]{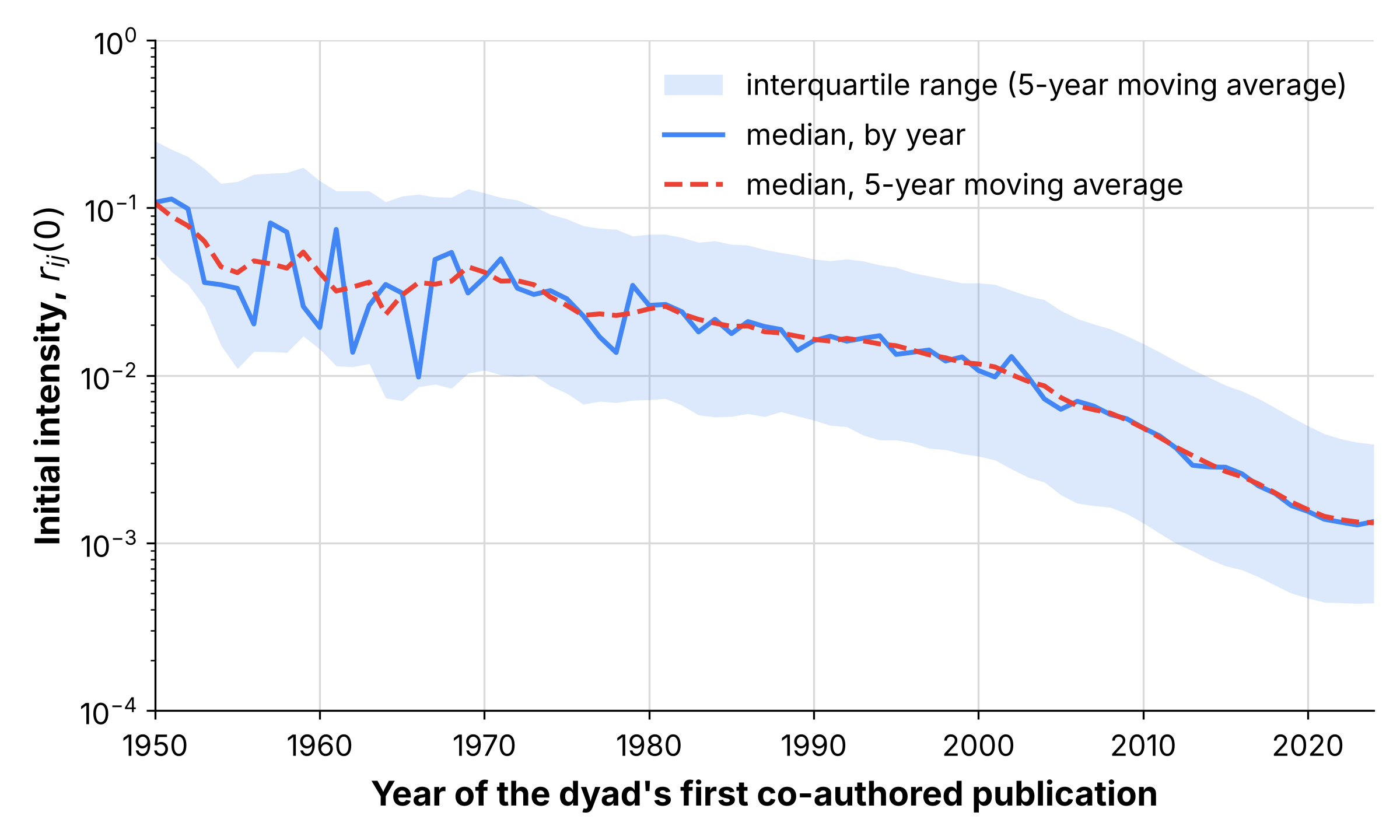}
    \caption{Initial intensity by start year, on a logarithmic scale: yearly median (solid line), its five-year moving average (dashed line), and the interquartile range (shaded area).}
    \label{fig:r0_by_year}
\end{figure}

The initial intensity has declined steadily over the decades
(Figure~\ref{fig:r0_by_year}). Among over 5.3M dyads that began
between 1950 and 2024, its median fell from $0.052$ (N=$2{,}532$)
in the 1950s to $0.0014$ (N=$2{,}168{,}120$) from 2020 onward, a nearly fortyfold decline. Over the same period, the share of dyads with an initial intensity above $0.1$ fell from $36\%$ to $0.3\%$.

\begin{figure}[!htbp]
    \centering
    \includegraphics[width=0.75\textwidth]{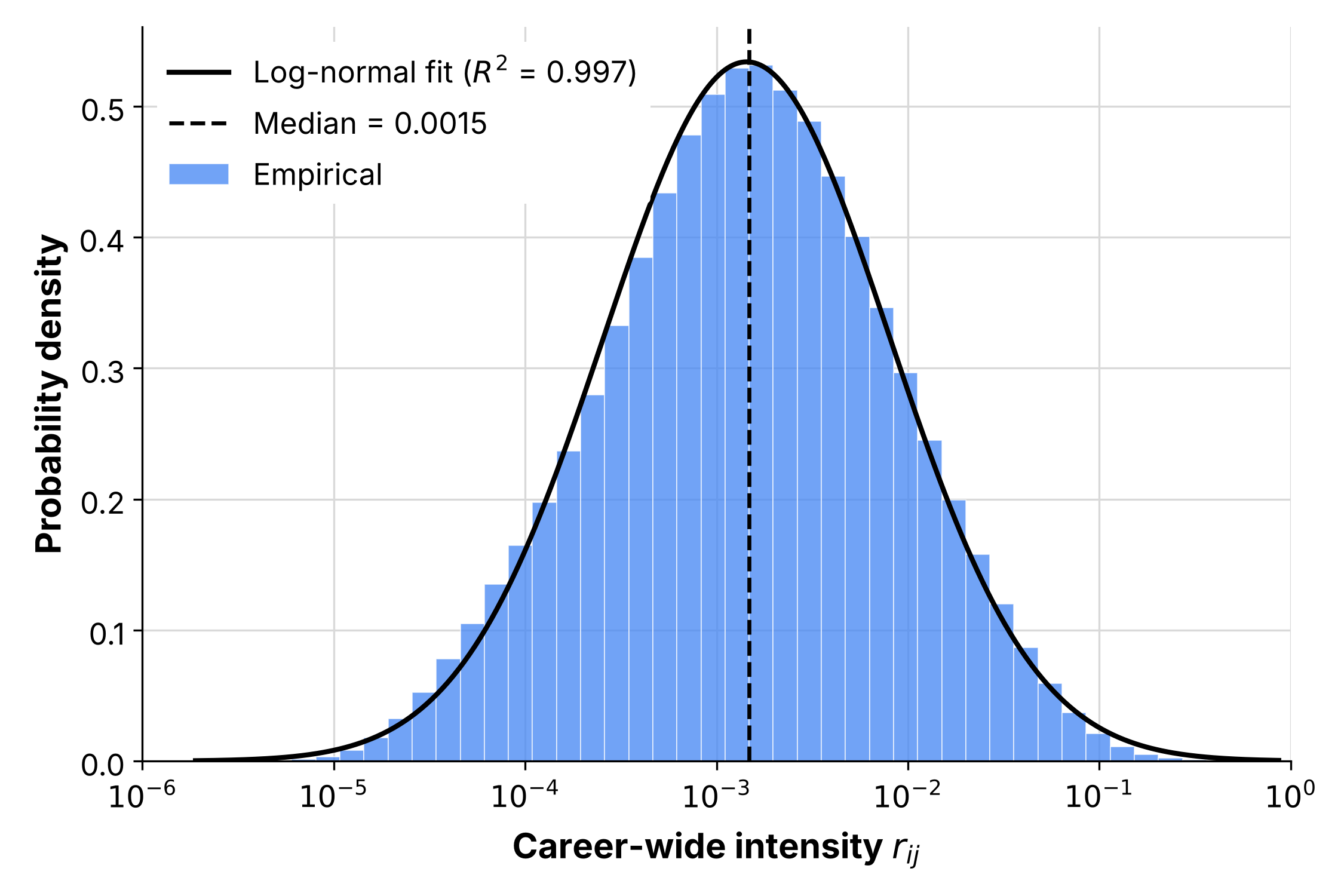}
\caption{Distribution of the career-wide intensity across all dyads, on a logarithmic scale. The black curve is a log-normal fit, and the dashed line marks the median.}
\label{fig:dyadic_intensity}
\end{figure}

Most of the dyads are short-lived, with $70.3\%$ of them co-authoring a single publication and only $2.6\%$ being sustained. Across all the dyads, intensity is log-normally distributed (Figure~\ref{fig:dyadic_intensity}; $R^2 = 0.997$ for a Gaussian fit to $\log_{10} r_{ij}$). The median career-wide intensity is
$0.0015$, $99\%$ of the dyads fall below $0.063$, and only $0.35\%$ exceed
$0.1$. 

\subsection{Lifecycle patterns}
\label{sec:lifecycle_results}

\begin{figure}[!htbp]
    \centering
    \includegraphics[width=0.85\textwidth]{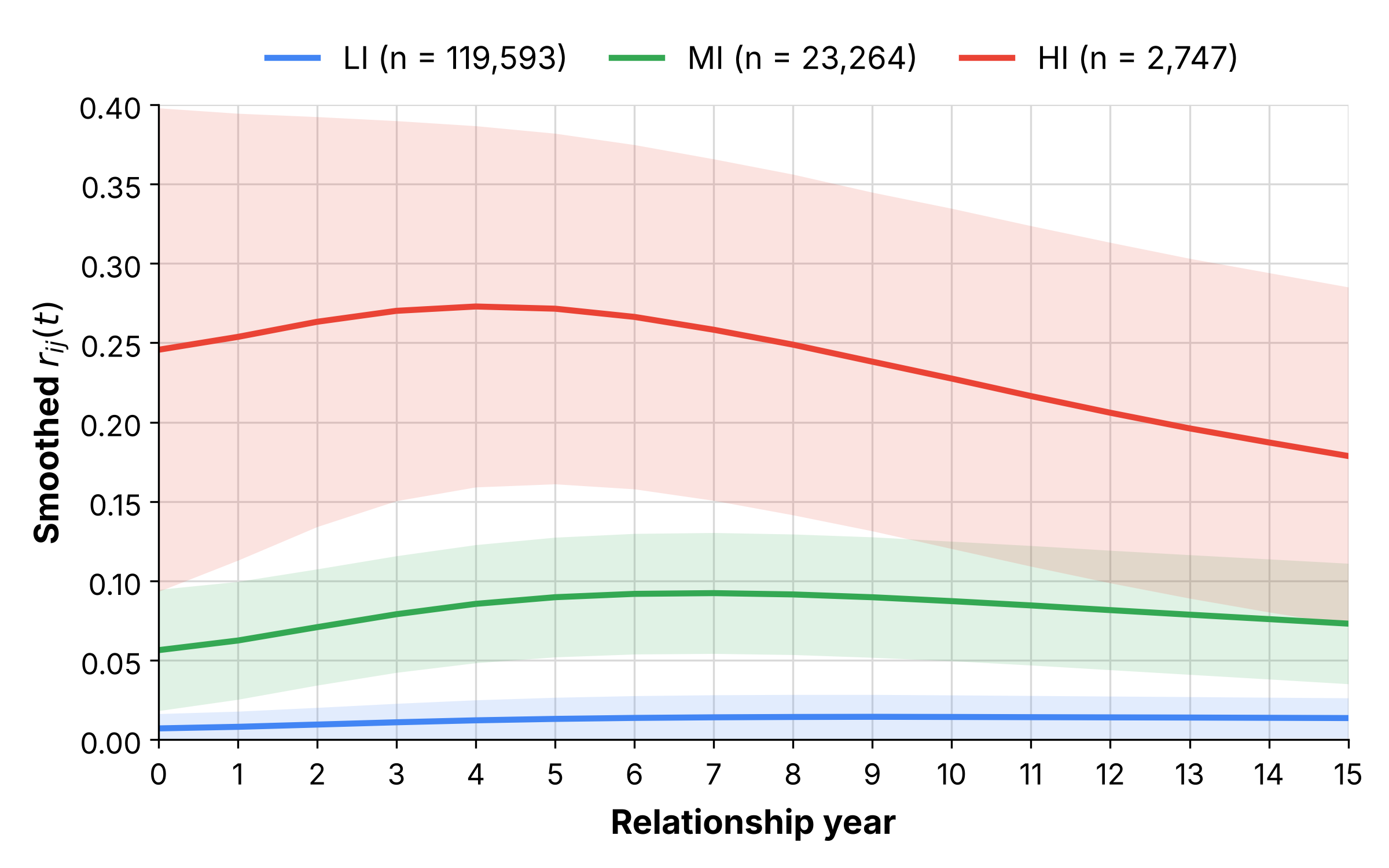}
    \caption{Lifecycle patterns of the sustained dyads. Lines show the mean smoothed intensity in each relationship year, and shaded areas show $\pm 1$ standard deviation.}
    \label{fig:lifecycle_tau5}
\end{figure}

The elbow criterion selects three clusters, as it does in nine of ten random subsamples (Appendix~\ref{app:elbow}). As can be seen in
Figure~\ref{fig:lifecycle_tau5}, the mean trajectories of the three clusters are clearly separated in level but not necessarily in shape. The LI pattern contains $82.1\%$ of the dyads. Its
intensity starts low (mean $r_{ij}(0) = 0.007$), roughly
doubles over the first nine years to a peak of $0.014$, and then declines by $6\%$ by relationship year $15$. The MI pattern
($16.0\%$) starts at $0.056$, rises for seven years to a peak of $0.092$,
and then declines by $21\%$. The HI pattern
($1.9\%$) starts at $0.246$, rises modestly to a peak of $0.273$ at relationship year
$4$, and then declines by $35\%$, ending below its initial intensity.
Because
trajectories are truncated rather than extended, the curves at later relationship years rest on fewer dyads, as only $58{,}776$ ($40.4\%$) of the trajectories are complete.

\begin{figure}[!htbp]
    \centering
    \begin{subfigure}[b]{0.49\textwidth}
        \centering
        \includegraphics[width=\textwidth]{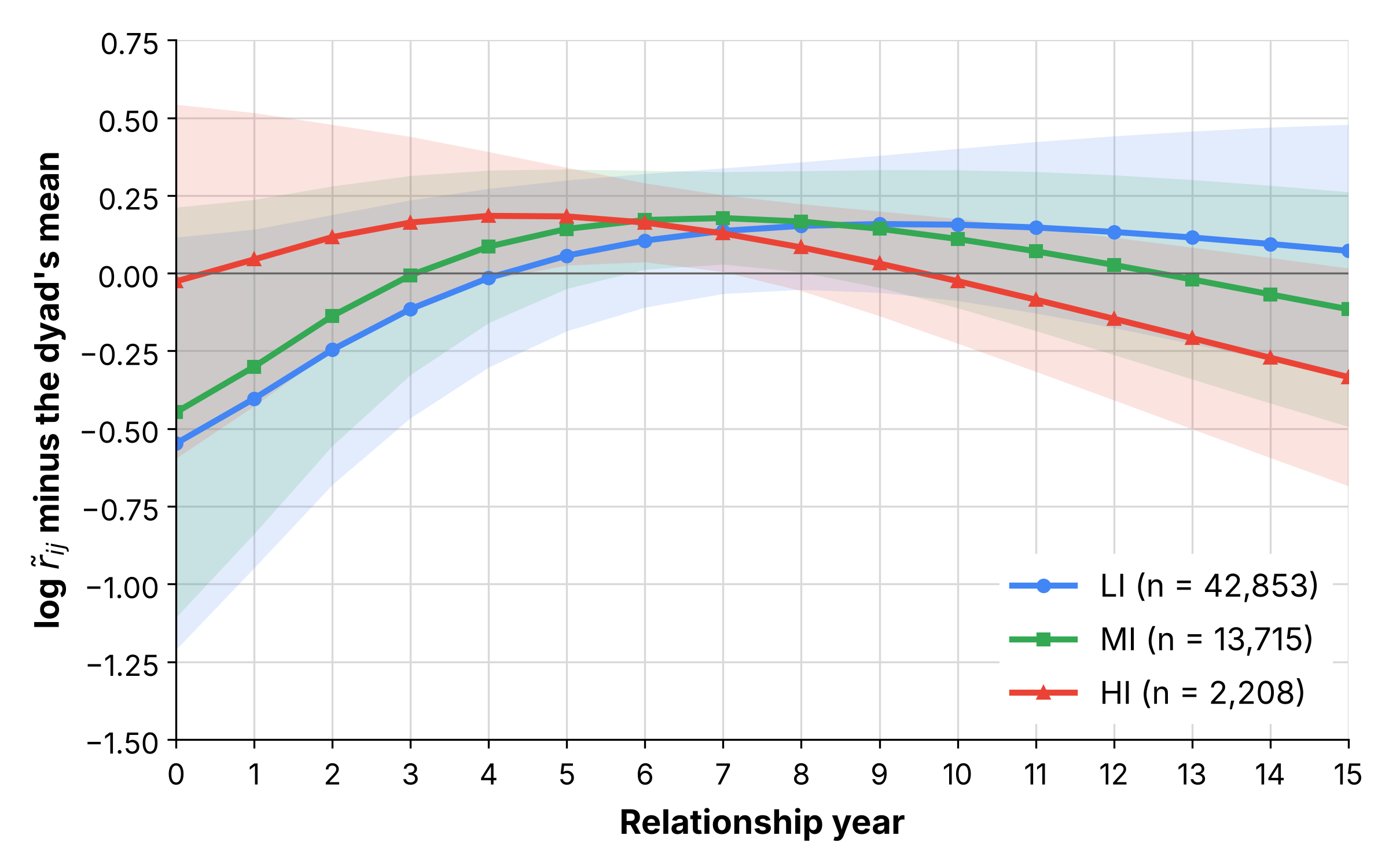}
        \caption{Lifecycle patterns}
        \label{fig:level_free_clusters}
    \end{subfigure}
    \hfill
    \begin{subfigure}[b]{0.49\textwidth}
        \centering
        \includegraphics[width=\textwidth]{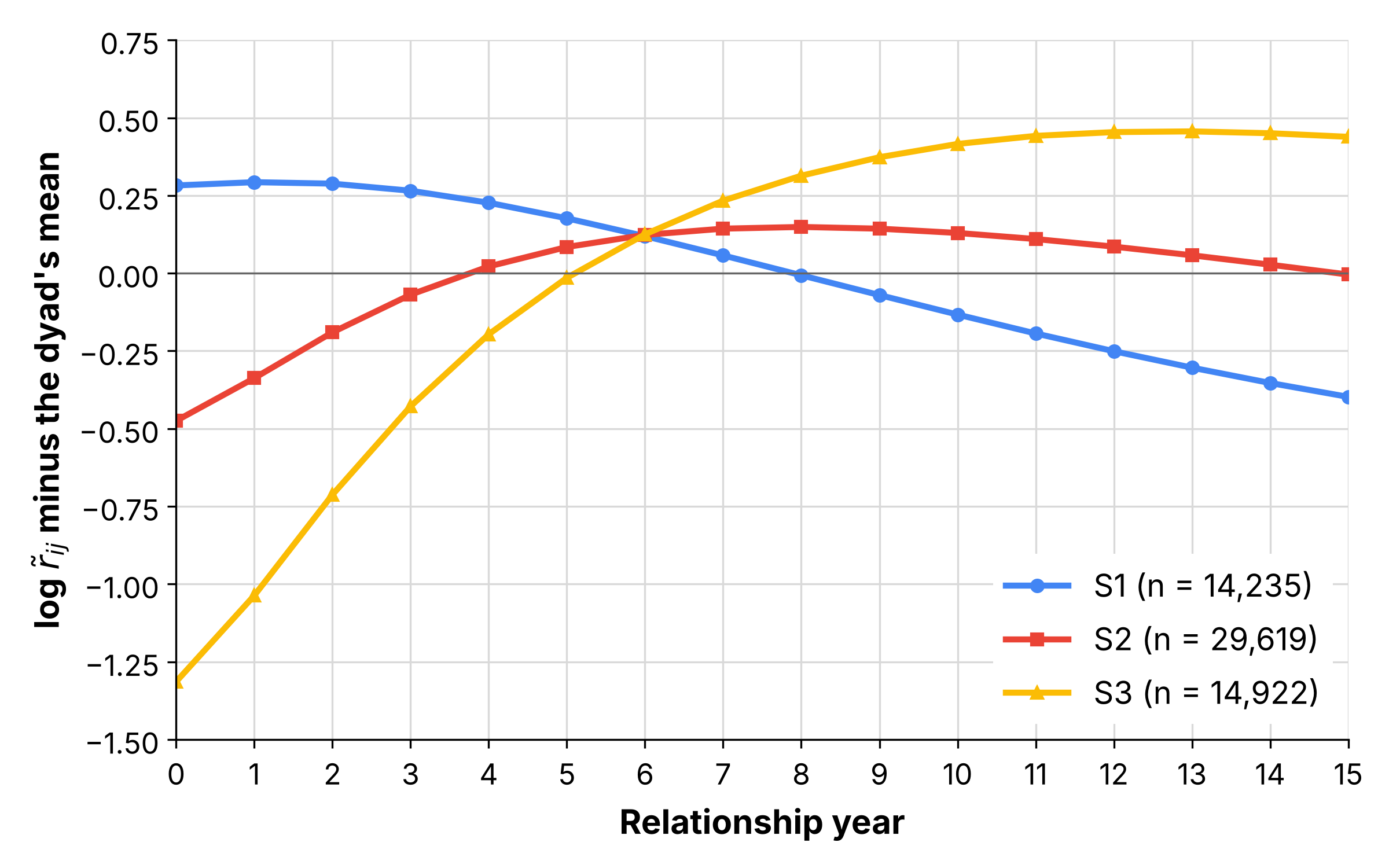}
        \caption{Shape clusters}
        \label{fig:level_free_shape_clusters}
    \end{subfigure}
    \caption{Level-free trajectories of the dyads with complete trajectories, by lifecycle pattern (a) and by shape cluster (b). Shaded areas show $\pm 1$ standard deviation.}
    \label{fig:level_free}
\end{figure}

\paragraph{Level and shape.} The three patterns differ in level rather than in shape. Among the dyads with complete trajectories,
the dyads' levels account for $93.6\%$ of the variation in the logarithm of
the smoothed intensity, $48.1\%$ between the patterns and $45.5\%$ within them. The patterns' mean shapes, in contrast, depart from the common course of all dyads by only $0.2\%$ of the variation, about $280$ times less than
their differences in level. Once its level is removed, every pattern follows
the same course, a rise followed by a decline, and the higher the level, the
earlier the peak and the steeper the decline (Figure~\ref{fig:level_free}a). The level-free trajectory peaks at relationship year $9$ in LI, $7$ in MI, and $4$ in HI.
Individual dyads, however, vary around this common course, and their deviations account for $37$--$40\%$ of the variation within MI and HI. Clustering the level-free trajectories yields three shapes, a decline after an early
peak, a rise followed by a decline, and a sustained rise
(Figure~\ref{fig:level_free}b), which occur in every pattern (adjusted Rand index with the patterns: $0.017$). The declining shape becomes more
common as the level increases, from $21\%$ of LI to $58\%$ of HI dyads.

\begin{figure}[!htbp]
    \centering
    \includegraphics[width=\textwidth]{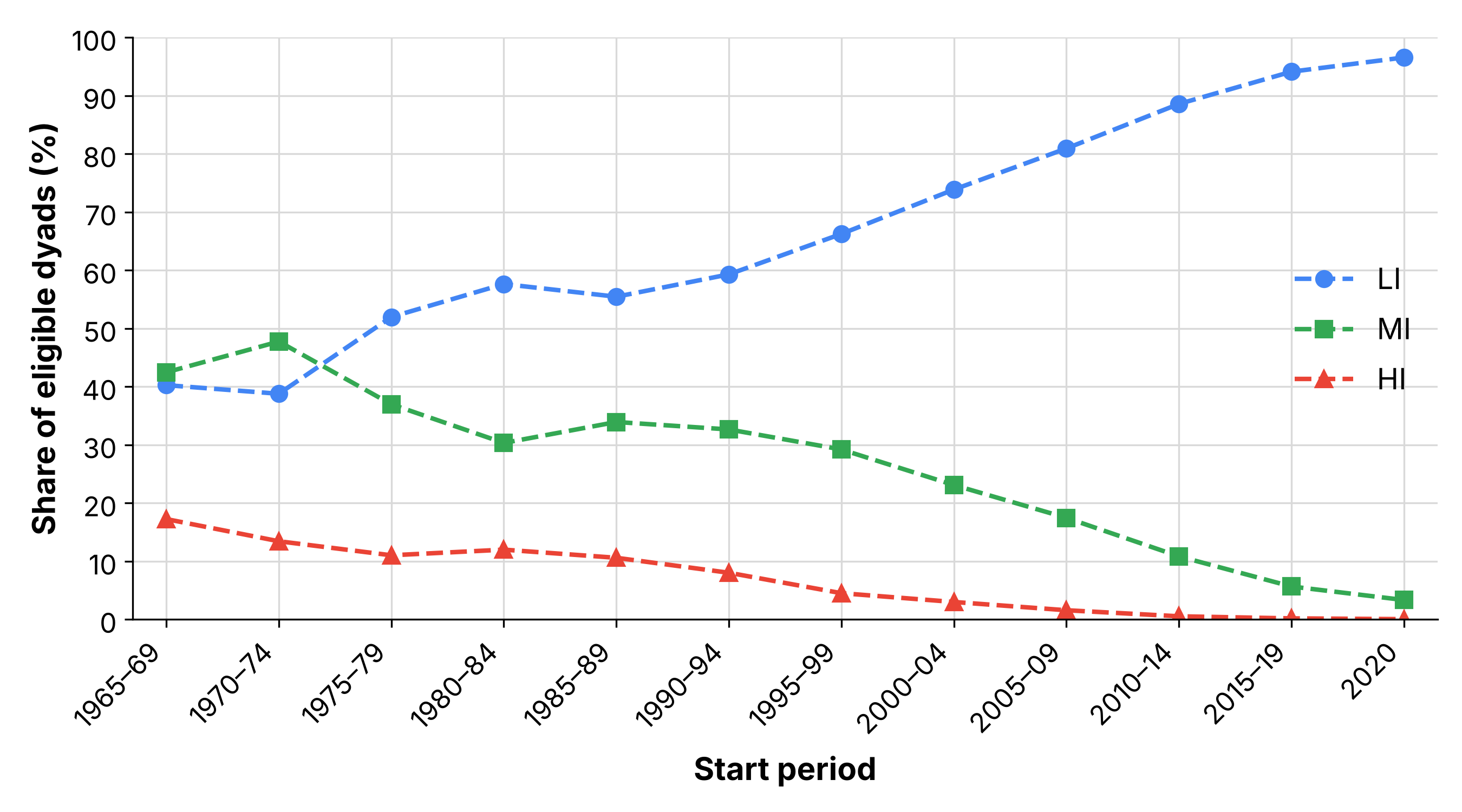}
    \caption{Shares of the lifecycle patterns by five-year start period. Periods with fewer than $100$ dyads are omitted, and the last point covers the dyads that began in 2020.}
    \label{fig:groups_by_period}
\end{figure}

\paragraph{Start period.} The HI pattern has become rare
(Figure~\ref{fig:groups_by_period}). Among the $309{,}092$ dyads that began between 1950 and 2020 with at least three active years within relationship years $0$--$4$, the share assigned to the HI pattern fell steadily. It was $19\%$ of the $299$ dyads that began in the 1960s and $0.3\%$ of the $184{,}332$ that began in the 2010s. The share following MI fell from
$44\%$ to $8\%$. The selection rule is the same in every period, and the
share of dyads that meet it rose rather than fell (from $3\%$ of the dyads
that began in the 1960s to $9\%$ of those that began in the 2010s). Repeated early co-authorship has become more frequent over the decades, while its intensity has declined. The earliest periods, however, rest on far fewer dyads.

\subsection{Partners' characteristics and lifecycle patterns}
\label{sec:rq3_results}

\begin{figure}[!htbp]
    \centering
    \begin{subfigure}[b]{0.49\textwidth}
        \centering
        \includegraphics[width=\textwidth]{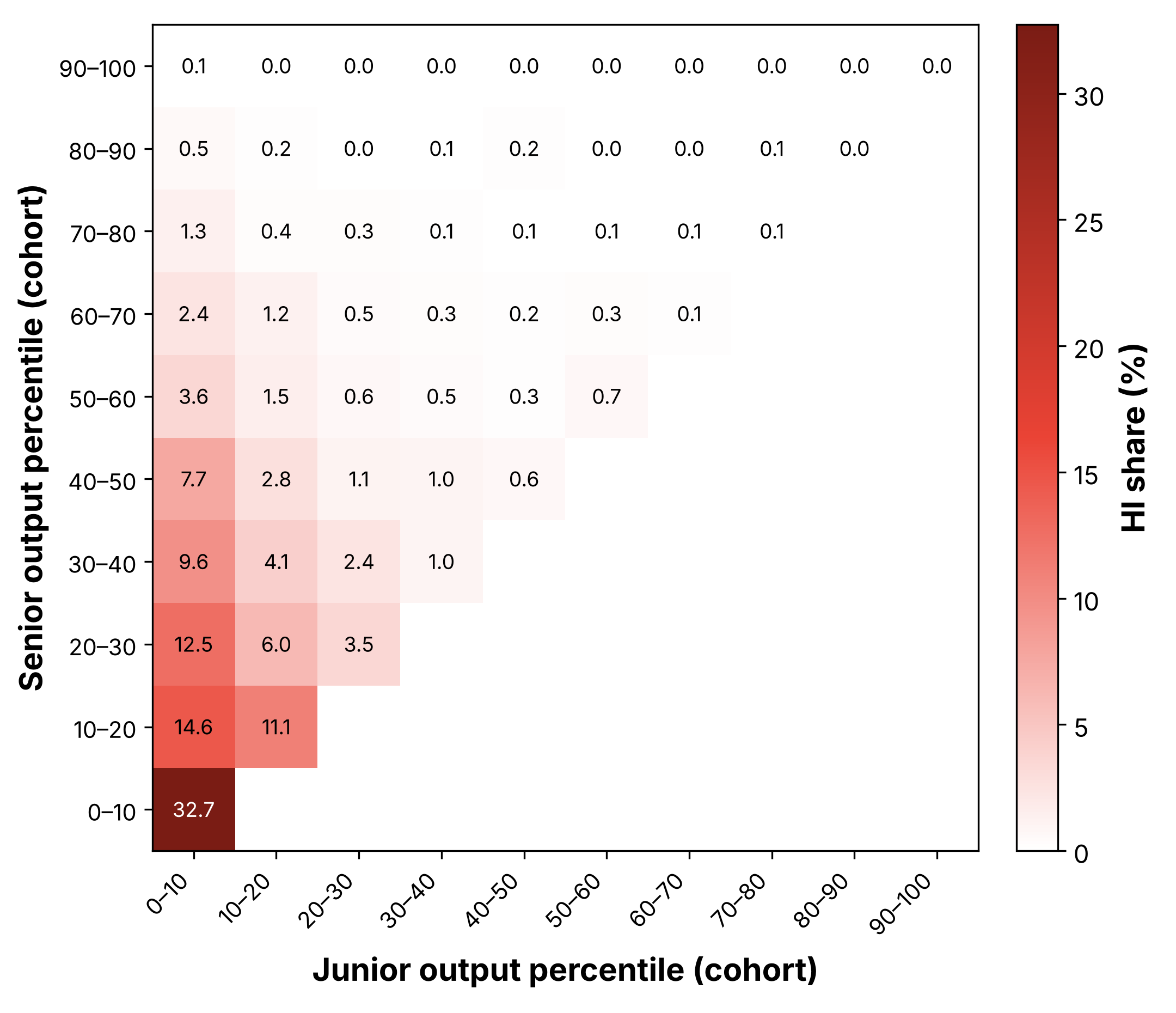}
        \caption{HI share (\%)}
        \label{fig:rq3_wpct_hd}
    \end{subfigure}
    \hfill
    \begin{subfigure}[b]{0.49\textwidth}
        \centering
        \includegraphics[width=\textwidth]{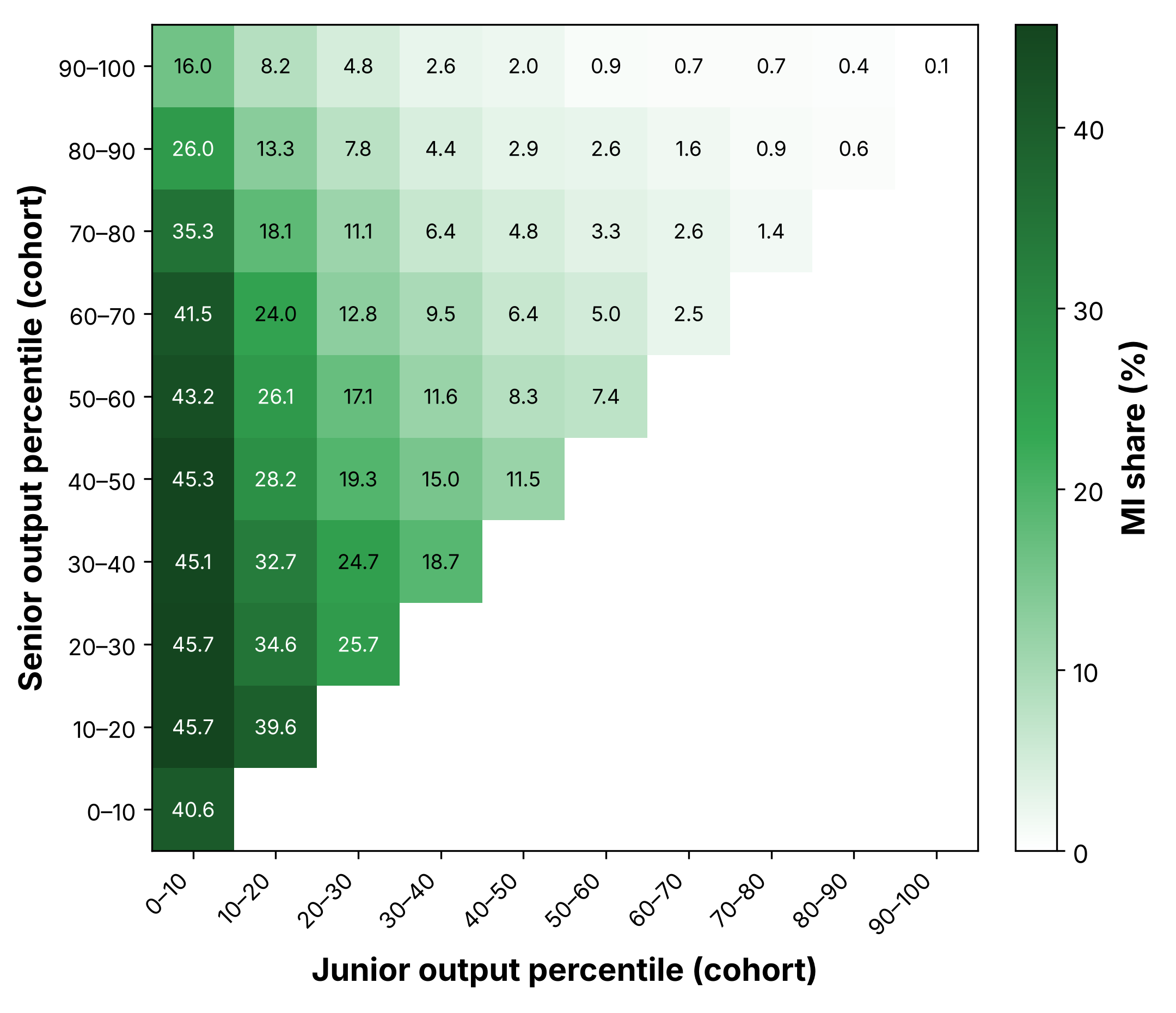}
        \caption{MI share (\%)}
        \label{fig:rq3_wpct_mr}
    \end{subfigure}
    \caption{Shares of the HI (a) and MI (b) patterns by the deciles of the partners' prior output. Cells with fewer than $50$ dyads are left blank.}
    \label{fig:rq3_wpct}
\end{figure}

Intensive dyads consist mostly of partners who had
published little before the dyad began (Table~\ref{tab:rq3_characteristics}; all the differences between the patterns are significant at $p < 0.001$). The median senior partner of an HI dyad had a corrected co-authored output of $8$ before the
dyad's first co-authored publication, compared with $36$ in MI and $126$ in LI dyads, and the
median junior partner had none, compared with $2.4$ and $22$. The junior partner had no prior co-authored output in $55.2\%$ of the HI dyads, $28.0\%$ of the MI dyads, and $5.8\%$ of the LI dyads, and neither partner had any in $10.9\%$ of the HI dyads. Both partners' prior output separates the patterns
with large effects ($\eta^2 = 0.206$ for the junior partner and $0.174$ for
the senior partner). In addition, $82.4\%$ of the senior partners of HI
dyads had published less than the median partner of their cohort, compared with $18.3\%$ in LI dyads. The partners of intensive
dyads also published in smaller teams and were more oriented toward computer
science, with medium to large effects ($\eta^2 = 0.095$--$0.150$), and
intensive dyads began earlier ($\eta^2 = 0.083$). In contrast, the measures of the relation between the partners, i.e., the ratio of their outputs and the gaps in their academic ages and in their CS-relevance scores, have small or negligible effects ($\eta^2 \leq 0.017$). Considering the two outputs jointly (Figure~\ref{fig:rq3_wpct}), the share of HI dyads is $32.7\%$ when both partners are in the bottom decile of their cohort and generally falls as either partner's output rises. When the senior partner is in the top decile, the share does not exceed $0.1\%$, whatever the junior partner's output.

\begin{table}[!htbp]
\centering
\small
\caption{Characteristics of the partners before the dyad's first co-authored publication, by lifecycle pattern (medians, unless stated otherwise).}
\label{tab:rq3_characteristics}
\begin{tabular}{lcccc}
\hline
\textbf{Characteristic} & \textbf{LI} & \textbf{MI} & \textbf{HI} & $\boldsymbol{\eta^2}$ \\
\hline
Dyads                                     & 119{,}590 & 23{,}257 & 2{,}726 & \\
Initial intensity, $r_{ij}(0)$       & 0.003 & 0.047 & 0.209 & 0.381 \\
Senior output                             & 126.1 & 35.8 & 8.0 & 0.174 \\
Junior output                             & 22.0 & 2.4 & 0.0 & 0.206 \\
Senior publications                       & 82 & 26 & 7 & 0.128 \\
Junior publications                       & 18 & 2 & 0 & 0.183 \\
Senior academic age (years)               & 24 & 15 & 8 & 0.081 \\
Junior academic age (years)               & 14 & 4 & 1 & 0.104 \\
Senior team size                          & 6.26 & 4.53 & 3.80 & 0.115 \\
Junior team size                          & 6.00 & 3.80 & 0.00 & 0.150 \\
Senior CS-relevance score                 & 54.3 & 96.4 & 97.3 & 0.095 \\
Junior CS-relevance score                 & 54.5 & 96.2 & 97.5 & 0.100 \\
Log ratio of the outputs                  & 1.45 & 2.08 & 1.39 & 0.017 \\
Gap in academic age (years)               & 9 & 9 & 5 & 0.001 \\
Junior partner without prior output (\%)            & 5.8 & 28.0 & 55.2 & -- \\
Both partners without prior output (\%)              & 0.1 & 0.7 & 10.9 & -- \\
\hline
\end{tabular}
\end{table}

The partners' prior output alone predicts the pattern with a balanced
accuracy of $0.63$ with a tree and $0.64$ with the logistic regression
(McFadden's $R^2 = 0.23$; Table~\ref{tab:rq3_models}), well above the
majority-class baseline of $0.33$. All the characteristics raise the balanced accuracy
to $0.65$ and $0.70$, respectively, and McFadden's $R^2$ to $0.32$
(likelihood-ratio $\chi^2 = 13{,}692$, $df = 30$). The start year adds more ($0.70$ and $0.75$;
$R^2 = 0.42$), mostly because the percentiles are computed within each
cohort while intensity depends on the partners' absolute output. With the
logarithms of the raw values instead of the percentiles, the year adds only
$0.012$ to McFadden's $R^2$ (from $0.405$ to $0.417$), compared with $0.105$
with the percentiles. The initial intensity alone predicts the pattern far better, with a balanced accuracy of
$0.85$ with both methods ($R^2 = 0.62$). Beyond it, all the characteristics
and the year raise the balanced accuracy of the logistic regression by only
$0.009$, and McFadden's $R^2$ by $0.017$, and the tree selects the initial intensity alone. All the likelihood-ratio tests between consecutive nested models are significant at $p < 0.001$.

\begin{table}[!htbp]
\centering
\small
\caption{Prediction of the lifecycle pattern from the four sets of predictors. BA: balanced accuracy on the test set (standard deviation over the cross-validation folds in parentheses).}
\label{tab:rq3_models}
\begin{adjustbox}{max width=\textwidth}
\begin{tabular}{lcccccccc}
\hline
 & & \multicolumn{2}{c}{\textbf{Decision tree}} & \multicolumn{3}{c}{\textbf{Logistic regression}} & \\
\textbf{Predictors} & \textbf{No.} & \textbf{BA} & \textbf{F1} & \textbf{BA} & \textbf{F1} & \textbf{AUC} & \textbf{McFadden} $\boldsymbol{R^2}$ \\
\hline
Prior output                          & 5  & 0.633 (0.0045) & 0.449 & 0.642 (0.0070) & 0.471 & 0.828 & 0.229 \\
All characteristics                   & 20 & 0.651 (0.0052) & 0.484 & 0.695 (0.0068) & 0.523 & 0.872 & 0.318 \\
\quad + start year             & 21 & 0.697 (0.0053) & 0.507 & 0.747 (0.0037) & 0.586 & 0.910 & 0.423 \\
Initial intensity                & 1  & 0.851 (0.0054) & 0.728 & 0.851 (0.0039) & 0.724 & 0.959 & 0.620 \\
Initial intensity + characteristics & 21 & 0.851 (0.0054) & 0.728 & 0.857 (0.0041) & 0.728 & 0.962 & 0.632 \\
\quad + start year             & 22 & 0.851 (0.0054) & 0.728 & 0.860 (0.0044) & 0.736 & 0.963 & 0.637 \\
\hline
\end{tabular}
\end{adjustbox}
\end{table}

A tree of depth three fitted on all the characteristics and the year (test balanced accuracy $0.64$, compared with $0.70$ for the tree of depth five selected by cross-validation) splits first on the senior partner's output, and then on the start year and on the junior partner's output. HI dyads are most common among the dyads whose senior partner had published relatively little and that began early. The predictions of HI are nevertheless imprecise, as only $16\%$ of the test dyads that the tree selected by cross-validation assigns to HI are HI dyads. By permutation, the year and the two partners' output are the most important predictors, followed by the senior partner's CS-relevance score and team size. Without the year, the two outputs, the senior partner's CS-relevance score, whether the junior partner had no prior co-authored output, and the junior partner's CS-relevance score lead (Figure~\ref{fig:rq3_importance} in Appendix~\ref{app:rq3}).

\begin{figure}[!htbp]
\centering
\includegraphics[width=0.85\textwidth]{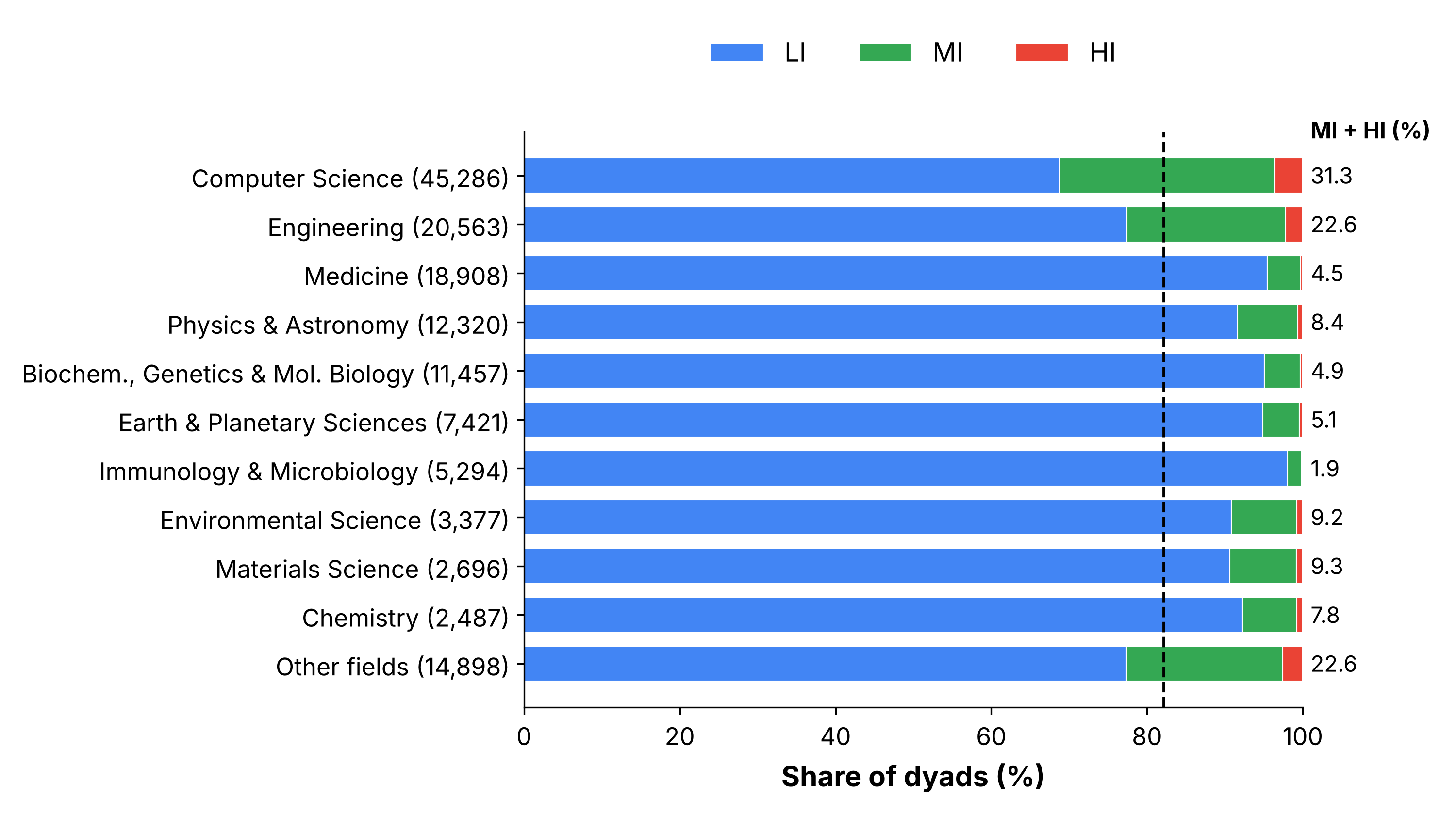}
\caption{Shares of the lifecycle patterns by the senior partner's field (number of dyads in parentheses). The numbers on the right are the joint shares of MI and HI, and the dashed line marks the overall share of LI.}
\label{fig:rq3_fields}
\end{figure}

The patterns are also unevenly distributed across fields (Figure~\ref{fig:rq3_fields}). MI and HI dyads together make up $31.3\%$ of the dyads whose senior partner is in computer science and $22.6\%$ of those in engineering, compared with $4.5\%$ in medicine and $1.9\%$ in immunology and microbiology. HI dyads alone make up $3.6\%$ and $0.2\%$ of the dyads in computer science and in immunology and microbiology, respectively. The fields with more intensive dyads are also those in which the senior partners published in smaller teams (median team size of $4.9$ in computer science, compared with $11.3$ in immunology and microbiology). The association between the senior partner's field and the pattern has Cram\'{e}r's $V = 0.21$ ($0.15$ for the four domains). The field, however, adds little to the partners' characteristics. Fixed effects for the senior partner's field raise the $R^2$ of the linear probability model of the core set of characteristics for MI or HI across all the dyads from $0.335$ to $0.342$, and change the coefficients of the two outputs, of the junior partner's lack of prior co-authored output, and of the start year by at most $4\%$ (the full comparison is reported in Appendix~\ref{app:rq3}).

These associations are not limited to differences between senior partners. The
$12{,}786$ senior partners with at least two dyads account for $80.4\%$ of
the dyads, and $36\%$ of the variance in whether a dyad follows MI or HI
rather than LI lies between them ($24\%$ for HI alone). Most of the variation, however, lies among the dyads of the same senior partner. Within senior partners, the characteristics explain
nearly as much of this variation as across the dyads of these senior
partners (within-senior $R^2 = 0.23$, compared with $0.26$), whereas the
start year adds little ($0.003$, compared with $0.07$).

Among the dyads of the same senior partner, a dyad is more likely to follow MI or HI when the junior partner had published less, had no prior co-authored output, or was more oriented toward computer science. It is also more likely to do so when the dyad began at a stage at which the senior partner had published less. The associations are of a similar magnitude to those across dyads (Figure~\ref{fig:rq3_within} in Appendix~\ref{app:rq3}). The negative association of the senior partner's
team size, in contrast, reverses within the senior partner, and thus
reflects differences between senior partners. For a given senior partner,
the stage of their career and the start year move together (the
within-senior correlations of the year with the senior partner's output,
number of publications, and academic age are $0.68$--$0.87$), and their effects cannot be separated. Together, they account for more of the within-senior
variation than the junior partner's characteristics (unique within-senior
$R^2$ of $0.061$, compared with $0.014$), although for HI alone the junior
partner's characteristics account for more ($0.049$, compared with $0.015$).
Only $53\%$ of the HI dyads, however, have a senior partner who also has an
LI dyad, so that the comparison of HI dyads within the senior partner rests
on about half of them.

The tree that uses the initial intensity alone splits it at $0.016$ and $0.106$, which define three bands (Figure~\ref{fig:rq3_r0_shares} in Appendix~\ref{app:rq3}). Above $0.106$ lie $5{,}049$ dyads
($3.5\%$), which include $89.8\%$ of the HI dyads but are $48.5\%$ HI and
$51.4\%$ MI dyads, so that the precision of the HI prediction on the test
set is $0.48$ at a recall of $0.89$. A dyad, however, is almost never assigned to the band farthest from its pattern. Only $2$ of the $23{,}919$ LI
dyads of the test set are assigned to HI, and none of its $546$ HI dyads to
LI. Within the band above $0.106$, the initial intensity still separates HI from MI
dyads better than the partners' characteristics do (balanced accuracy of $0.81$, compared with $0.61$; Appendix~\ref{app:rq3} details this comparison). In the start year of an HI dyad, on average $51.6\%$ of the co-authored publications had only the two partners as authors, compared with $1.9\%$ for
an LI dyad.

The initial intensity, however, persists in the partners' later co-authorship only for a few years (Figure~\ref{fig:rq3_persistence} in Appendix~\ref{app:rq3}). Within windows that exclude the start year, the rank correlation between the initial intensity and
the window intensity falls from $0.73$ at relationship years $1$--$4$ to $0.50$ at years
$5$--$9$ and $0.17$ at years $10$--$14$, whereas its correlation with the
cumulative intensity remains $0.81$--$0.89$. Of the dyads whose initial intensity exceeded $0.106$, $76.4\%$ are still above it at years $1$--$4$, $31.3\%$ at years
$5$--$9$, and $14.8\%$ at years $10$--$14$. The median window intensity of HI
dyads falls from $0.309$ at years $1$--$4$ to $0.103$ at years $5$--$9$ and
$0.023$ at years $10$--$14$. Their mean cumulative trajectory, by comparison, declines by only $35\%$ from its peak.
By years $10$--$14$, $41.0\%$ of the dyads still observed no longer publish
together, a share that varies little with the initial intensity
($39.7$--$43.9\%$ in its three bands). Accordingly, the out-of-sample $R^2$
of the initial intensity for the rank of the window intensity falls
from $0.53$ to $0.25$ and $0.03$, and the characteristics and the year
together reach only $0.05$ at years $10$--$14$ (Table~\ref{tab:rq3_windows} in Appendix~\ref{app:rq3}).

\subsection{Robustness}
\label{sec:results_robustness}

The lifecycle patterns are robust to the main methodological choices (each of the following analyses is detailed in Appendix~\ref{app:robustness}). The elbow criterion selects three clusters, which differ in level
rather than in shape, for every threshold from four to fifteen active years
and for the dyads with five active years within six consecutive years.
Re-clustering only the dyads with complete trajectories, with DTW or with
Euclidean $k$-means, smoothing parameters of $0.1$, $0.5$, and $1$, and the
removal of the completeness weights of the corrected output leave
$93.3$--$98.4\%$ of the dyads with their label. A fourth cluster divides the
dyads more finely by level and adds no new shape. Without smoothing, LI
dyads, too, decline after their peak (by $15\%$), so that the plateau of LI
in the main analysis partly reflects the lag of smoothing. The in-graph
output, in contrast, leaves only $80.8\%$ of the dyads with their label, and
with it the patterns depend on the BFS depth ($\eta^2 = 0.022$, compared
with $0.002$ with the corrected output). Within every quartile of the
CS-relevance score, the three patterns start at similar levels and follow
the same course, although HI dyads make up $0.3\%$ of the least CS-oriented quartile and $4.2\%$ of the most CS-oriented one. Among computer scientists alone, i.e., the $27{,}802$ dyads in which both partners' scores are at or above $95.6$, the cut-off of the most CS-oriented quartile, re-clustering yields the same three patterns, with $87.6\%$ of these dyads retaining their label and no dyad moving between LI and HI. Finally, on the full
sample, including the identified advisor--advisee pairs, the lifecycle
clustering yields the same three clusters, with a somewhat larger HI cluster
($2.4\%$ compared with $1.9\%$), and the other main results change little.

\section{Discussion}
\label{sec:discussion}

In this study, we examined co-authorship intensity as a dynamic characteristic of dyadic academic collaboration, considering its evolution over the lifetime of a co-authorship relationship, the characteristics of researchers who form intensive relationships, and historical changes in the prevalence of such relationships. Our findings suggest that the intensity of a co-authorship relationship cannot be fully understood in isolation from the broader publication activity of the partners, the career stages at which they began to co-author, and the prevailing practices of academic co-authorship.

A central finding of this study is that sustained co-authorship relationships differ considerably more in their initial and overall intensity than in the way their intensity evolves over time. Although our analysis identifies three predominant lifecycle patterns, these patterns share a broadly similar temporal course, characterized by an initial increase followed by a decline. Rather than representing three fundamentally distinct types of co-authorship relationships, the patterns appear to capture different levels along a continuum of co-authorship intensity. This interpretation is further supported by the analysis of level-free trajectories and by the introduction of a fourth cluster, which provides a finer distinction between intensity levels rather than revealing a substantially different temporal pattern. In this respect, our findings differ from similar longitudinal analyses of solo authorship \cite{lazebnik2025lonewolf} and advisor--advisee co-authorship \cite{rosenfeld2022should}, which identified patterns that differ in their temporal shape as well as in their level. Nevertheless, meaningful variation exists among individual dyads, with higher-intensity relationships generally reaching their peak earlier and exhibiting a more pronounced subsequent decline.

The characteristics of the partners at the onset of their co-authorship help contextualize these lifecycle patterns. Intensive co-authorship relationships are predominantly formed between researchers with relatively limited prior publication output, whereas such relationships are exceedingly rare when one of the partners is already a highly prolific researcher. This finding is partly attributable to the construction of the intensity measure, whereby co-authored publications constitute a greater share of a smaller publication record. However, the partners' broader bibliometric characteristics provide additional predictive value beyond their prior output alone. Furthermore, the association with prior publication output is not restricted to differences between researchers: when comparing multiple co-authorship relationships involving the same senior partner, more intensive relationships tend to be those established earlier in that partner's publication history or with a less prolific junior partner. Interestingly, whereas previous studies have highlighted differences between partners in relation to the benefits of academic collaboration \cite{li2019early,sekara2018chaperone,bu2018persistent}, our findings suggest that the individual characteristics of the partners are more informative of co-authorship intensity than the differences between them.

Co-authorship intensity also appears to be associated with disciplinary and team-based publication practices. Intensive dyads are more prevalent in fields such as computer science and engineering than in medicine and several life science fields, consistent with the smaller teams in which researchers in the former fields tend to publish \cite{thelwall2022research}. This association is partly inherent to our operationalization of intensity, which assigns less weight to individual co-authorship ties arising from larger teams. Nevertheless, disciplinary affiliation adds relatively little explanatory value once the partners' bibliometric characteristics are considered. This suggests that disciplinary differences in co-authorship intensity should be interpreted, at least in part, in light of differences in the ways researchers organize and disseminate their scientific work.

An important distinction emerges between the predictability of cumulative co-authorship intensity and that of the intensity of the partners' subsequent co-authorship activity. While the intensity of a dyad in its start year provides a strong predictor of its cumulative lifecycle pattern, its ability to predict intensity measured independently over subsequent periods diminishes considerably over time. This distinction follows partly from the cumulative nature of the measure, whereby early co-authored publications continue to contribute to intensity scores long after their publication. However, it also highlights an important limitation of interpreting cumulative intensity as an indication of the current importance of a co-authorship relationship. A dyad may retain a relatively high cumulative intensity even when its co-authored publications no longer constitute a substantial share of the partners' recent co-authored output. Accordingly, the apparent stability of a weighted co-authorship tie over time may reflect the accumulated history of the relationship rather than the persistence of intensive co-authorship.

Our findings further suggest a substantial historical decline in the prevalence of intensive co-authorship. Notably, this decline is observed alongside an increase in the proportion of dyads that repeatedly publish together during their first five years of co-authorship. Thus, repeated co-authorship appears to have become more common in our network, while the relative contribution of individual co-authorship relationships to the partners' overall co-authored output has diminished. This observation is consistent with the increasing prevalence of team science and the growth of researchers' collaborative networks \cite{wuchty2007increasing,lariviere2015team,leahey2016sole}. As researchers publish with more co-authors and in larger teams \cite{wu2019large}, the relative weight attributable to any individual co-authorship tie may decline, even when the absolute volume of co-authored publications does not. Importantly, this does not necessarily imply that contemporary academic collaborations are weaker or less productive than those established in earlier periods. Rather, it suggests that their contribution to the individual researcher's collaborative activity is distributed differently.

These findings have implications for both the study and evaluation of academic collaboration. In scientometric studies, co-authorship intensity is commonly used to characterize relationships between researchers through weighted co-authorship networks. Our results suggest that such weights should be interpreted with consideration of the partners' career stages, publication practices, and the period under investigation. Moreover, the choice between cumulative and period-specific measures of intensity should be guided by the research question: whereas the former reflects the relative contribution of a co-authorship relationship over the partners' publication histories, the latter captures its contribution during a particular period. This distinction is also relevant to research institutions and funding agencies seeking to foster sustained collaborations through different mechanisms \cite{defazio2009funding}. Depending on the objectives of such initiatives, evaluating whether funded researchers continue to publish together may be insufficient to establish whether the collaboration remains a substantial component of their research activity.


This study is not without limitations. First, co-authorship represents only one manifestation of academic collaboration and does not necessarily reflect the intellectual, organizational, or interpersonal importance of a collaborative relationship \cite{lariviere2021investigating,thelwall2020large}. Second, our operationalization of intensity relies on a combination of fractional counting and normalization, which inherently relates intensity to the partners' publication output and team sizes. Future studies could examine the extent to which our findings hold under alternative operationalizations of intensity. Third, the lifecycle analysis focuses on sustained dyads and therefore characterizes intensity among relationships that have demonstrated a degree of persistence, rather than among all dyads. Fourth, although we exclude dyads identified as advisor--advisee pairs, publication-based identification cannot reliably eliminate all supervisory relationships. Nevertheless, the main findings remain largely unchanged when the identified pairs are included. Finally, despite the considerable size and disciplinary diversity of our co-authorship network and the robustness of our findings, the network should not be assumed to be representative of the scientific community as a whole. Although our robustness analyses indicate that the identified lifecycle patterns persist across different degrees of disciplinary orientation, their prevalence and historical evolution may be affected by the composition of the network and the coverage of OpenAlex \cite{delgadoquiros2024completeness}, particularly in earlier periods. Replicating the analysis in networks constructed from specific disciplines could provide a more fine-grained understanding of these phenomena.

Taken together, our findings highlight the importance of distinguishing between the existence, persistence, and intensity of academic co-authorship relationships. Whereas the first two describe whether researchers publish together and for how long, intensity captures the relative contribution of their co-authored publications to their broader collaborative activity. Understanding how these dimensions evolve, both over the lifetime of individual relationships and across historical periods, can provide a more nuanced account of the organization of collaborative scientific research and inform efforts to foster and evaluate academic collaborations.

\section*{Declarations}
\subsection*{Funding}
This research did not receive any specific grant from funding agencies in the public, commercial, or not-for-profit sectors.

\subsection*{Conflicts of interest/Competing interests}
None.

\subsection*{Code and data availability}
The code used for this study is freely available at \url{https://github.com/AmitBengiat/DyadicCollaborations}. The data were retrieved from OpenAlex, which is openly accessible.

\subsection*{Author contribution}
Amit Bengiat: Methodology, Software, Formal analysis, Investigation, Resources, Data Curation, Writing -- Original Draft, Writing -- Review \& Editing, Visualization. \\
Ariel Rosenfeld: Conceptualization, Supervision, Methodology, Validation, Investigation, Writing -- Original Draft, Writing -- Review \& Editing. \\
Teddy Lazebnik: Conceptualization, Methodology, Validation, Formal analysis, Investigation, Writing -- Original Draft, Writing -- Review \& Editing, Visualization, Supervision.

\subsection*{Declaration of generative AI and AI-assisted technologies in the manuscript preparation process}
During the preparation of this work the authors used Claude (Anthropic) to assist in writing the analysis code and to polish the language of the manuscript. After using this tool, the authors reviewed and edited the content as needed and take full responsibility for the content of the published article.

\bibliography{biblio}
\bibliographystyle{unsrt}

\appendix

\section{Measuring Co-authored Output: Detailed}
\label{app:w_correction}

\begin{figure}[!htbp]
\centering
\includegraphics[width=0.75\textwidth]{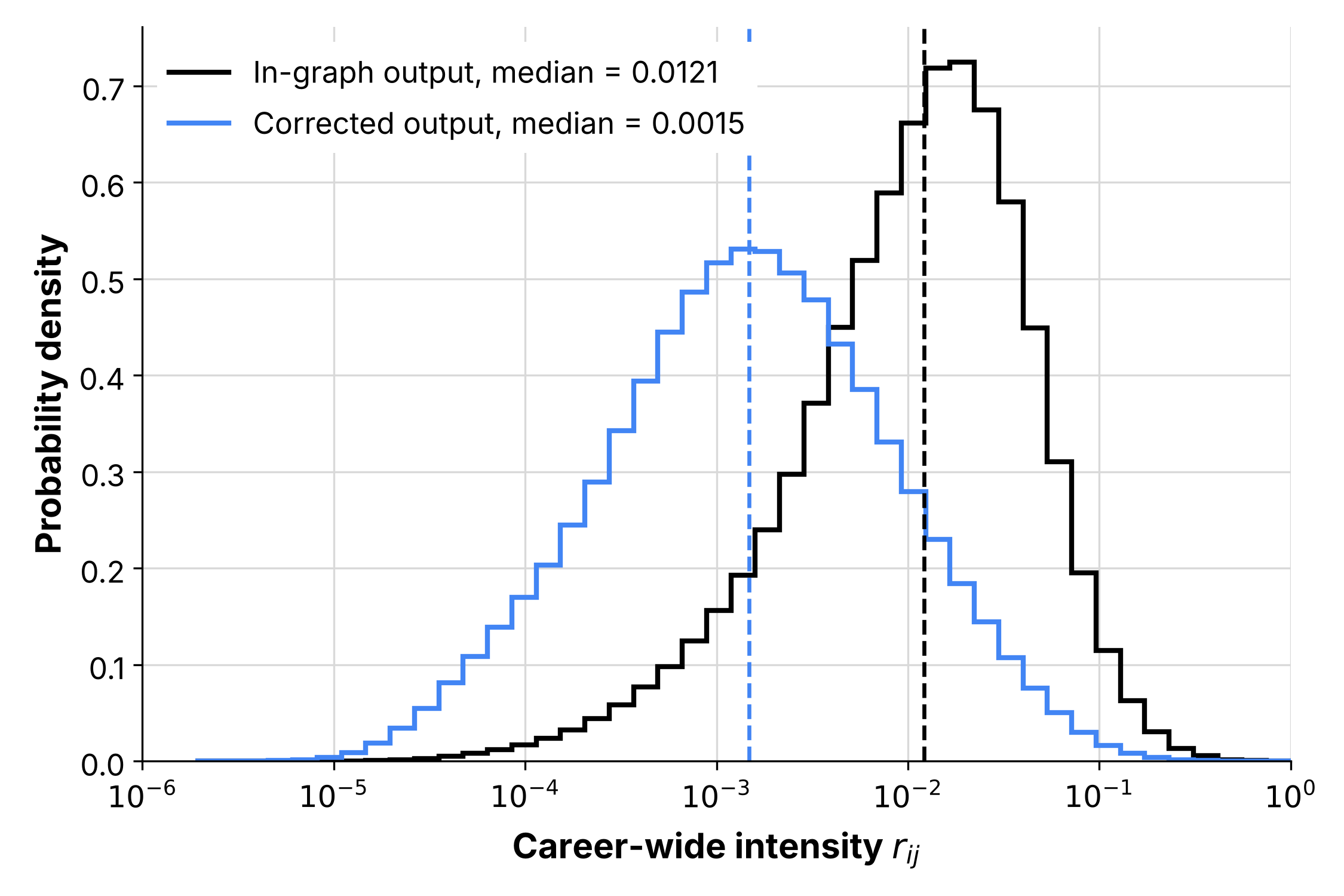}
\caption{Distribution of the career-wide intensity across all dyads with the corrected output (blue) and with the in-graph output (black), on a logarithmic scale. The dashed lines mark the medians.}
\label{fig:dyadic_intensity_ingraph}
\end{figure}

For depth-0 and depth-1 researchers, whose co-authors were all retrieved,
the in-graph output is complete; in fact, it tends to exceed the number of
co-authored publications in their retrieved records (median ratio $1.21$ for
depth-1 researchers), a discrepancy addressed by the corrections below. For depth-2 researchers, in contrast, the in-graph output amounted to a median of only $6.5\%$ of the co-authored publications in their records in the dyad's start year. This median was computed on a stratified random sample of $20{,}763$ dyads with at least five active years, drawn before the exclusion of the advisor--advisee pairs. For $86\%$ of these researchers, the in-graph output amounted to less than
half of them. Since depth-2 researchers are typically paired with a depth-0
or depth-1 partner, and since intensity depends on the square root of each
partner's output, this underestimate inflates the initial intensity of
such a dyad by a factor of about four ($1/\sqrt{0.065} \approx 3.9$). Across all the dyads, the in-graph output yields a median career-wide intensity about eight times higher than the corrected output (Figure~\ref{fig:dyadic_intensity_ingraph}).

To estimate the completeness of the records, we drew a sample of
researchers consisting of all $89$ seed researchers and random samples of
$3{,}000$ depth-1 researchers (out of $24{,}419$) and $10{,}000$ depth-2
researchers. For each of them, we selected up to $20$ co-authorship edges at
random and checked, for every co-authored publication stored on these edges,
whether it appears in the researcher's own record, matching by OpenAlex
work identifier or by normalized title (of at least $15$ characters). The
share found, $\hat{p}(P, d)$, was computed for each BFS depth $d$ and each of
seven publication periods $P$ (before 1990, 1990--1999, 2000--2004,
2005--2009, 2010--2014, 2015--2019, and 2020 onward), and each co-authored
publication of a depth-$d$ researcher published in period $P$ was counted
with weight $1/\hat{p}(P, d)$. Of the $164{,}759$ co-authored publications
checked, $80.0\%$ were found. The share found was lowest for publications
from 2000--2004 ($55.1$--$71.6\%$, depending on depth) and highest for those
published before 1990 or from 2020 onward ($81.0$--$87.1\%$), and it was
highest for depth-2 researchers in every period, so that the weights ranged
from $1.15$ to $1.82$. The only cell with fewer than $200$ checks (depth-0
publications before 1990) was assigned the share pooled over all depths in
that period, and $\hat{p}$ was bounded from below by $0.25$, a bound that
was not reached in any cell. Since every co-authorship edge corresponds to
at least one observed publication, the corrected output is not allowed to
fall below the in-graph output.

The corrected output was estimated from the co-authorship edges alone and
was not calibrated against any external count. As a validation, we
compared it, before the in-graph lower bound was applied, with the number
of co-authored publications that OpenAlex reports for each researcher,
excluding researchers for whom this number is zero. For depth-2
researchers, who make up $99.2\%$ of the network, the median ratio is
$1.05$; for depth-1 and depth-0 researchers it is lower ($0.88$ and
$0.79$). These researchers are more prolific (a median of $31$ and $95$
co-authored entries in their records, compared with $18$ at depth 2). A larger share of their entries are also duplicates ($4.5\%$ and $9.9\%$ at the
median, compared with none at depth 2), which our correction removes but
the count reported by OpenAlex presumably includes.

Measuring each partner's output from their own record also removes the
dependence of the lifecycle patterns on the round of the expansion. With the
in-graph output, HI dyads make up $4.5\%$ of the dyads of a depth-1 and a
depth-2 researcher, which account for $88\%$ of the $\tau = 5$ sample, but
only $0.5\%$ of those of two depth-1 researchers. The larger of the two
partners' BFS depths is accordingly associated with the cluster
(Kruskal--Wallis $\eta^2 = 0.022$). With the corrected output, HI dyads make
up $1.9\%$ of both groups, and the association nearly vanishes ($\eta^2 =
0.002$).

\section{Lifecycle Clustering: Details}
\label{app:clustering}

\subsection{Selection of the number of clusters}
\label{app:elbow}

\begin{figure}[!htbp]
    \centering
    \begin{subfigure}[b]{0.32\textwidth}
        \centering
        \includegraphics[width=\textwidth]{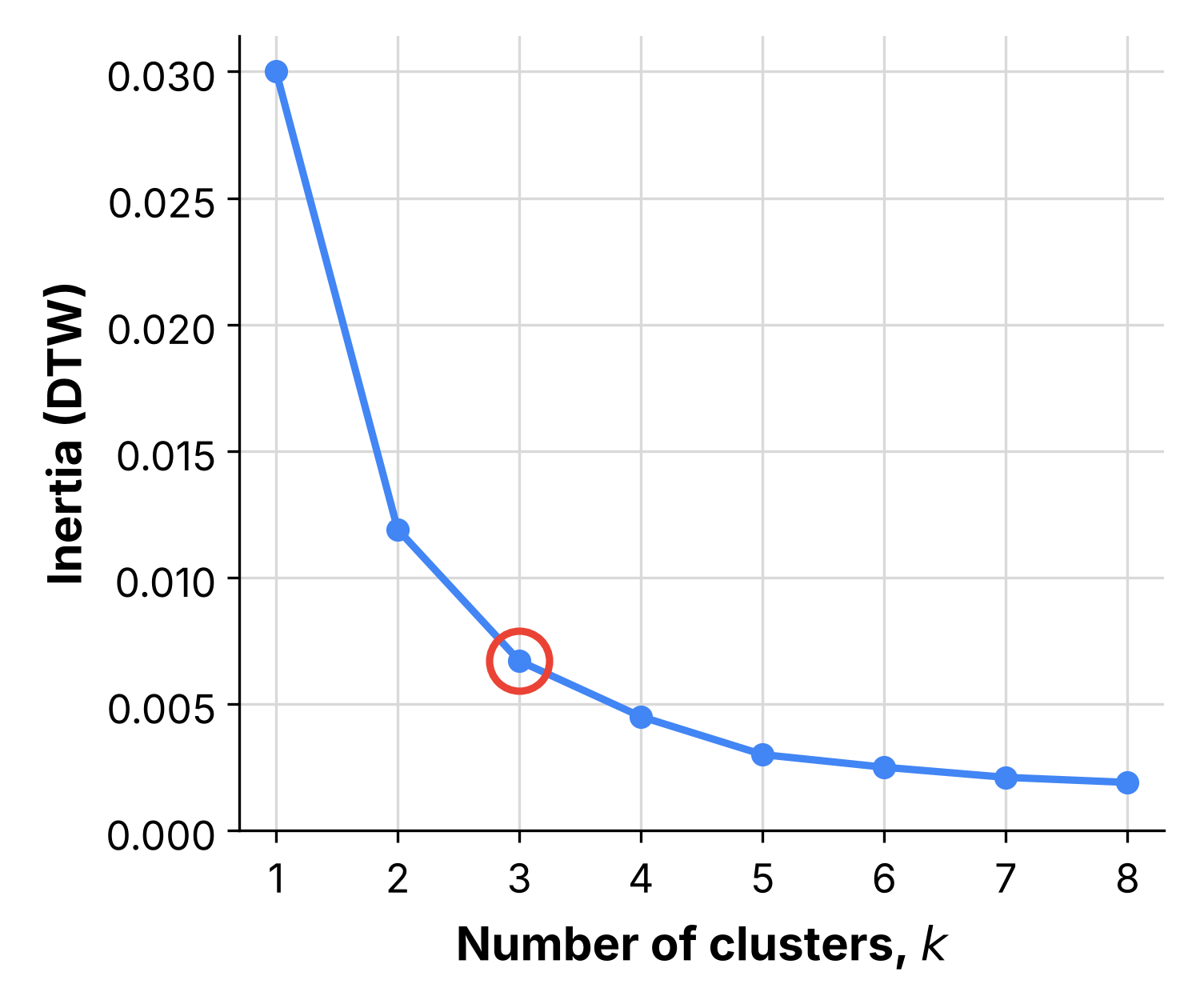}
        \caption{$\tau = 5$}
        \label{fig:elbow_tau5}
    \end{subfigure}
    \hfill
    \begin{subfigure}[b]{0.32\textwidth}
        \centering
        \includegraphics[width=\textwidth]{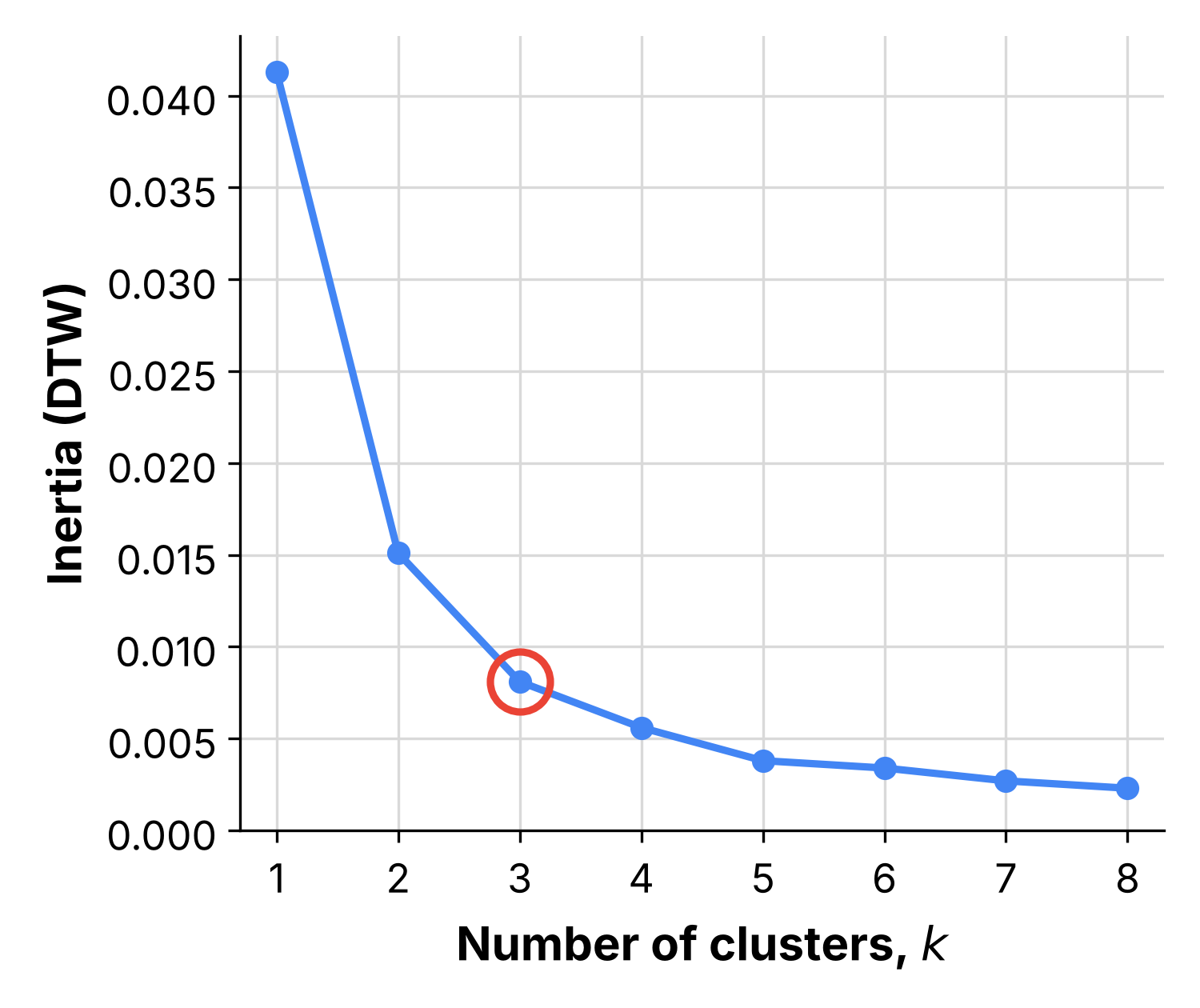}
        \caption{$\tau = 8$}
        \label{fig:elbow_tau8}
    \end{subfigure}
    \hfill
    \begin{subfigure}[b]{0.32\textwidth}
        \centering
        \includegraphics[width=\textwidth]{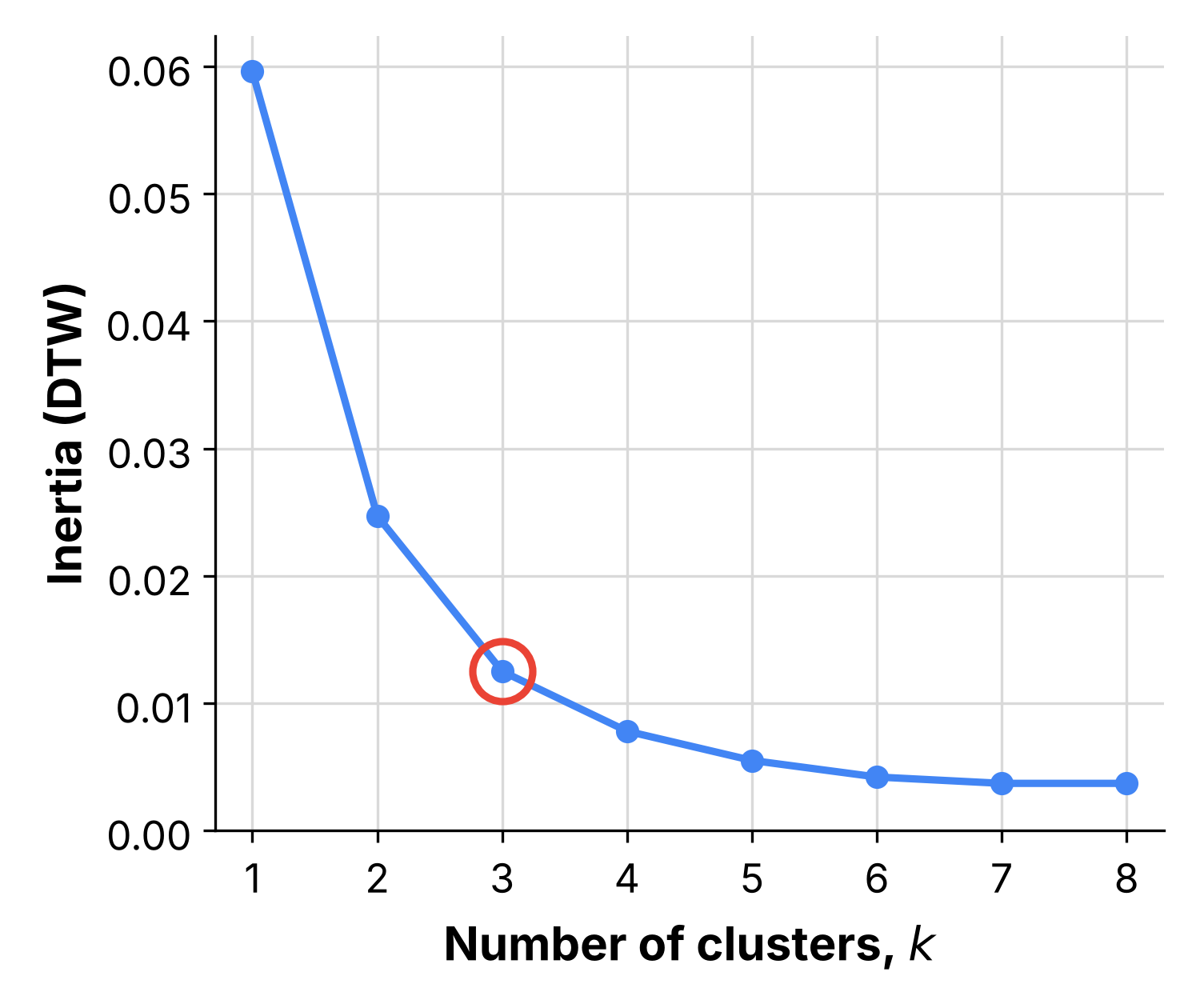}
        \caption{$\tau = 10$}
        \label{fig:elbow_tau10}
    \end{subfigure}
    \caption{Elbow scans for the selection of the number of lifecycle clusters. The circle marks the selected number of clusters.}
    \label{fig:elbow}
\end{figure}

For each value of $\tau$, the number of lifecycle clusters was selected with
the elbow method. We computed the DTW inertia of
time-series $k$-means for $k \in \{1, \ldots, 8\}$ on a random subsample of
$5{,}000$ trajectories and selected the $k$ whose point on the inertia curve
lies farthest from the straight line joining the curve's endpoints ($k=1$ and $k=8$). We refer to this distance as the \textit{elbow distance}. The
final model was then refitted on all the trajectories with the
selected $k$. For all three thresholds, the criterion selects $k = 3$
(Figure~\ref{fig:elbow}); with five active years, three clusters reduce the
DTW inertia by $78\%$ relative to a single cluster, whereas each additional
cluster yields only a small further reduction. Since, as shown in
Section~\ref{sec:lifecycle_results}, the clusters differ mainly in level,
the choice between
adjacent values of $k$ can be close (Table~\ref{tab:advisor_sweep}).
Repeating the scan for $\tau = 5$ on ten random subsamples of $5{,}000$
trajectories, the criterion selects three clusters in nine of them and two
in the tenth, by a margin of $4.6\%$. With the full sample, including the
identified advisor--advisee pairs, it selects three clusters in all ten.

\subsection{Clusters with at least eight and ten active years}
\label{app:tau}

\begin{figure}[!htbp]
    \centering
    \includegraphics[width=0.85\textwidth]{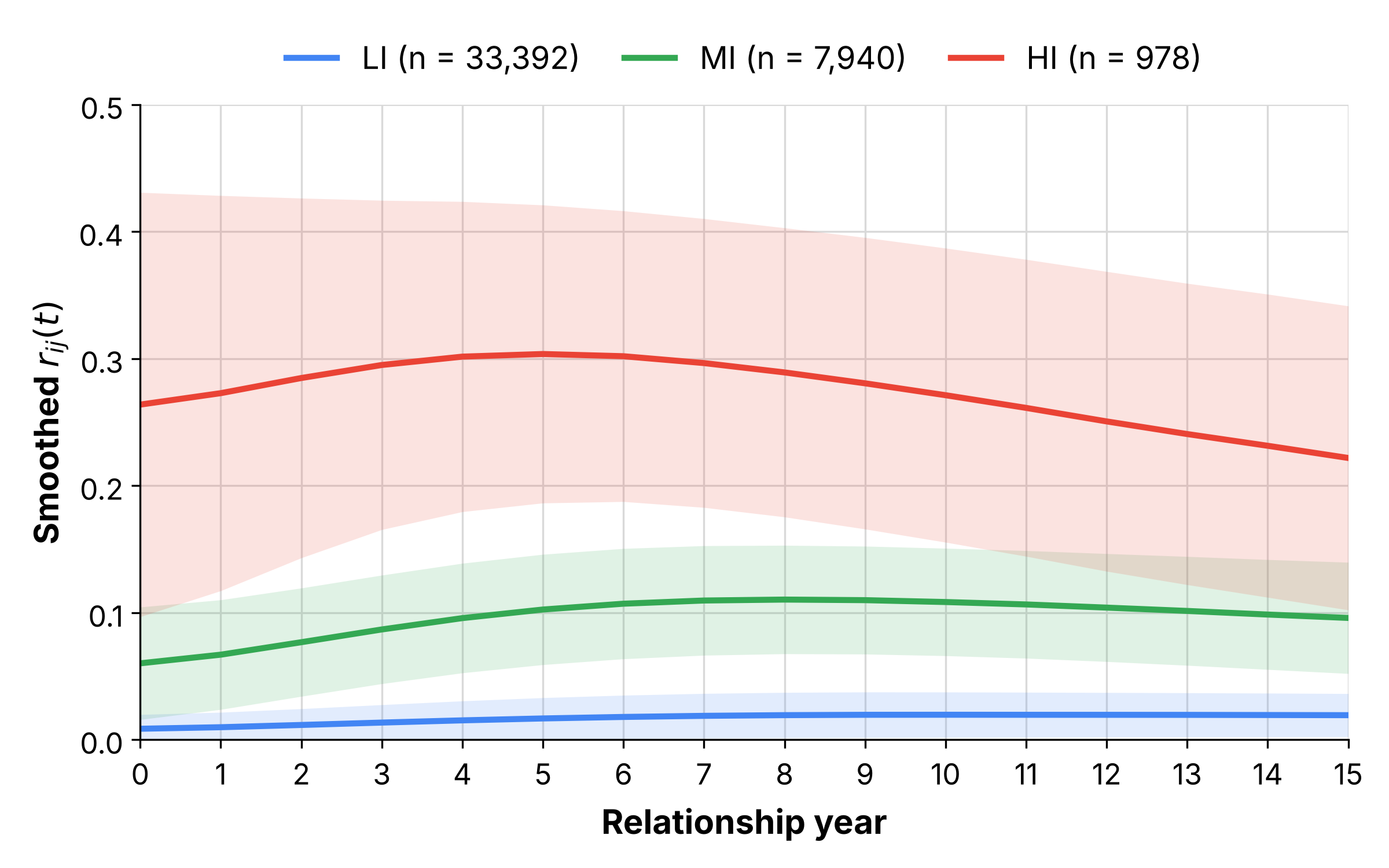}
    \caption{Lifecycle clusters of the dyads with at least eight active years. Lines show the mean smoothed intensity, and shaded areas show $\pm 1$ standard deviation.}
    \label{fig:lifecycle_tau8}
\end{figure}

\begin{figure}[!htbp]
    \centering
    \includegraphics[width=0.85\textwidth]{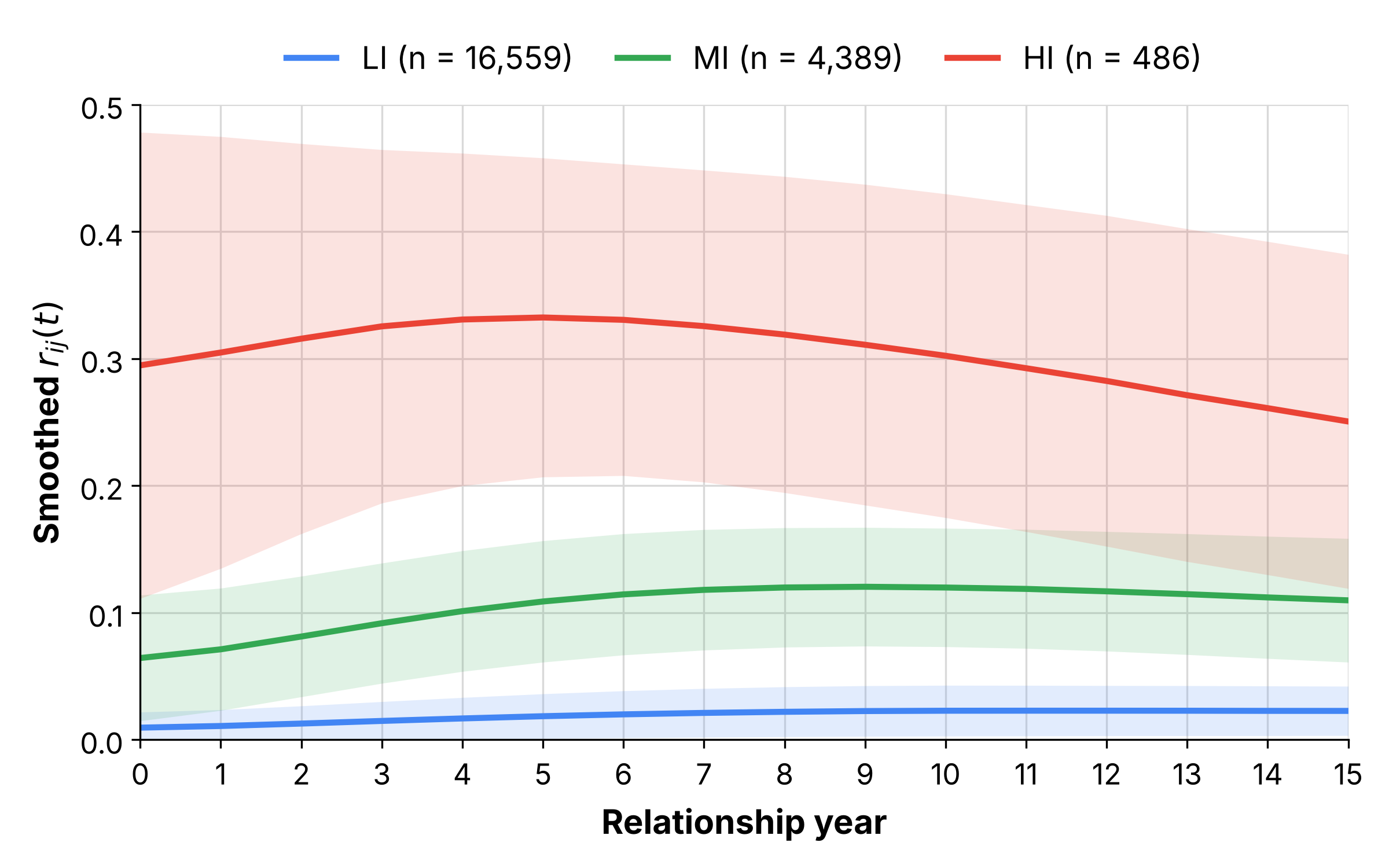}
    \caption{Lifecycle clusters of the dyads with at least ten active years. Lines show the mean smoothed intensity, and shaded areas show $\pm 1$ standard deviation.}
    \label{fig:lifecycle_tau10}
\end{figure}

With at least $\tau = 8$ and $10$ active years, $52{,}645$ and $26{,}290$
dyads qualify, of which $19.6\%$ and $18.5\%$ are identified as
advisor--advisee pairs, leaving $42{,}310$ and $21{,}434$ dyads. The elbow
criterion again selects three clusters with the same shape and order
(Figures~\ref{fig:lifecycle_tau8} and~\ref{fig:lifecycle_tau10}). LI
contains $78.9\%$ and $77.3\%$ of the dyads, starts at $0.009$, peaks at
$0.020$ and $0.023$ at relationship years $10$ and $11$, and then remains nearly flat
(declines of $2\%$ and $1\%$). MI ($18.8\%$ and $20.5\%$) starts at
$0.060$ and $0.064$, peaks at $0.110$ and $0.120$ at relationship years $8$ and $9$,
and declines by $13\%$ and $9\%$. HI ($2.3\%$ in both) starts at $0.264$
and $0.295$, peaks at $0.304$ and $0.332$ at relationship year $5$, and declines by
$27\%$ and $25\%$, to $0.222$ and $0.251$ at relationship year $15$. $25{,}146$ ($59.4\%$) and $15{,}440$
($72.0\%$) of these dyads have complete trajectories.

\section{Final Intensity and Relationship Length}
\label{app:terminal}
The \textit{final intensity} of a dyad is Eq.~\eqref{eq:cumulative} at its end year, $e_{ij} = \min\{Y_{\max}, \ell_i, \ell_j\}$, where $\ell_i$ is the year of $i$'s last publication if $i$ is retired (Section~\ref{sec:lifecycle_clustering}). The \textit{relationship length}, $e_{ij} - t_0^{ij} + 1$, counts the years from the start year to the end year, whether or not the partners still publish together.

\begin{figure}[!htbp]
    \centering
    \includegraphics[width=0.85\textwidth]{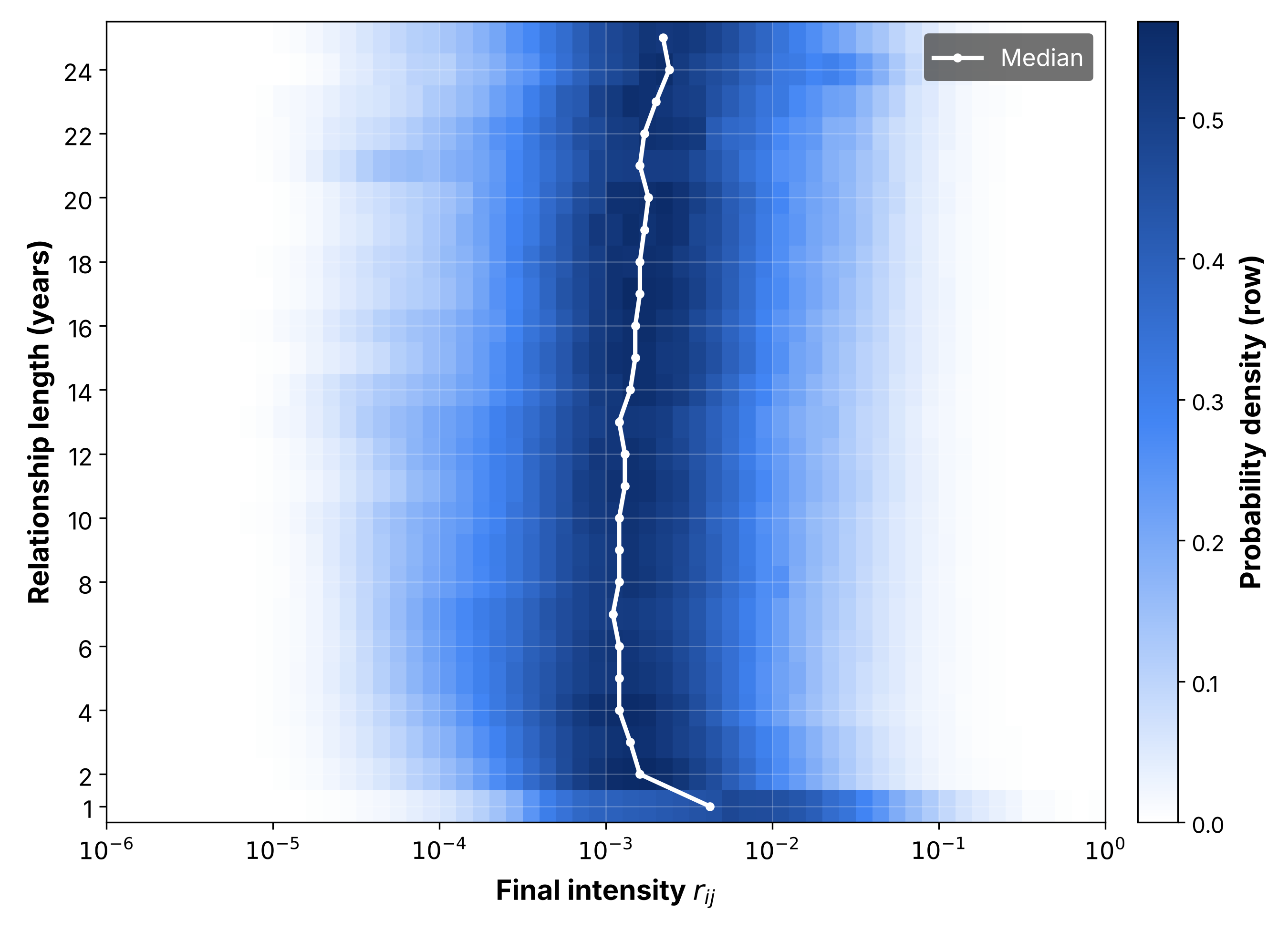}
    \caption{Distribution of the final intensity by relationship length (lengths of $25$ years or more are pooled). The white line marks the median of each row.}
    \label{fig:terminal_by_length}
\end{figure}

Of the $5{,}476{,}564$ dyads with at least one co-authored publication up to their
end year, $25.3\%$ ended because a partner retired; overall, $32.6\%$ of the
researchers met the retirement criterion. The final intensity is
log-normally distributed ($R^2 = 0.998$; median $0.0015$) and varies little
with the length of the relationship (Figure~\ref{fig:terminal_by_length}). Dyads that lasted between $2$ and $16$ years have median final
intensities between $0.0011$ and $0.0016$, and relationships of more than two
decades reach medians of only $0.0016$--$0.0024$. The single exception is
the one-year relationship ($11.8\%$ of the dyads), whose median is $0.0042$.
Dyads that ended with a partner's retirement have a higher final
intensity (median $0.0042$) than those still active at the data cutoff
($0.0012$).

\section{Robustness Analyses}
\label{app:robustness}

\subsection{Minimum number of active years}
\label{app:rob_tau}

\begin{figure}[!htbp]
    \centering
    \begin{subfigure}[b]{0.49\textwidth}
        \centering
        \includegraphics[width=\textwidth]{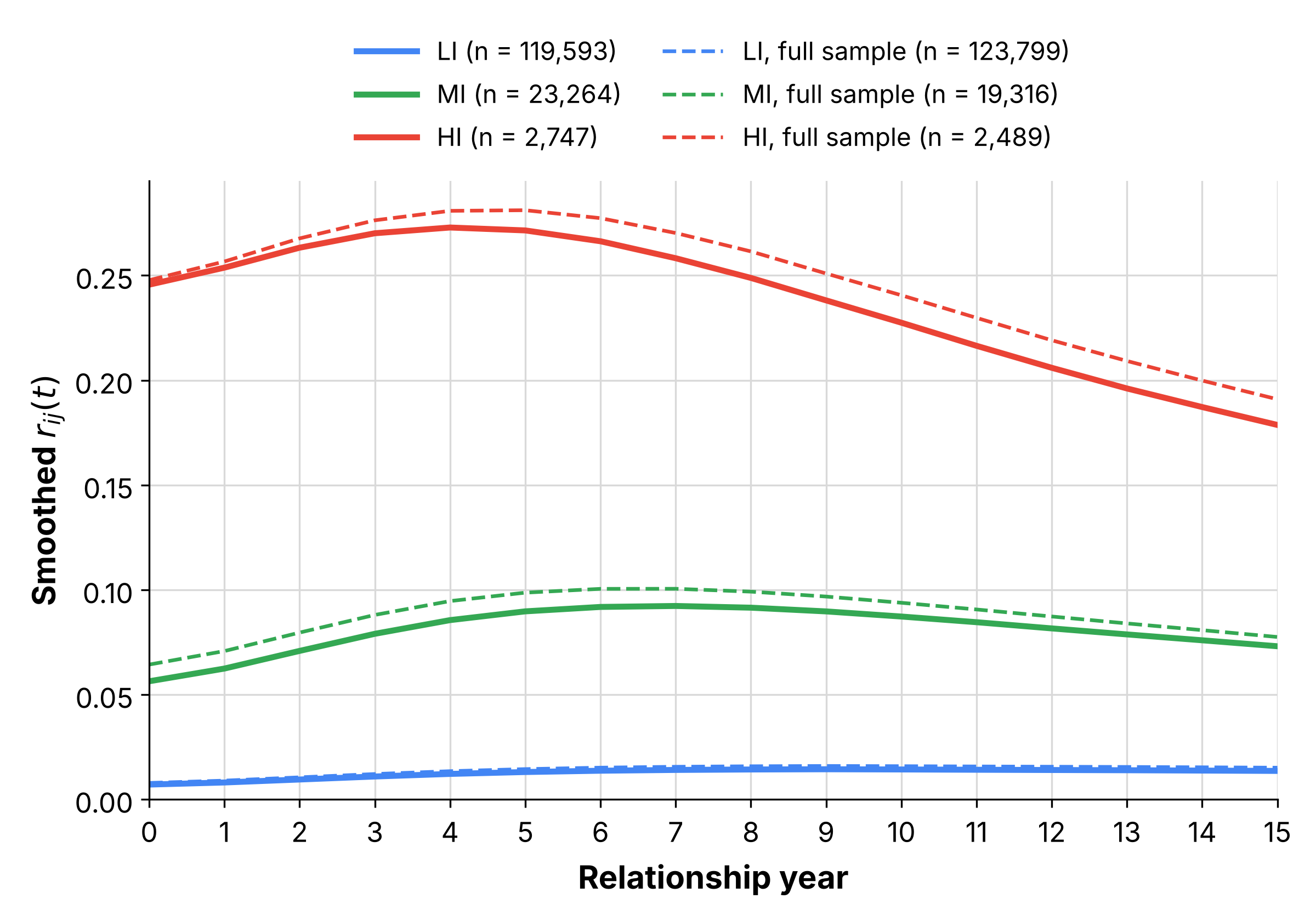}
        \caption{Five active years}
        \label{fig:advisor_tau5}
    \end{subfigure}
    \hfill
    \begin{subfigure}[b]{0.49\textwidth}
        \centering
        \includegraphics[width=\textwidth]{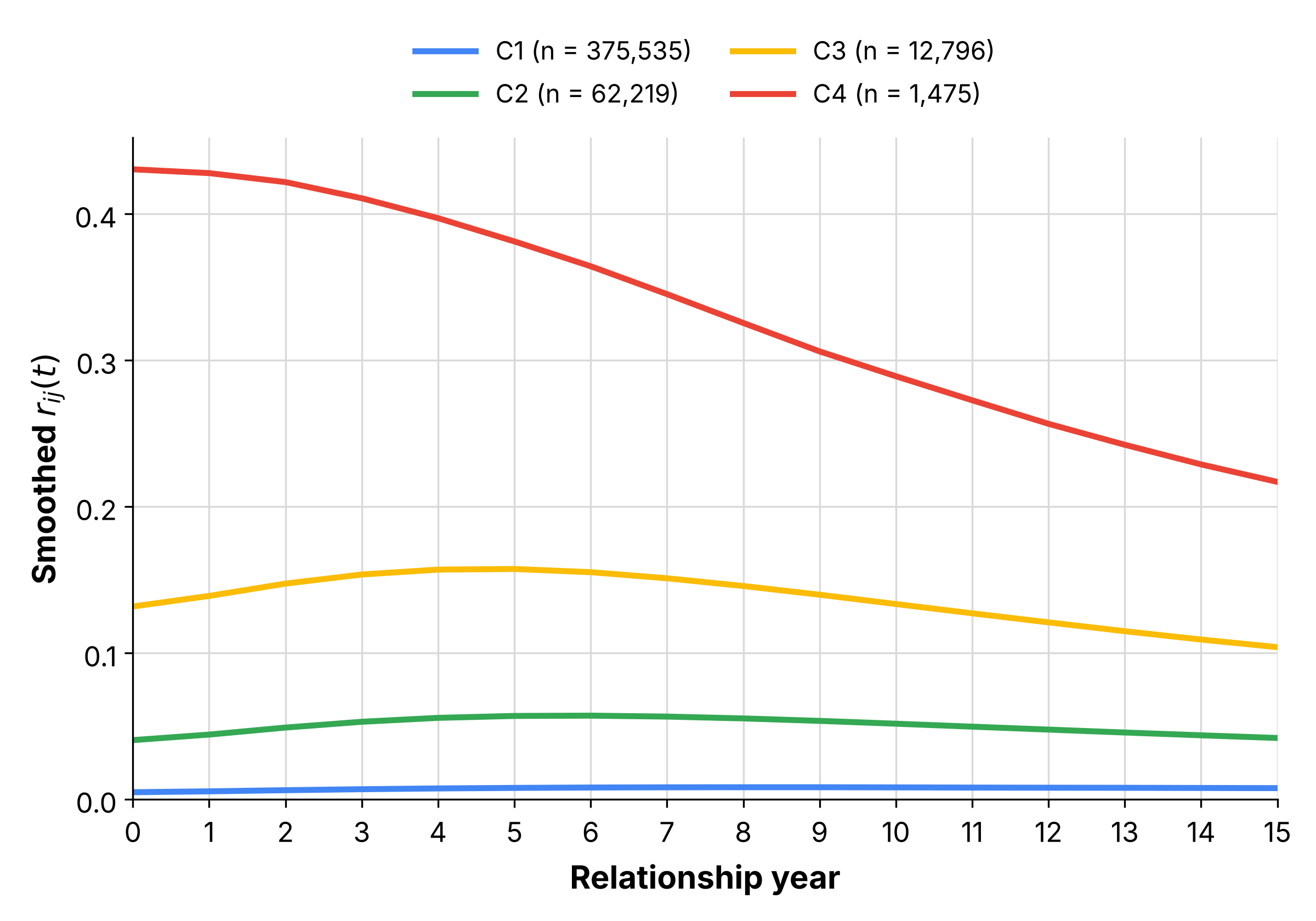}
        \caption{Three active years}
        \label{fig:advisor_tau3}
    \end{subfigure}
    \\[1em]
    \begin{subfigure}[b]{0.6\textwidth}
        \centering
        \includegraphics[width=\textwidth]{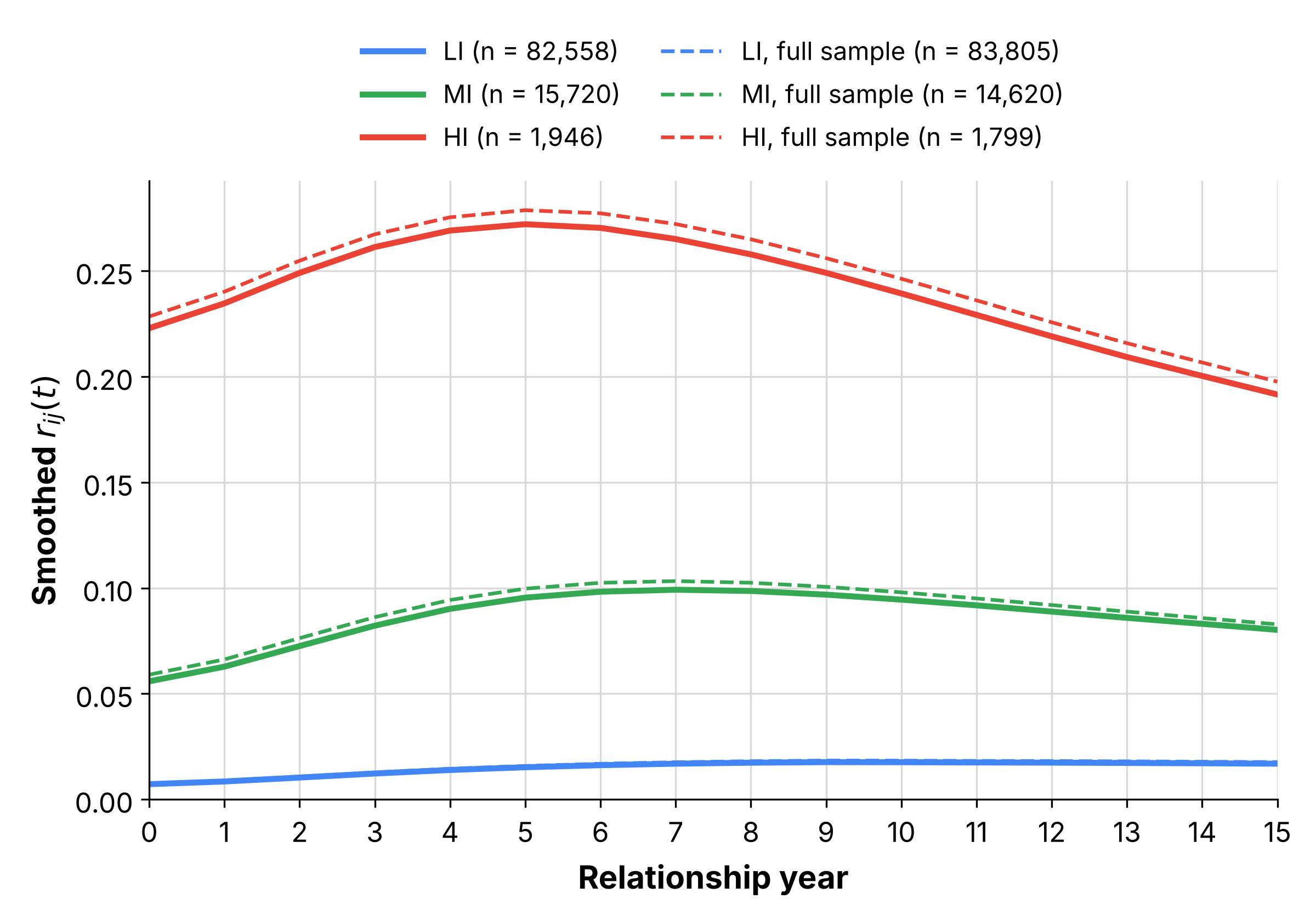}
        \caption{Five active years within six consecutive years}
        \label{fig:advisor_cont}
    \end{subfigure}
    \caption{Lifecycle clusters without the identified advisor--advisee pairs (solid). In (a) and (c), the dashed lines show the clusters of the same dyads in the clustering of the full sample.}
    \label{fig:advisor}
\end{figure}

\paragraph{Thresholds of active years.} The main clustering, without the
identified pairs, was repeated for every threshold from three to fifteen
active years, with the procedure of the main analysis and the number of
clusters selected by the elbow criterion (Table~\ref{tab:advisor_sweep}).
For every threshold from four to fifteen, the criterion selects three
clusters, ordered by level as in the main analysis, with an earlier peak and
a steeper decline at a higher level (Figure~\ref{fig:advisor}a). For the
thresholds with a clustering of the full sample ($\tau = 5$, $8$, and $10$), $96.8$--$99.4\%$ of the dyads retain the
label they have in that clustering (adjusted Rand index $0.86$--$0.99$), and
no dyad moves between LI and HI. As the threshold increases, the peaks occur
later and the declines become shallower (Figures~\ref{fig:lifecycle_tau8}
and~\ref{fig:lifecycle_tau10}); with
eleven or more active years, the LI trajectory is still rising at relationship year $15$.
The elbow distance of the selected number of clusters exceeds that of the
runner-up by $2.3$--$11.0\%$. With three active years, the criterion selects
four clusters by a narrow margin (the elbow distance of three clusters is
$1.9\%$ lower). The four clusters are ordered by level and resemble those of the four-cluster solution with five active years. Their mean initial intensities are
$0.005$, $0.040$, $0.132$, and $0.431$, their peaks occur at relationship years $8$, $6$,
$5$, and $0$, and their declines from the peak to relationship year $15$ amount to $7\%$,
$27\%$, $34\%$, and $50\%$ (Figure~\ref{fig:advisor}b). Compared with five
active years, the peaks occur earlier and the declines of the three upper
clusters are steeper, the reverse of the change with eight and ten active years. This presumably happens because more of these dyads stop
publishing together early, after which their intensity declines as both
partners' output keeps growing.

\begin{table}[!htbp]
\centering
\small
\caption{Lifecycle clustering by the minimum number of active years, $\tau$. Removed: share of the dyads identified as advisor--advisee pairs; Runner-up: the next-best $k$ and how much lower its elbow distance is.}
\label{tab:advisor_sweep}
\begin{tabular}{ccccc}
\hline
$\boldsymbol{\tau}$ & \textbf{Removed (\%)} & \textbf{Dyads} & $\boldsymbol{k}$ & \textbf{Runner-up} \\
\hline
3  & 23.3     & 452{,}025 & 4 & $k = 3$, $1.9\%$ lower \\
4  & 23.1     & 243{,}162 & 3 & $k = 2$, $6.6\%$ lower \\
5  & 22.6     & 145{,}604 & 3 & $k = 2$, $8.1\%$ lower \\
6  & 21.7     & 92{,}905 & 3 & $k = 4$, $11.0\%$ lower \\
7  & 20.5     & 61{,}652 & 3 & $k = 2$, $5.5\%$ lower \\
8  & 19.6     & 42{,}310 & 3 & $k = 2$, $6.5\%$ lower \\
9  & 19.0     & 29{,}782 & 3 & $k = 2$, $4.2\%$ lower \\
10 & 18.5     & 21{,}434 & 3 & $k = 4$, $10.4\%$ lower \\
11 & 18.2     & 15{,}784 & 3 & $k = 2$, $8.1\%$ lower \\
12 & 18.1     & 11{,}751 & 3 & $k = 2$, $6.9\%$ lower \\
13 & 18.2     & 8{,}840 & 3 & $k = 2$, $6.1\%$ lower \\
14 & 18.1     & 6{,}617 & 3 & $k = 2$, $2.3\%$ lower \\
15 & 18.3     & 4{,}938 & 3 & $k = 2$, $6.6\%$ lower \\
\hline
\end{tabular}
\end{table}

\paragraph{Consecutive active years.} The threshold counts active years
regardless of the gaps between them. To test whether the patterns depend on
dyads whose active years are spread over long periods, we retained the
$130{,}522$ dyads with at least five active years ($69.4\%$ of all such
dyads) that have five active years within some six consecutive years of their history. These dyads have at most one year without a co-authored publication between their active years.
We then removed the $30{,}298$ of them identified as advisor--advisee pairs.
On the remaining $100{,}224$ dyads, the elbow criterion selects three clusters (by a margin of $5.5\%$). Of the LI dyads, $98.5\%$ retain the label they have in the clustering of the full sample, as do $99\%$ of the MI and all of the HI dyads (adjusted Rand index $0.94$). The clusters follow the same course (Figure~\ref{fig:advisor}c). The LI trajectory rises by $145\%$ and then declines by $4\%$, the MI trajectory rises by $78\%$ until relationship year $7$ and then declines by $19\%$, and the HI trajectory rises by $22\%$ until relationship year $5$ and then declines by $30\%$.

\subsection{Trajectory length, time warping, and period}
\label{app:rob_complete}

\begin{figure}[!htbp]
    \centering
    \includegraphics[width=0.85\textwidth]{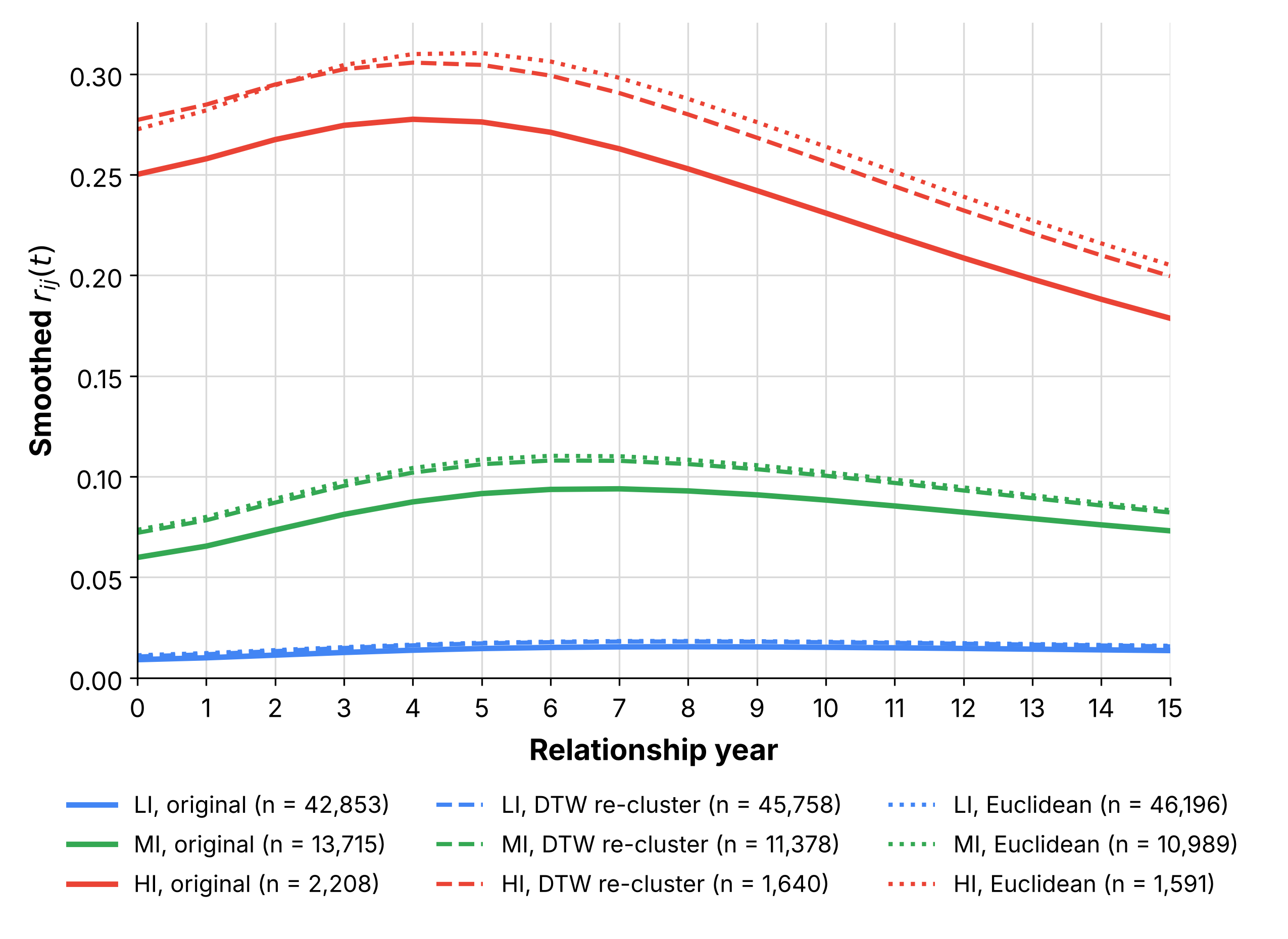}
    \caption{Mean trajectories of the dyads with complete trajectories under the original assignment (solid) and after re-clustering these dyads alone with DTW (dashed) and Euclidean (dotted) $k$-means.}
    \label{fig:complete_trajectories}
\end{figure}

Re-clustering only the $58{,}776$ dyads with complete trajectories ($40.4\%$ of the sustained dyads) with the same procedure again selects
three clusters (the elbow distance of four clusters is $9.3\%$ lower) and
reproduces the three patterns (Figure~\ref{fig:complete_trajectories}).
Overall, $94.1\%$ of these dyads retain their label (adjusted Rand index
$0.80$, normalized mutual information $0.72$). Ordinary Euclidean $k$-means,
which involves no time warping, yields similar results ($93.3\%$ agreement, adjusted Rand index $0.77$), and the two re-clusterings agree
with each other on $98.2\%$ of the dyads (adjusted Rand index $0.94$). All
reassignments are between adjacent clusters, and nearly all of them to the lower one, with $21.2\%$ of the MI dyads moving to LI and $25.9\%$ of the HI dyads to MI; no dyad moves between LI and HI. The mean trajectories of
the new clusters lie above those of the corresponding original clusters (Figure~\ref{fig:complete_trajectories}). Agreement is similar in
every start decade with at least $100$ such dyads, from the 1960s to
the 2010s ($89.5$--$95.4\%$; adjusted Rand index $0.70$--$0.80$). In the complete trajectories, the LI trajectory rises by $71\%$ until a peak at relationship year $8$ and then declines by $12\%$. The MI trajectory rises by $57\%$ until relationship year $7$ and declines by $22\%$, and the HI trajectory rises by only $11\%$ until relationship year $4$ and declines by $36\%$ by relationship year $15$.

\subsection{Smoothing parameter and number of clusters}
\label{app:rob_alpha}

\begin{figure}[!htbp]
    \centering
    \begin{subfigure}[b]{0.32\textwidth}
        \centering
        \includegraphics[width=\textwidth]{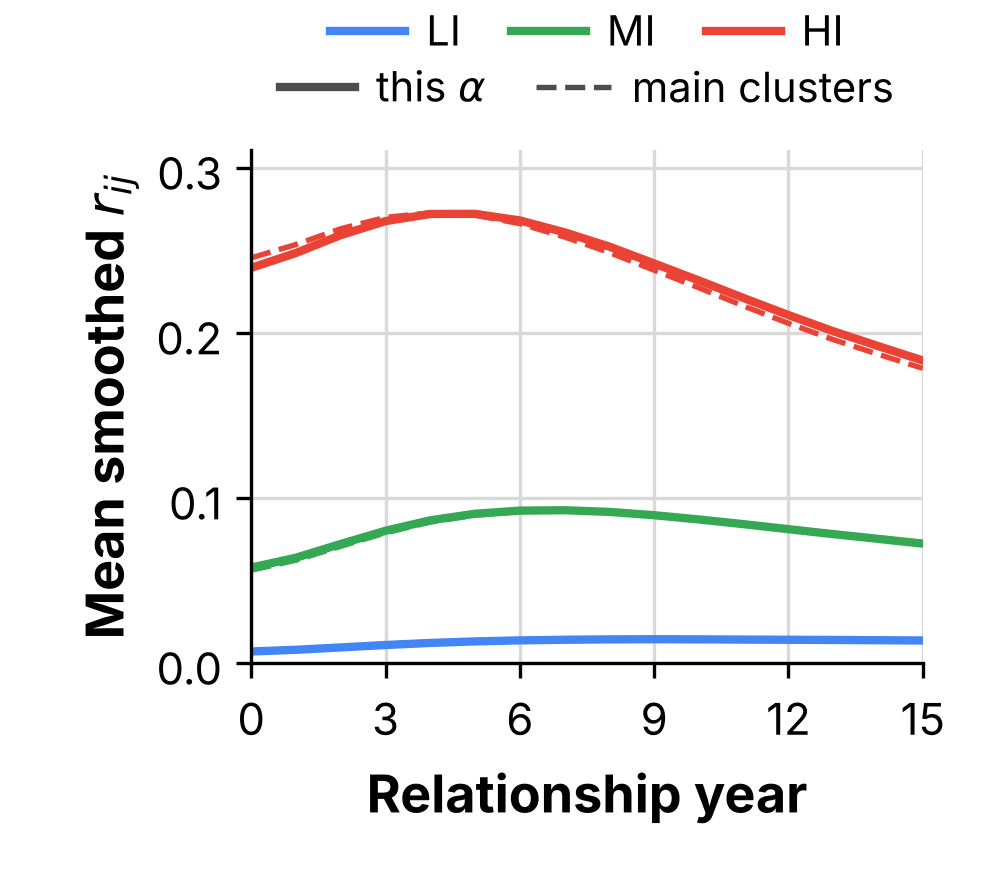}
        \caption{$\alpha = 0.3$ (baseline)}
        \label{fig:alpha_k_03}
    \end{subfigure}
    \hfill
    \begin{subfigure}[b]{0.32\textwidth}
        \centering
        \includegraphics[width=\textwidth]{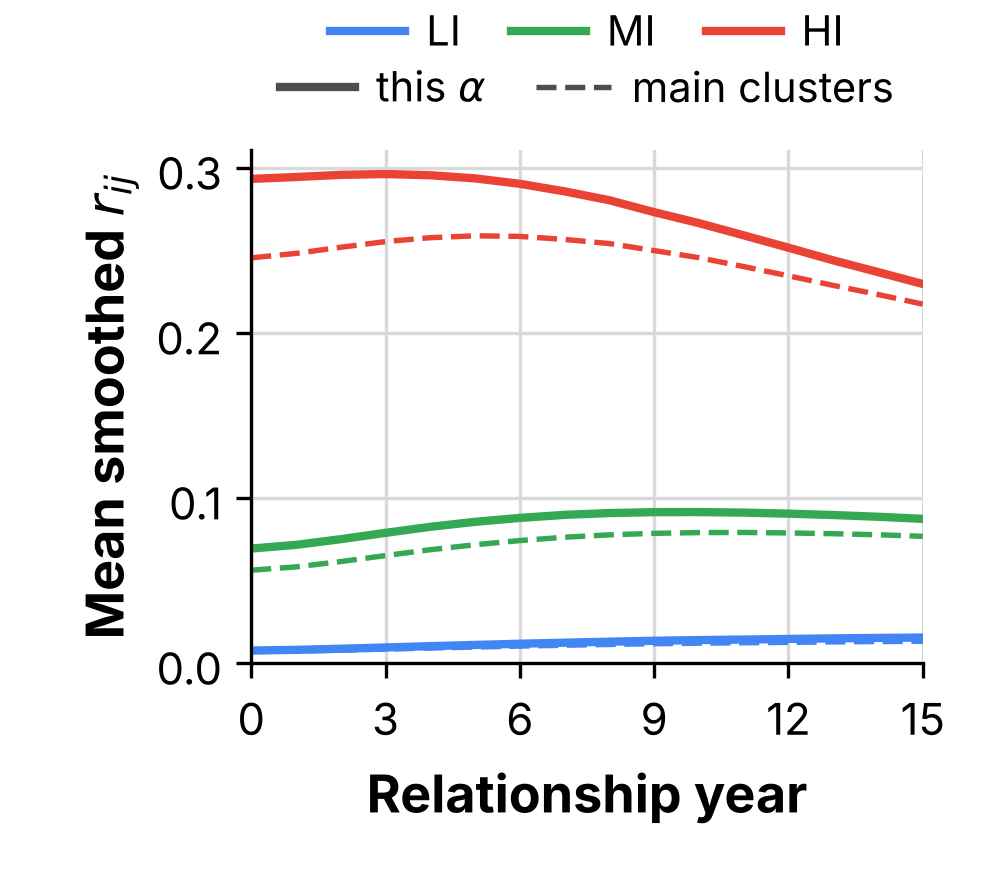}
        \caption{$\alpha = 0.1$}
        \label{fig:alpha_k_01}
    \end{subfigure}
    \hfill
    \begin{subfigure}[b]{0.32\textwidth}
        \centering
        \includegraphics[width=\textwidth]{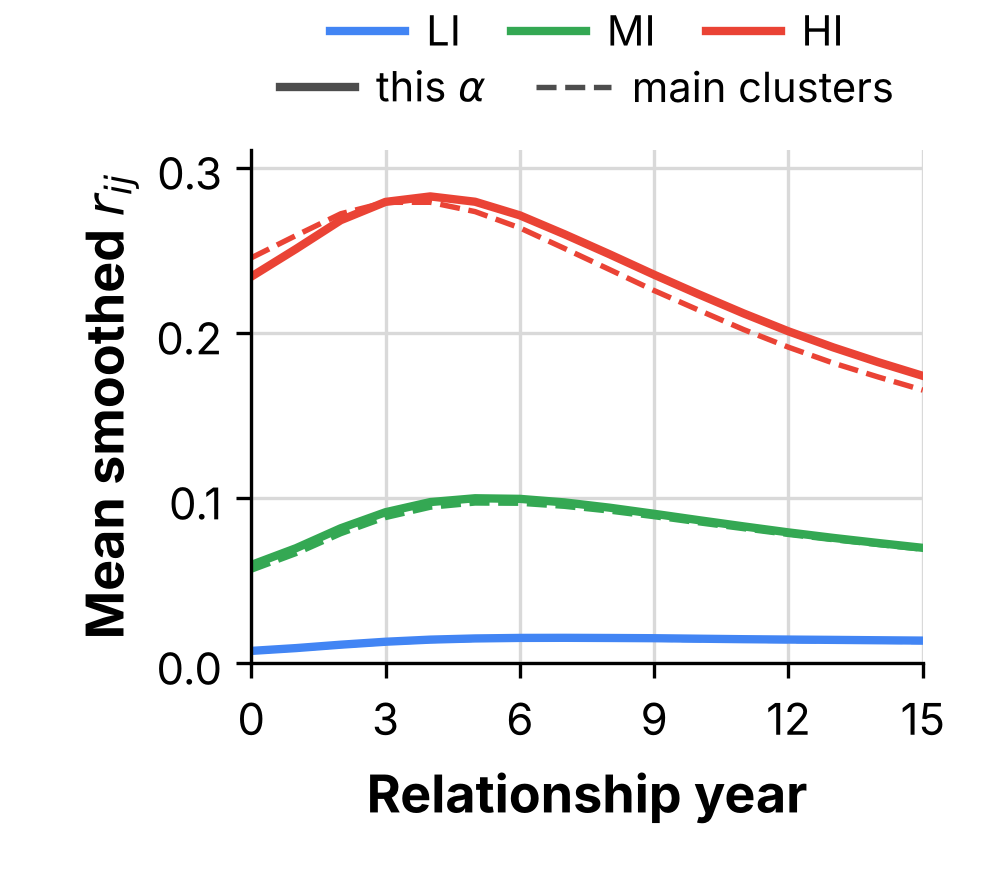}
        \caption{$\alpha = 0.5$}
        \label{fig:alpha_k_05}
    \end{subfigure}
    \\[1em]
    \begin{subfigure}[b]{0.32\textwidth}
        \centering
        \includegraphics[width=\textwidth]{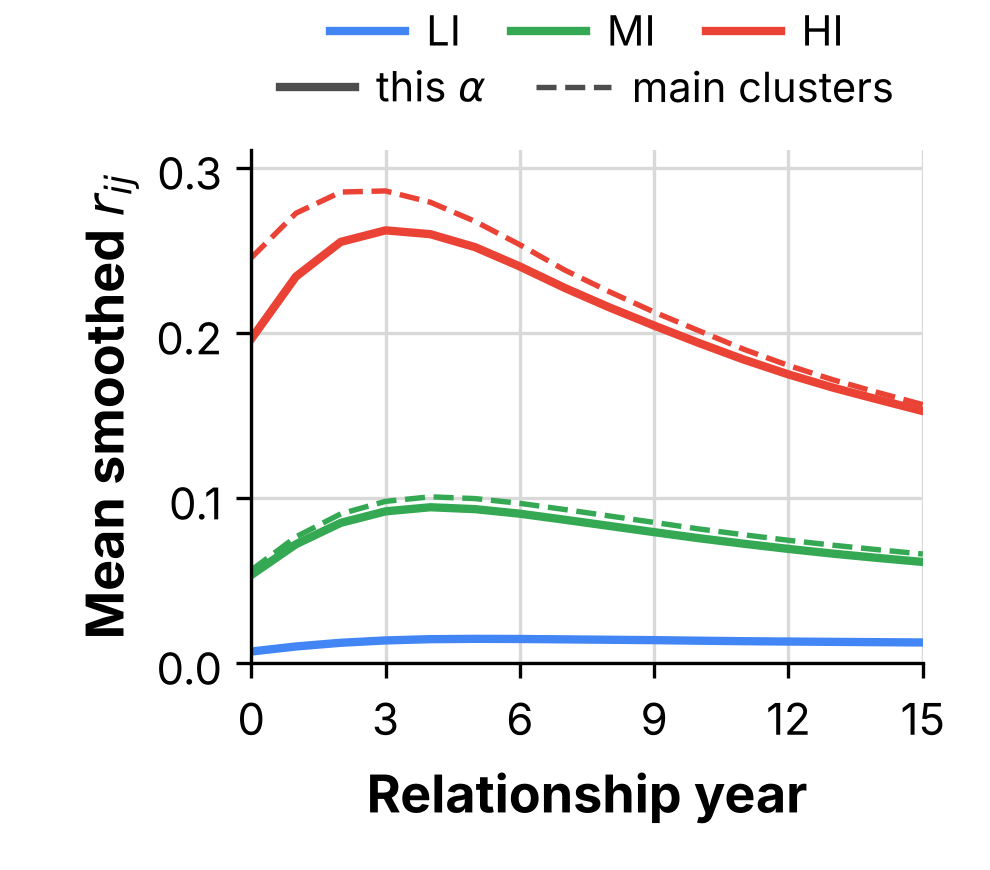}
        \caption{$\alpha = 1$ (no smoothing)}
        \label{fig:alpha_k_1}
    \end{subfigure}
    \hspace{2em}
    \begin{subfigure}[b]{0.32\textwidth}
        \centering
        \includegraphics[width=\textwidth]{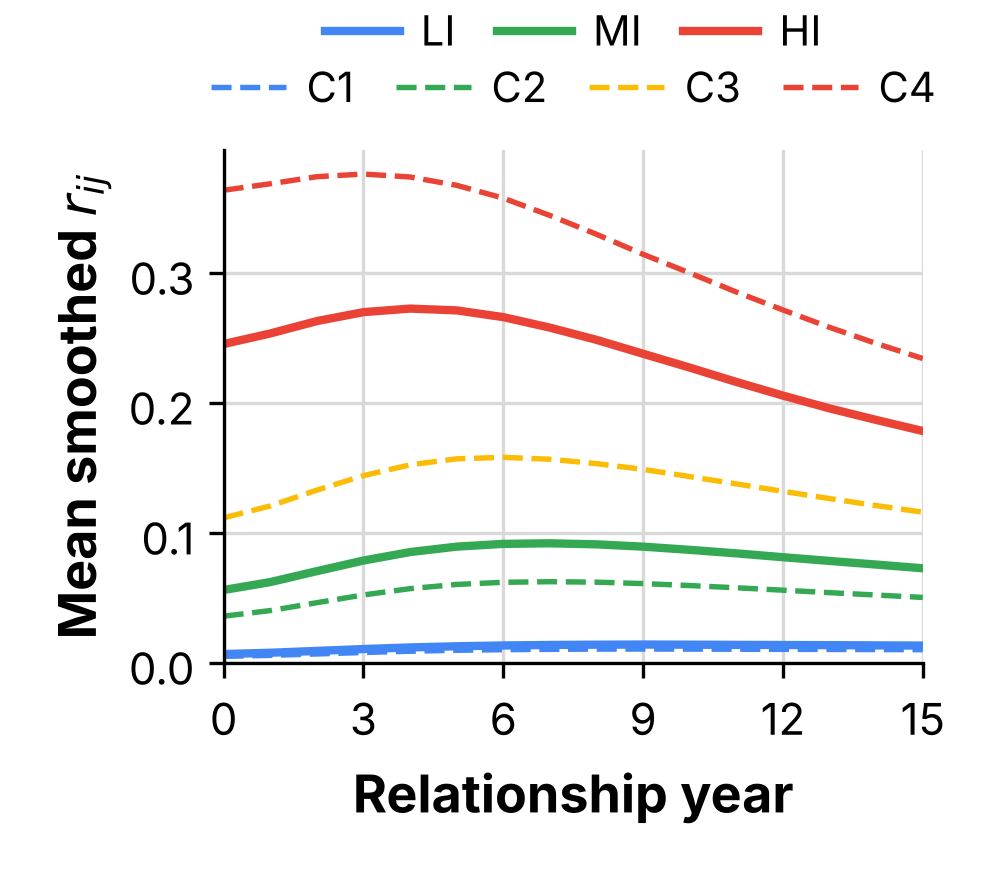}
        \caption{$k = 4$}
        \label{fig:alpha_k_k4}
    \end{subfigure}
    \caption{Sensitivity of the lifecycle clusters to the smoothing parameter (a)--(d) and to a fourth cluster (e), compared with the main clusters.}
    \label{fig:alpha_k}
\end{figure}

The clustering was repeated with $\alpha \in \{0.1, 0.5, 1\}$ and with $k =
4$. Each of these models was fitted on a random sample of $30{,}000$ dyads
and then used to assign all $145{,}604$ dyads to clusters. A model fitted in the same manner with $\alpha = 0.3$ serves as a baseline that separates the
effect of $\alpha$ from the effect of fitting on a sample. The clusters do
not depend on the degree of smoothing. With $\alpha = 0.1$, $0.5$, and $1$ (no smoothing), the elbow criterion again selects three clusters, and $95.3\%$, $98.4\%$, and $97.9\%$ of the dyads retain their label (adjusted Rand index $0.80$, $0.94$, and $0.94$). For comparison, $99.3\%$ retain their label in a model fitted in the same manner with $\alpha = 0.3$ (adjusted Rand index $0.97$).
All reassignments are between adjacent clusters, and the share of HI dyads
ranges from $1.4\%$ to $2.6\%$ (Figure~\ref{fig:alpha_k}a--d). The degree of smoothing shifts the timing of the trajectories, and their order remains the same.
Without smoothing, the peaks occur at relationship years $3$--$5$, and LI dyads, too,
decline after their peak, by $15\%$, compared with $35\%$ for MI and $42\%$
for HI dyads. With stronger smoothing ($\alpha = 0.1$), the declines are
shallower, the LI and MI trajectories peak later, and the LI trajectory is
still rising at relationship year $15$, whereas the HI trajectory barely changes until its peak at relationship year $3$. Under every value of $\alpha$, a higher level goes with an earlier peak and a steeper decline. Finally,
a fourth cluster divides the dyads by level rather than revealing a new
shape (Figure~\ref{fig:alpha_k}e). Each original cluster is split between
two adjacent ones (adjusted Rand index $0.68$ with the three-cluster
solution). The mean initial intensities of the four clusters are
$0.005$, $0.036$, $0.112$, and $0.364$, their peaks occur at relationship years $9$, $7$,
$6$, and $3$, and their declines from the peak to relationship year $15$ amount to $5\%$,
$19\%$, $27\%$, and $38\%$.

\subsection{Measure of co-authored output}
\label{app:rob_output}

The lifecycle trajectories were rebuilt, and the clustering repeated, with
two alternative measures of each partner's co-authored output: the
corrected output without the completeness weights, i.e., the de-duplicated
number of co-authored publications with the same in-graph lower bound, and
the in-graph output. As for the smoothing parameter, each model was fitted on a random sample of
$30{,}000$ dyads and then used to assign all $145{,}604$ dyads. A model refitted in the same manner with the corrected output serves as a baseline; with it, $99.5\%$ of the dyads retain their label (adjusted Rand index $0.98$).

\begin{figure}[!htbp]
    \centering
    \begin{subfigure}[b]{0.32\textwidth}
        \centering
        \includegraphics[width=\textwidth]{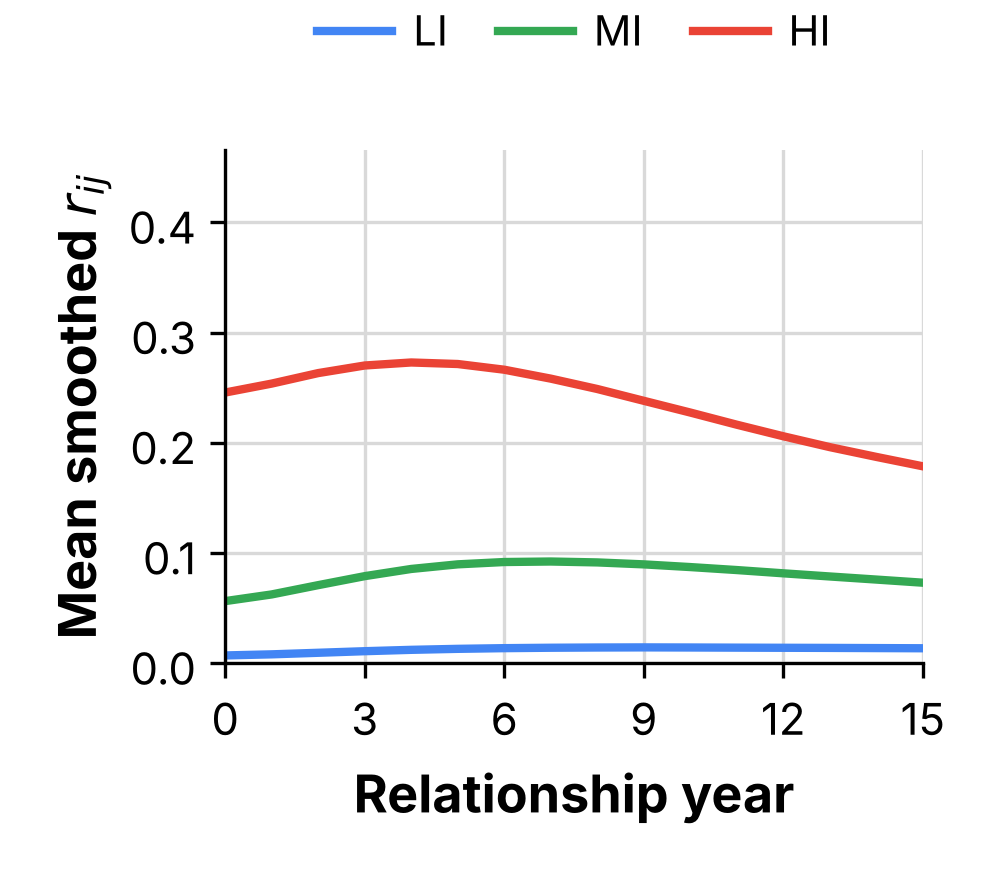}
        \caption{Corrected output (main analysis)}
        \label{fig:output_measure_main}
    \end{subfigure}
    \hfill
    \begin{subfigure}[b]{0.32\textwidth}
        \centering
        \includegraphics[width=\textwidth]{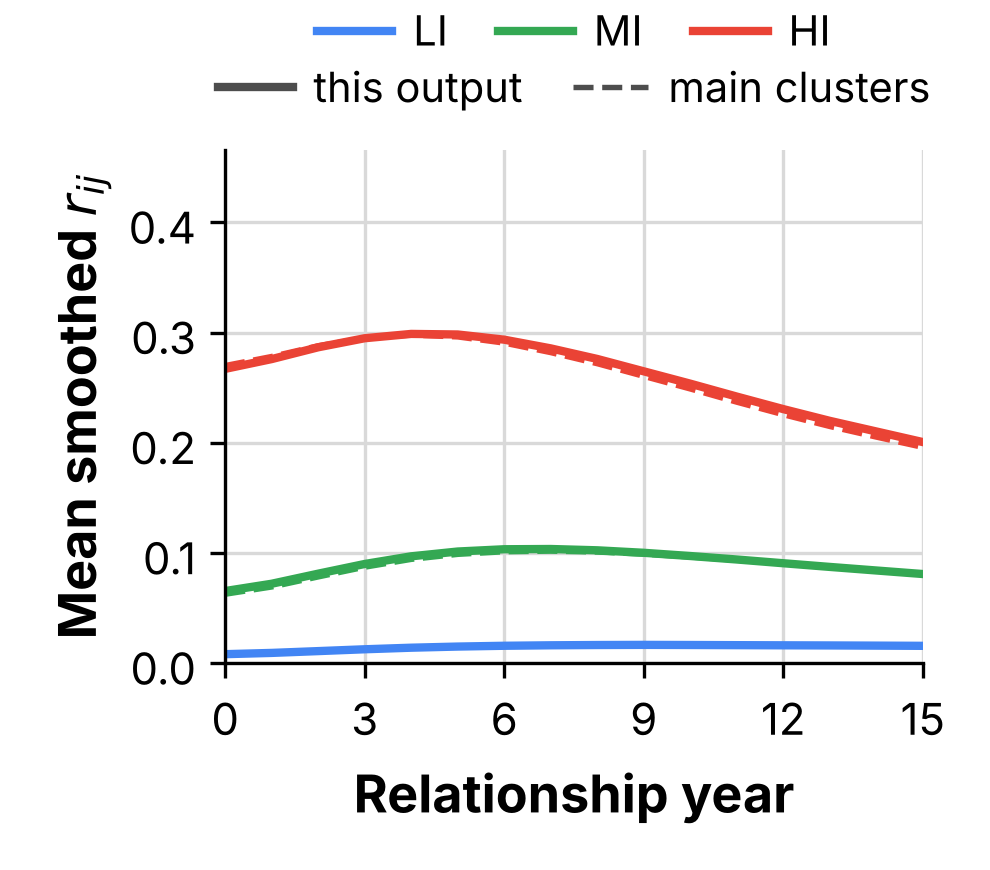}
        \caption{Without the completeness weights}
        \label{fig:output_measure_noweights}
    \end{subfigure}
    \hfill
    \begin{subfigure}[b]{0.32\textwidth}
        \centering
        \includegraphics[width=\textwidth]{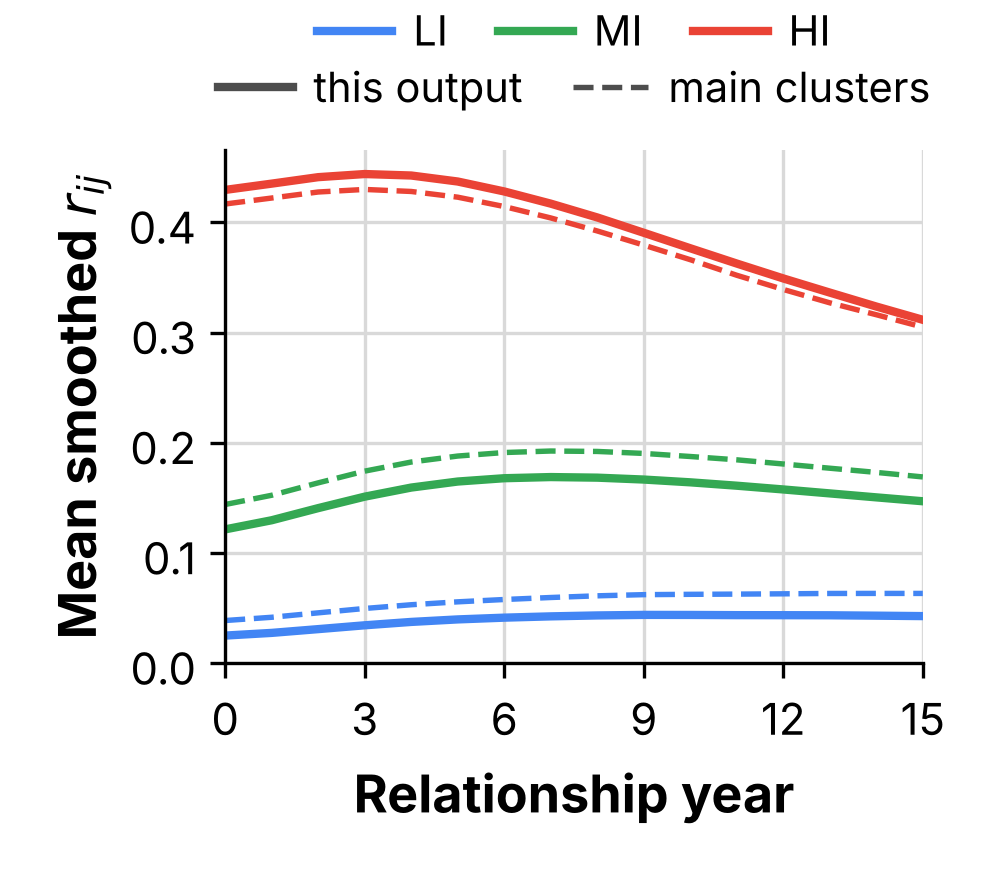}
        \caption{In-graph output}
        \label{fig:output_measure_ingraph}
    \end{subfigure}
    \caption{Lifecycle clusters under alternative measures of co-authored output, compared with the main clusters.}
    \label{fig:output_measure}
\end{figure}

The lifecycle clusters do not depend on the completeness weights of the
corrected output. Rebuilding the trajectories with the corrected output
without these weights raises the initial intensity by a median of
$13\%$. The elbow criterion again selects three clusters, $98.4\%$ of the
dyads retain their label (adjusted Rand index $0.93$), and no dyad moves between LI and HI. The mean trajectories are nearly identical, with peaks at
relationship years $9$, $7$, and $4$ and declines of $5\%$, $22\%$, and $33\%$
(Figure~\ref{fig:output_measure}b). With the in-graph output, in contrast,
the initial intensity is a median of $5.4$ times higher. The elbow
criterion again selects three clusters ordered in the same way (peaks at
relationship years $9$, $7$, and $3$; declines of $2\%$, $13\%$, and $30\%$), but only
$80.8\%$ of the dyads retain their label (adjusted Rand index $0.42$). In
addition, $647$ dyads move from LI to HI (Figure~\ref{fig:output_measure}c).

\subsection{Disciplinary orientation}
\label{app:rob_field}

\begin{figure}[!htbp]
    \centering
    \begin{subfigure}[b]{0.32\textwidth}
        \centering
        \includegraphics[width=\textwidth]{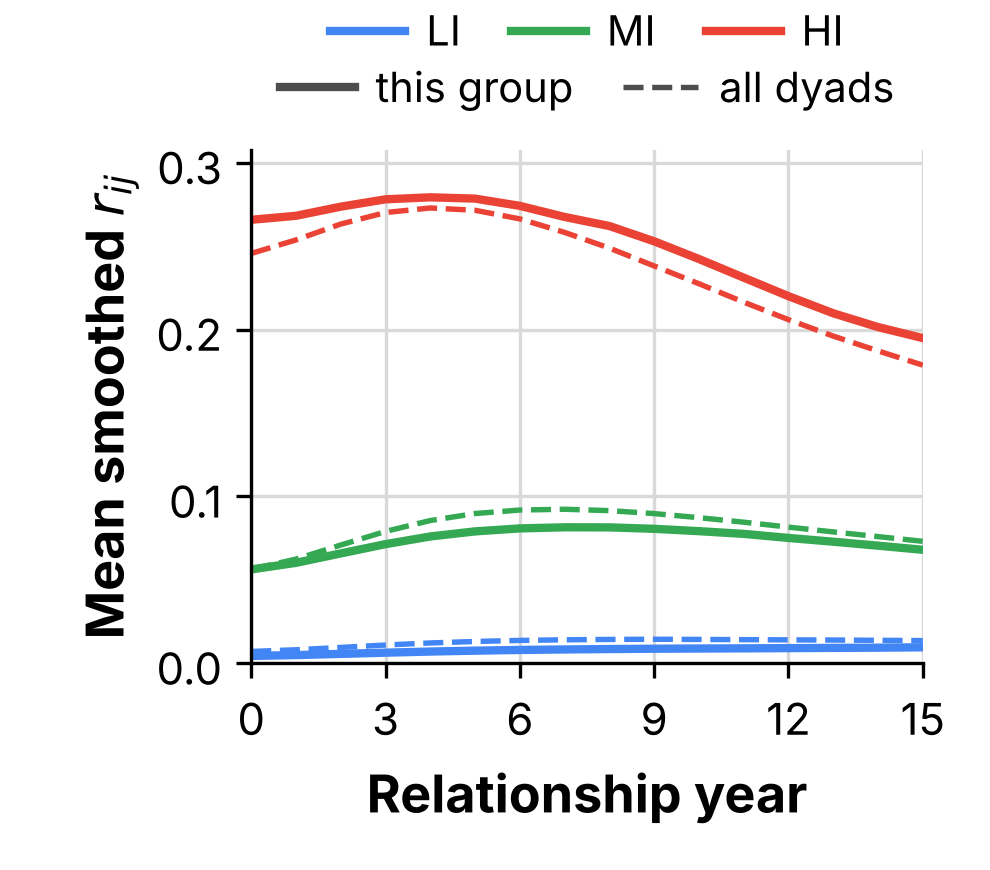}
        \caption{Q1 ($36{,}420$ dyads)}
        \label{fig:field_q1}
    \end{subfigure}
    \hfill
    \begin{subfigure}[b]{0.32\textwidth}
        \centering
        \includegraphics[width=\textwidth]{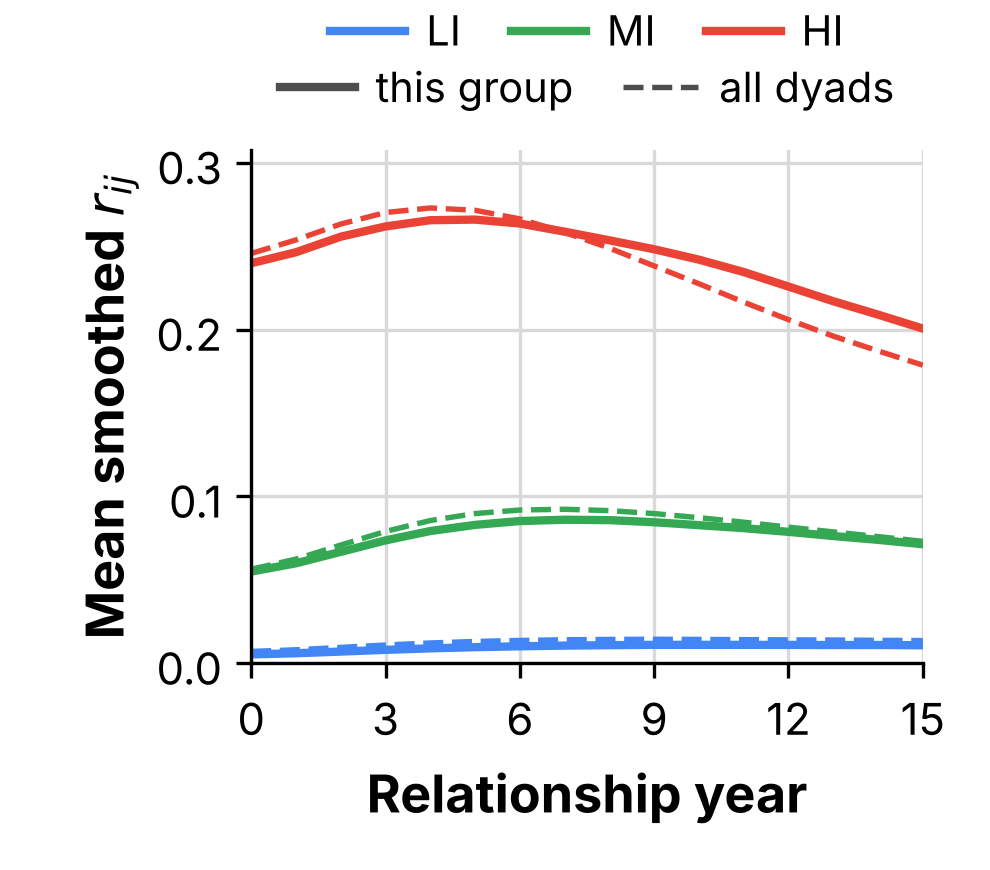}
        \caption{Q2 ($36{,}391$ dyads)}
        \label{fig:field_q2}
    \end{subfigure}
    \hfill
    \begin{subfigure}[b]{0.32\textwidth}
        \centering
        \includegraphics[width=\textwidth]{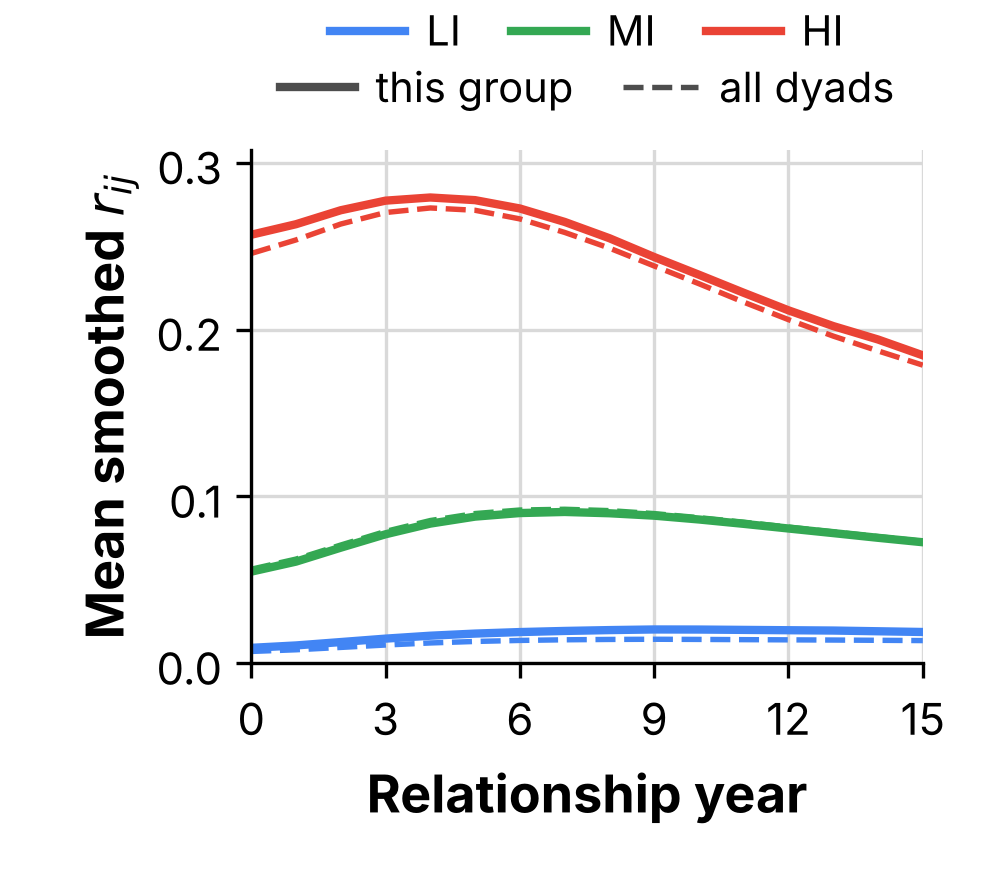}
        \caption{Q3 ($36{,}560$ dyads)}
        \label{fig:field_q3}
    \end{subfigure}
    \\[1em]
    \begin{subfigure}[b]{0.32\textwidth}
        \centering
        \includegraphics[width=\textwidth]{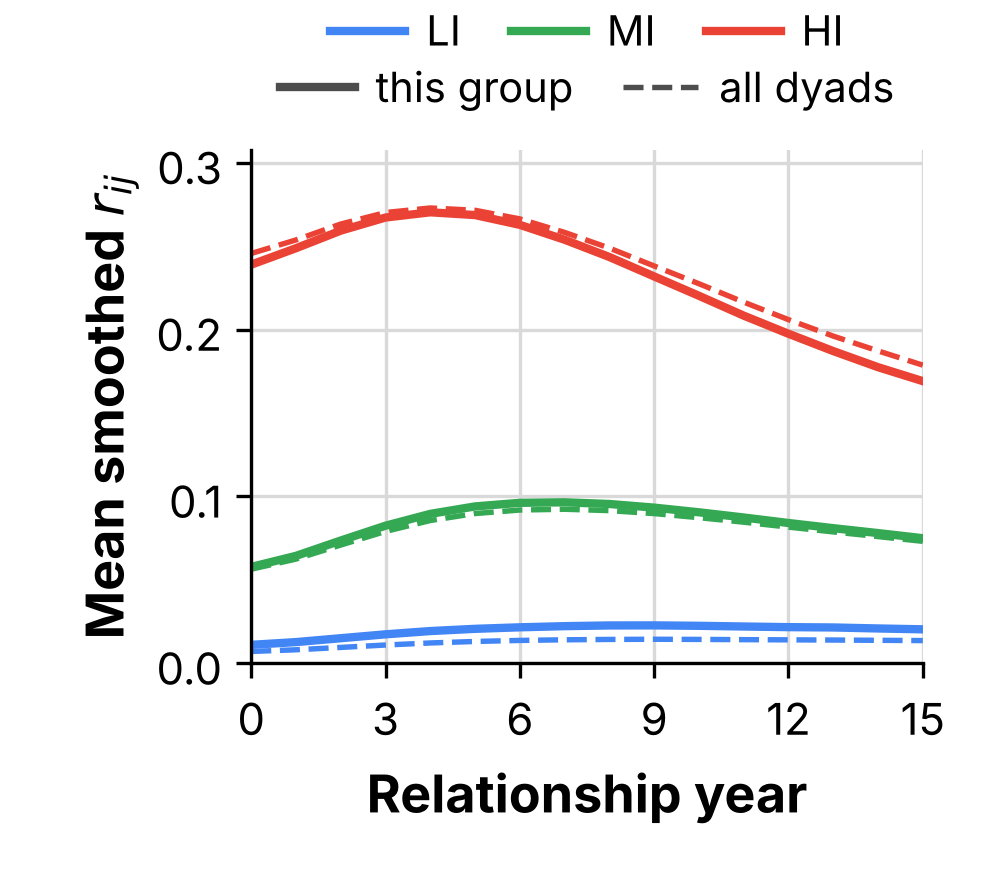}
        \caption{Q4 ($36{,}233$ dyads)}
        \label{fig:field_q4}
    \end{subfigure}
    \hfill
    \begin{subfigure}[b]{0.32\textwidth}
        \centering
        \includegraphics[width=\textwidth]{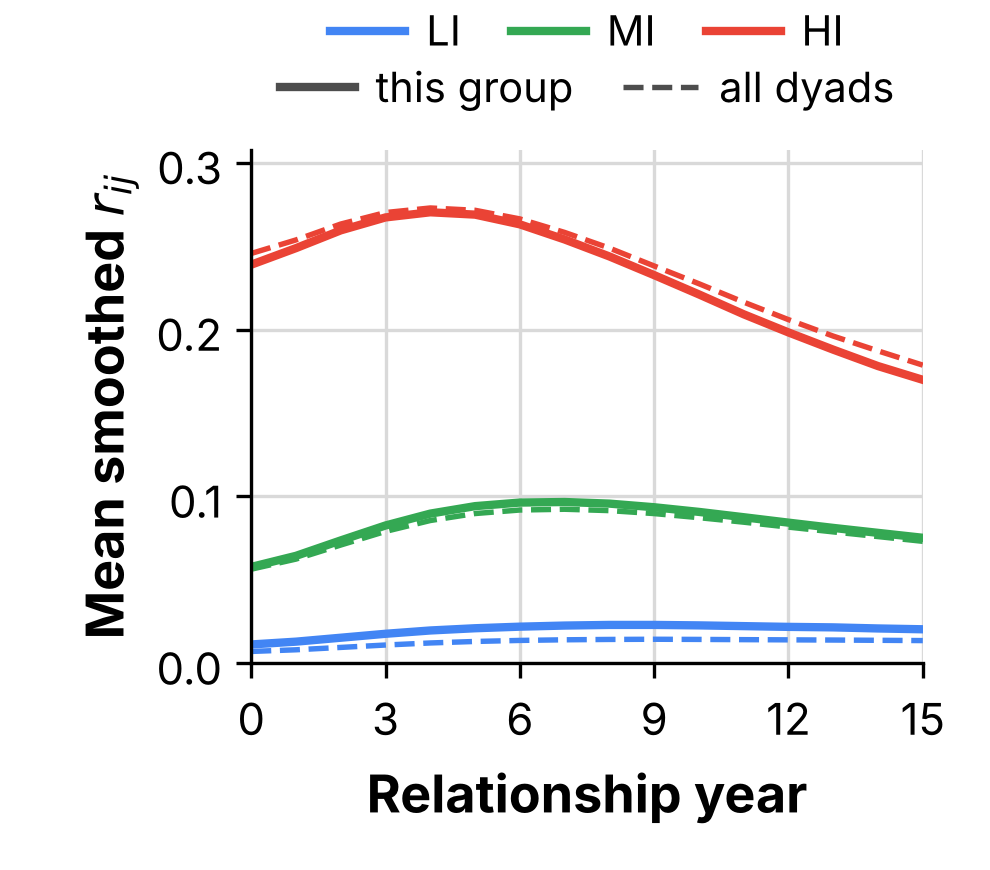}
        \caption{CS core ($27{,}802$ dyads)}
        \label{fig:field_core}
    \end{subfigure}
    \hfill
    \begin{subfigure}[b]{0.32\textwidth}
        \centering
        \includegraphics[width=\textwidth]{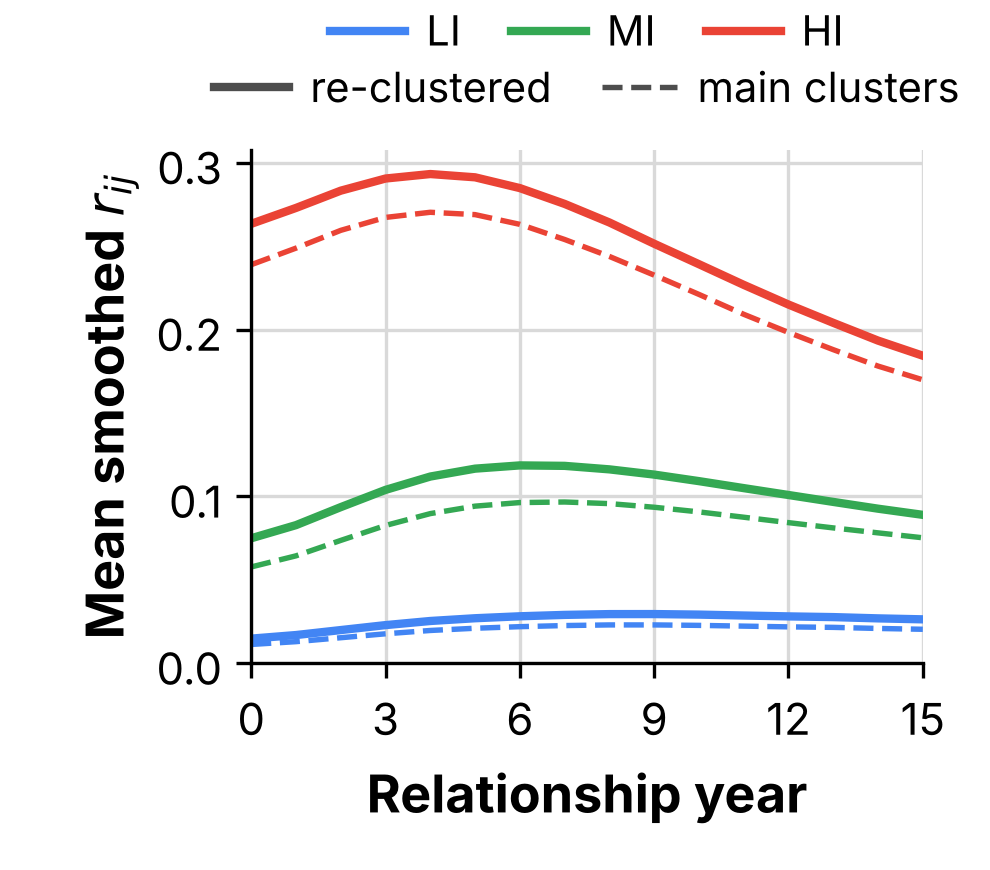}
        \caption{CS core re-clustered}
        \label{fig:field_cscore}
    \end{subfigure}
    \caption{Lifecycle clusters by disciplinary orientation: the quartiles of the partners' mean CS-relevance score, from the least (Q1) to the most (Q4) CS-oriented (a)--(d), the CS core (e), and the CS core re-clustered on its own (f).}
    \label{fig:field}
\end{figure}

The partners' disciplinary orientation changes how common each lifecycle pattern is, while the patterns keep the same shape. The quartiles of the partners' mean CS-relevance score
(cut-offs $28.2$, $67.7$, and $95.6$) differ sharply in their composition. HI dyads make up $0.3\%$ of the least CS-oriented quartile and $4.2\%$ of
the most CS-oriented one, and MI dyads $3.9\%$ and $31.2\%$, respectively.
Within every quartile, however, the three patterns start at nearly the same levels (MI: $0.055$--$0.058$; HI: $0.24$--$0.27$) and follow the same
course (Figure~\ref{fig:field}a--e). HI dyads peak at relationship years $4$--$5$ and decline by $25$--$37\%$ by relationship year $15$, and MI dyads peak at relationship year $7$ and decline by $17$--$22\%$. LI dyads roughly double their intensity and then decline by at most $10\%$, or, in the least CS-oriented quartile, keep rising until relationship year $15$. The declines are generally steeper in the more CS-oriented quartiles. The CS core consists of the dyads in which both partners' scores are at or
above $95.6$, the cut-off of the most CS-oriented quartile.
Clustering the $27{,}802$ dyads of the CS core on their own again
yields three clusters ($87.6\%$ of these dyads retain their label;
adjusted Rand index $0.61$; no reassignment between LI and HI). Almost all reassignments are to the adjacent lower cluster, so that the boundaries shift toward higher intensity (mean initial intensity of $0.015$, $0.075$, and $0.263$). The ordering of level, peak timing (relationship years $9$, $6$, and $4$), and decline ($11\%$, $25\%$, and $37\%$) remains the same (Figure~\ref{fig:field}f).

\subsection{Advisor--advisee pairs}
\label{app:rob_advisor}

\paragraph{Identification.} The method of Wang et al.~\cite{wang2010mining} was reported to reach
an accuracy of $80$--$89\%$ on DBLP. In its first stage, every
co-authorship pair in which one researcher began publishing before the
other is a candidate advisor--advisee pair, with the earlier one as the
candidate advisor. For every year of the pair's co-authorship, two measures
are computed from the partners' cumulative publications up to that year.
The Kulczynski measure is the arithmetic mean of the two partners' shares of
co-authored publications, and the imbalance ratio (IR) reflects how much more the
candidate advisor has published than the candidate advisee. Following the
final configuration of the original study, a candidate is discarded if its
co-authored publications span a single year. The advising period begins with the
first co-authored publication and ends in the year that maximizes the difference
between the mean Kulczynski measure up to that year and its mean
thereafter. The local likelihood of the pair is the mean of the two measures
over this period. In the second stage, a time-constrained probabilistic
factor graph (TPFG), in which a researcher who has begun to advise others is
no longer advised, assigns each candidate pair a probability. A pair is identified if the advisor is among the advisee's two most probable advisors and the pair's probability exceeds the third quartile of all the probabilities, as the original study recommends in the absence of training data. The original
study measures each researcher's output by the number of their
publications. We use instead their corrected co-authored output, bounded
from below by the number of their co-authored publications with the candidate
partner.

\paragraph{Identified pairs by lifecycle cluster.} Since the threshold of the identification is a quantile of the probabilities, it fixes the share of
candidate pairs that can be identified, so that the shares reported below
are more informative in their comparison across clusters than in their
level. Because both the Kulczynski measure and intensity (Eq.~\eqref{eq:salton})
increase with the partners' shares of co-authored publications, the identification
favors intensive dyads in part by construction. We therefore also report a variant
that uses the IR alone, as well as variants that additionally require the
pair's first co-authored publication to have appeared within two years of the advisee's first
publication, as an approximation of doctoral supervision.

Under every variant, advisor--advisee pairs are more common among MI and
HI dyads than among LI dyads in the clustering of the full sample, and most HI
dyads are not identified as such (Table~\ref{tab:advisor_shares}).
Whether they are more common among HI than among MI dyads, however,
depends on the Kulczynski measure, since with the IR alone the two shares are similar ($24.2\%$ and $28.2\%$, or $22.4\%$ and $22.5\%$ with an early
start).

\begin{table}[!htbp]
\centering
\small
\caption{Shares of the dyads identified as advisor--advisee pairs (\%), by lifecycle cluster of the full sample and by variant of the identification.}
\label{tab:advisor_shares}
\begin{tabular}{lcccc}
\hline
\textbf{Identification} & \textbf{LI} & \textbf{MI} & \textbf{HI} & \textbf{All} \\
\hline
Kulczynski $+$ IR               & 18.6 & 38.8 & 44.8 & 22.6 \\
IR only                         & 17.1 & 28.2 & 24.2 & 19.1 \\
Kulczynski $+$ IR, early start  &  8.6 & 30.4 & 40.3 & 13.0 \\
IR only, early start            &  7.1 & 22.5 & 22.4 & 10.0 \\
\hline
\end{tabular}
\end{table}

\paragraph{Validation against known pairs.}
The MENTORSHIP dataset extends the crowd-sourced Academic Family Tree \cite{david2012neurotree} with publication records from the Microsoft Academic Graph (MAG). A mentor--mentee pair was linked to a dyad of our network when one of its co-authored MAG publications was
found among the co-authored publications stored on an edge of our network and the last names of both researchers matched in the right direction. This matching is possible because OpenAlex retains the MAG identifiers of the works it inherited from MAG.
Of the $743{,}176$ pairs in MENTORSHIP, $10{,}460$ were linked
unambiguously to a dyad of our network. We use the $9{,}437$ pairs of a
graduate student and their advisor as ground truth, $4{,}554$ of which
are dyads with at least five active years; adding the $664$ postdoctoral
pairs changes neither the precision nor the recall by more than one
percentage point. These pairs are used only to evaluate the identification and play no part
in setting its parameters. Table~\ref{tab:advisor_validation} reports the
precision of the identification, i.e., among the researchers whose advisor
is known, the share of the pairs it identifies that are that advisor, and its recall, i.e., the share of the known pairs that it identifies. It also reports the share of the known pairs that are candidate pairs in the right direction, and the share in which the known advisor is the researcher's top-ranked candidate.

The identification is highly precise. Of the pairs it identifies for
researchers whose advisor is known, $93.4\%$ are the known graduate advisor,
and among the dyads with at least five active years the precision is
$96$--$98\%$ in every lifecycle pattern. Its ranking separates the known
advisor from the researcher's other candidates well, with an area under the
ROC curve of at least $0.9$ in every pattern, and the known advisor is the
top-ranked candidate in $76\%$ of the MI and HI pairs. The identification is also conservative, identifying $41.9\%$ of the known pairs, and $50.6\%$,
$45.8\%$, and $33.9\%$ of those in HI, MI, and LI, respectively. The largest
share of the pairs it does not identify are candidates whose probability
falls below the threshold; lowering the threshold raises the recall to
$61$--$68\%$, at a precision of $58$--$70\%$. The Kulczynski measure
contributes mainly to the recall. With the IR alone, the precision is
similar ($93.9\%$), but the recall is lower ($33.8\%$, and $31.1\%$ in HI).
The higher share of identified pairs among HI dyads with both measures
(Table~\ref{tab:advisor_shares}) thus reflects genuine advisor--advisee
pairs, identified with a precision of $96\%$, rather than intensive dyads
identified by construction. Since the identified pairs are almost all
genuine advisor--advisee pairs and cover about two fifths of them, their
exclusion removes a large and accurately identified share of the
advisor--advisee pairs from the analyses.

\begin{table}[!htbp]
\centering
\small
\caption{Validation of the advisor--advisee identification against the known graduate student--advisor pairs of MENTORSHIP, by lifecycle cluster of the full sample.}
\label{tab:advisor_validation}
\begin{adjustbox}{max width=\textwidth}
\begin{tabular}{lrrrrrr}
\hline
\textbf{Group} & \textbf{Known pairs} & \textbf{Candidate (\%)} & \textbf{Top-ranked (\%)} & \textbf{Recall (\%)} & \textbf{Identified} & \textbf{Precision (\%)} \\
\hline
LI            & 1{,}677 & 84.5 & 62.0 & 33.9 &     587 & 96.9 \\
MI            & 2{,}482 & 90.9 & 76.1 & 45.8 & 1{,}157 & 98.3 \\
HI            &     395 & 90.4 & 76.5 & 50.6 &     208 & 96.2 \\
Non-sustained dyads & 4{,}883 & 71.4 & 58.5 & 41.9 & 2{,}280 & 89.8 \\
\hline
All           & 9{,}437 & 79.6 & 64.5 & 41.9 & 4{,}232 & 93.4 \\
All, IR only  & 9{,}437 & 79.6 & 60.0 & 33.8 & 3{,}396 & 93.9 \\
\hline
\end{tabular}
\end{adjustbox}
\end{table}

\paragraph{Analyses on the full sample.}
Table~\ref{tab:all_dyads} compares the main results with and without the
identified pairs. Including them hardly changes the distribution of
intensity across the network (median $0.0016$ and $0.0015$) or its decline over the decades, since with and without them the median initial intensity fell from about $0.05$ in the 1950s to $0.0014$ in the 2020s. The lifecycle
clustering of the full sample of $188{,}099$ dyads with at least five active
years again yields three clusters (Figure~\ref{fig:advisor}a), with the same
order, levels, and course as in the main analysis. The HI cluster is
somewhat larger with the identified pairs ($2.4\%$, compared with $1.9\%$),
as expected from their concentration among intensive dyads
(Table~\ref{tab:advisor_shares}). The clusters again differ in level rather than in shape ($93.9\%$ of the variation, compared with $0.2\%$ for the clusters' mean shapes). The declining shape is again more common at a higher level, and the share of the HI pattern again fell over the start periods. Of the dyads included in both clusterings, $96.8\%$ retain their
label (adjusted Rand index $0.86$), and no dyad moves between LI and HI.

On the full sample of $188{,}045$ dyads with at least five active years
that began from 1950 onward, the prediction of the pattern is nearly unchanged.
The balanced accuracy is $0.63$ with a tree and $0.64$ with the logistic
regression from the prior output (McFadden's $R^2 = 0.25$), $0.65$ and
$0.69$ from all the characteristics ($0.33$), and $0.69$ and $0.74$ with the
year ($0.43$). From the initial intensity, it is $0.83$ with both
methods ($0.62$), and $0.83$ and $0.84$ from all the predictors together
($0.64$). With the identified pairs, the junior partner had no prior co-authored output in more of the HI dyads ($66.9\%$, compared with $55.2\%$), and both partners
in fewer of them ($6.1\%$, compared with $10.9\%$), as expected from the
inclusion of advisor--advisee pairs.

\begin{table}[!htbp]
\centering
\small
\caption{Main results on the full sample and without the identified advisor--advisee pairs (the main analysis).}
\label{tab:all_dyads}
\begin{adjustbox}{max width=\textwidth}
\begin{tabular}{lll}
\hline
\textbf{Measure} & \textbf{Full sample} & \textbf{Without identified pairs} \\
\hline
\multicolumn{3}{l}{\textit{Intensity across the network}} \\
Dyads                                           & 5{,}881{,}909 & 5{,}532{,}850 \\
Median career-wide intensity                       & 0.0016 & 0.0015 \\
99th percentile                                 & 0.075 & 0.063 \\
Median initial intensity, 1950s / 2020s    & 0.054 / 0.0014 & 0.052 / 0.0014 \\
Share starting above 0.1, 1950s / 2020s (\%)    & 36.0 / 0.30 & 36.2 / 0.27 \\
\multicolumn{3}{l}{\textit{Lifecycle clusters}} \\
Dyads                                           & 188{,}099 & 145{,}604 \\
Share of LI / MI / HI (\%)                      & 80.8 / 16.8 / 2.4 & 82.1 / 16.0 / 1.9 \\
Mean initial intensity, LI / MI / HI       & 0.009 / 0.067 / 0.238 & 0.007 / 0.056 / 0.246 \\
Relationship year of the peak, LI / MI / HI                   & 9 / 6 / 5 & 9 / 7 / 4 \\
Decline from the peak to relationship year 15, LI / MI / HI (\%) & 7 / 23 / 31 & 6 / 21 / 35 \\
Complete trajectories & 73{,}423 (39.0\%) & 58{,}776 (40.4\%) \\
\multicolumn{3}{l}{\textit{Level and shape}} \\
Variation due to the dyads' levels (\%)         & 93.9 & 93.6 \\
Variation due to the clusters' mean shapes (\%) & 0.2 & 0.2 \\
Peak of the level-free trajectory, LI / MI / HI & 9 / 7 / 5 & 9 / 7 / 4 \\
Declining shape, LI / HI (\%)                   & 21 / 52 & 21 / 58 \\
\multicolumn{3}{l}{\textit{Start period}} \\
HI share, 1960s / 2010s (\%)                    & 23.0 / 0.5 & 19.4 / 0.3 \\
MI share, 1960s / 2010s (\%)                    & 37.1 / 8.6 & 43.8 / 7.6 \\
\hline
\end{tabular}
\end{adjustbox}
\end{table}

\section{Partners' Characteristics and Lifecycle Patterns: Details}
\label{app:rq3}

\begin{figure}[!htbp]
    \centering
    \begin{subfigure}[b]{0.32\textwidth}
        \centering
        \includegraphics[width=\textwidth]{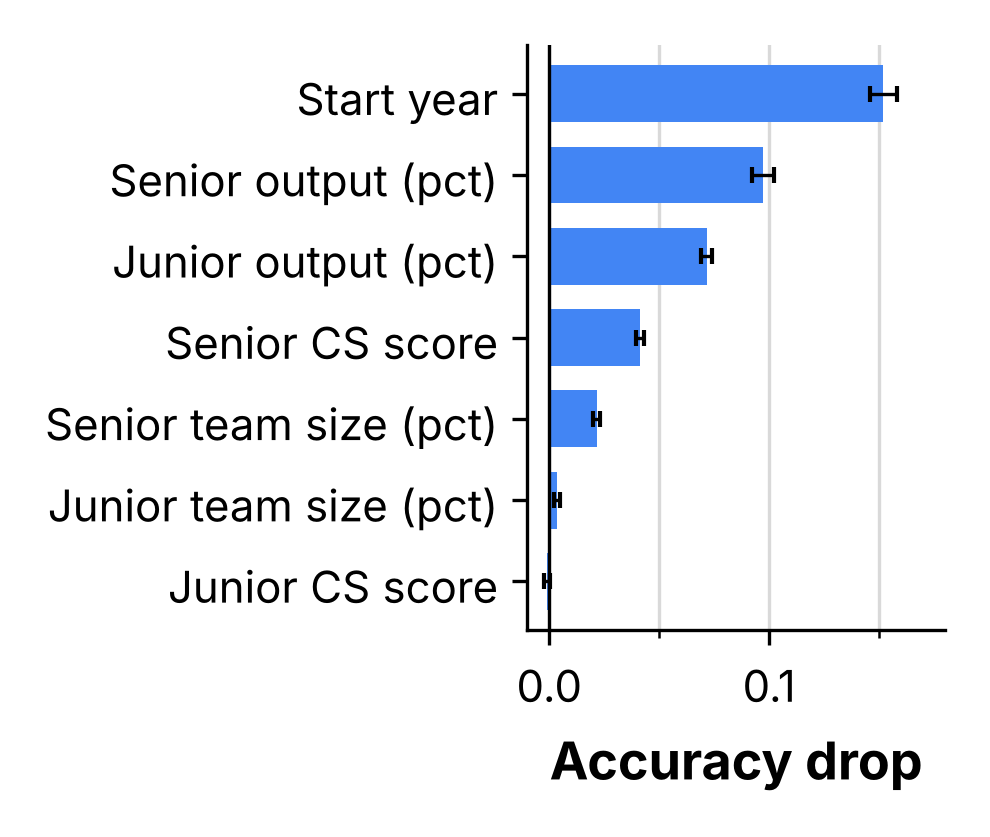}
        \caption{Characteristics and year}
        \label{fig:rq3_importance_a}
    \end{subfigure}
    \hfill
    \begin{subfigure}[b]{0.32\textwidth}
        \centering
        \includegraphics[width=\textwidth]{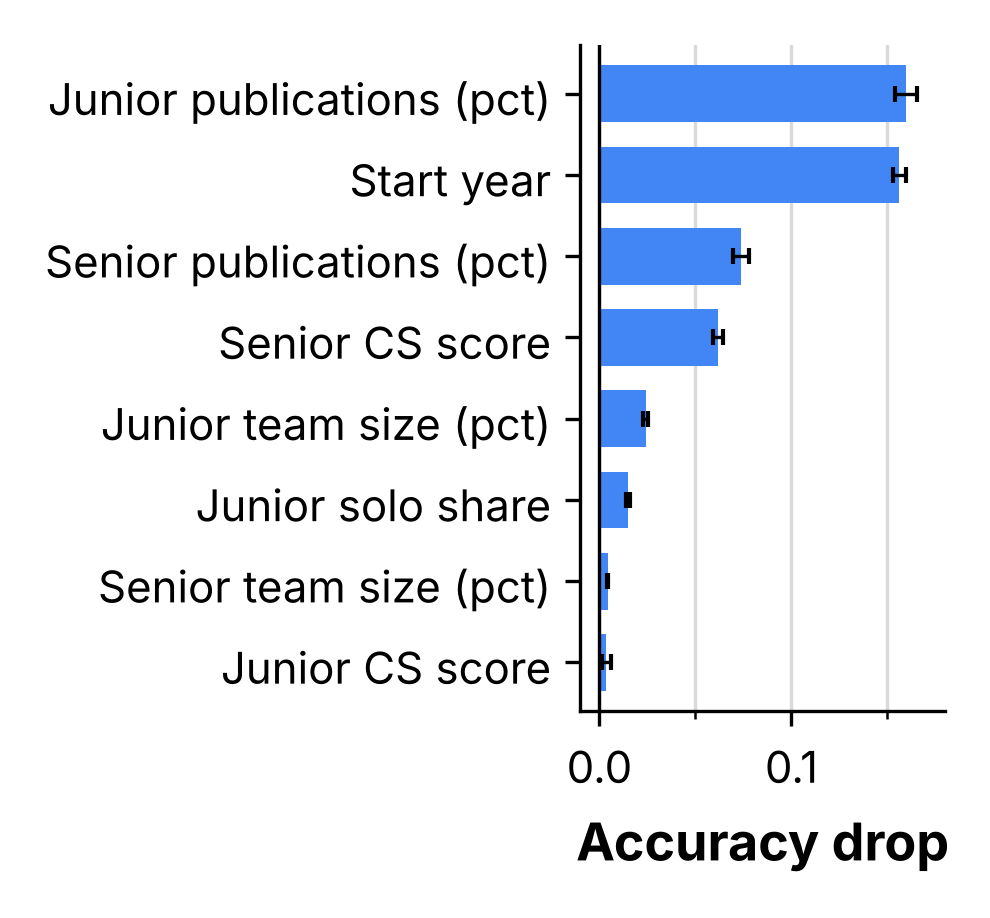}
        \caption{Without output-based characteristics}
        \label{fig:rq3_importance_b}
    \end{subfigure}
    \hfill
    \begin{subfigure}[b]{0.32\textwidth}
        \centering
        \includegraphics[width=\textwidth]{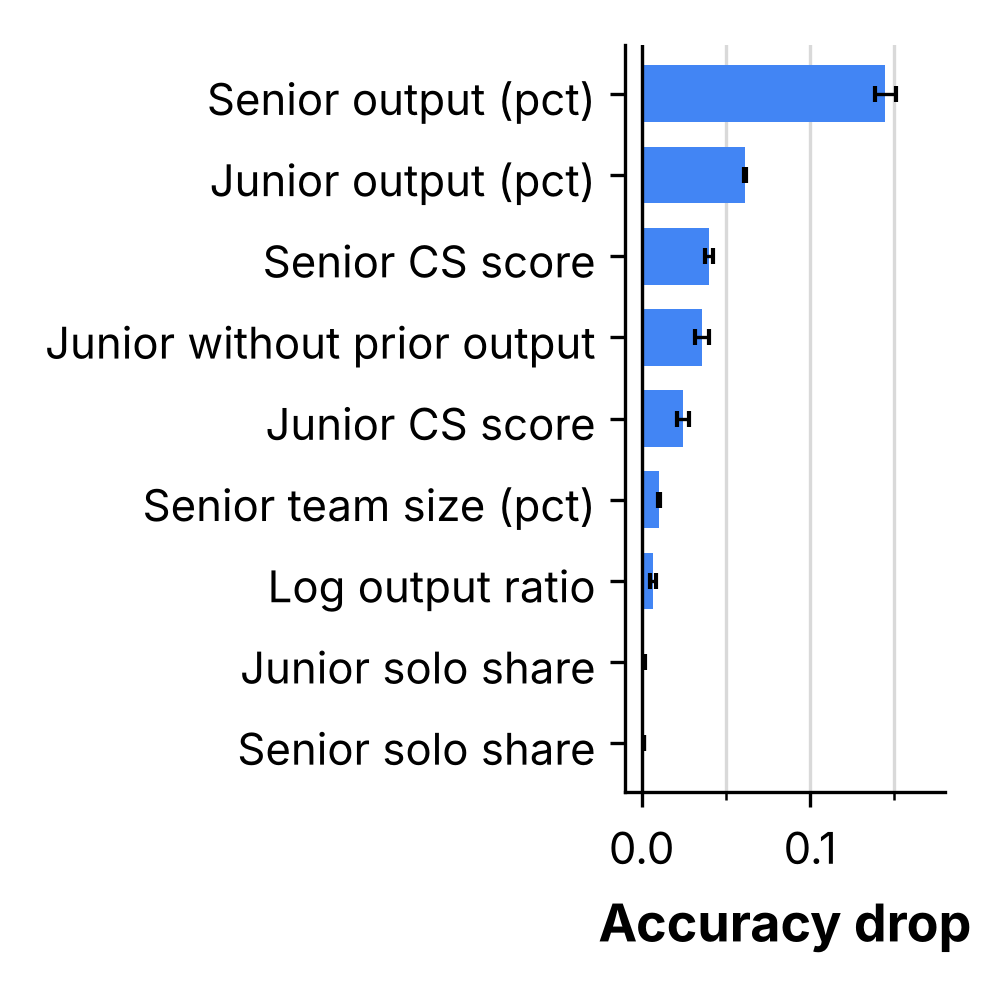}
        \caption{Characteristics without the year}
        \label{fig:rq3_importance_c}
    \end{subfigure}
    \caption{Permutation importance of the characteristics in the trees selected by cross-validation, measured as the drop in the balanced accuracy on the test set. Characteristics with zero importance are omitted.}
    \label{fig:rq3_importance}
\end{figure}

\begin{figure}[!htbp]
    \centering
    \includegraphics[width=0.8\textwidth]{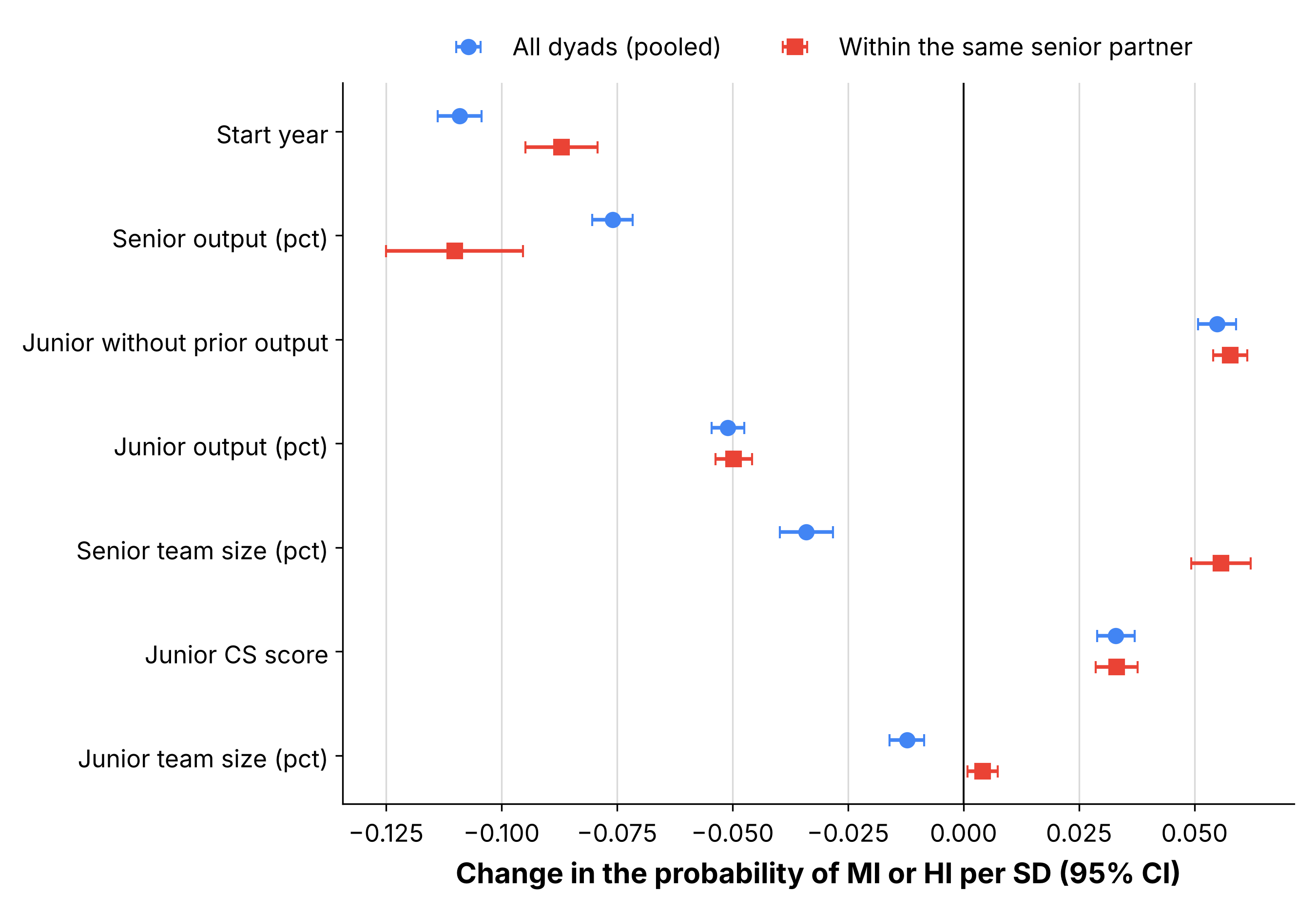}
    \caption{Coefficients of the core set of characteristics for following MI or HI, across dyads (blue) and within the same senior partner (red), with $95\%$ confidence intervals.}
    \label{fig:rq3_within}
\end{figure}

\begin{figure}[!htbp]
    \centering
    \begin{subfigure}[b]{0.75\textwidth}
        \centering
        \includegraphics[width=\textwidth]{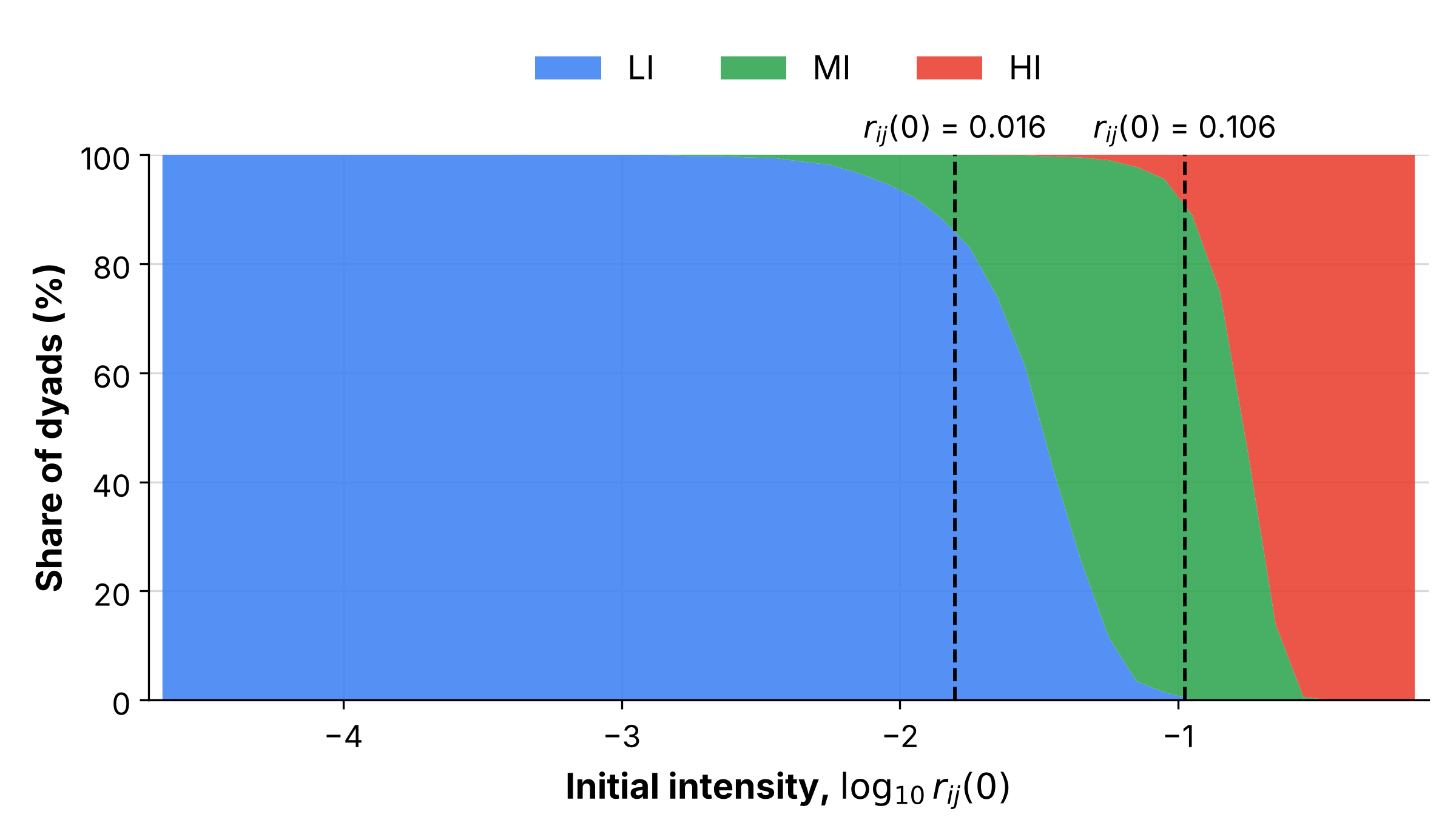}
        \caption{Shares of the patterns}
        \label{fig:rq3_r0_shares_a}
    \end{subfigure}
    \\[1em]
    \begin{subfigure}[b]{0.75\textwidth}
        \centering
        \includegraphics[width=\textwidth]{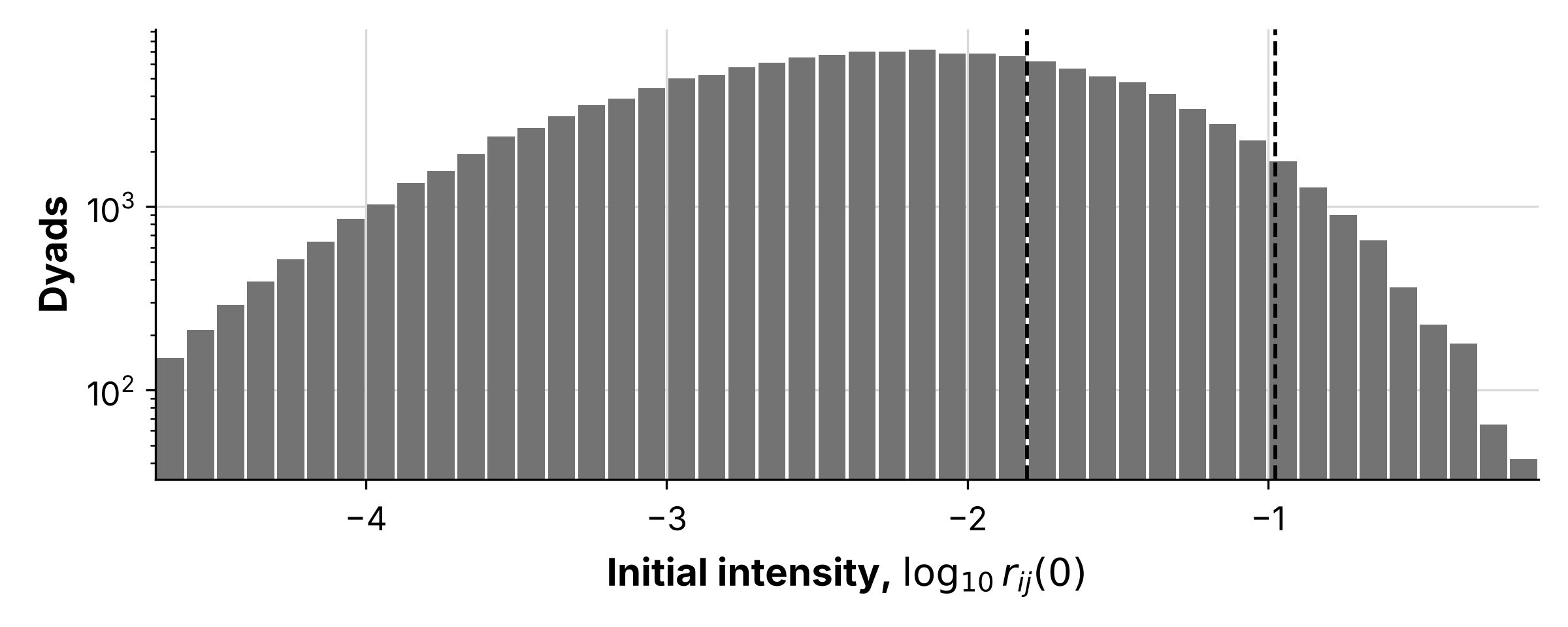}
        \caption{Number of dyads}
        \label{fig:rq3_r0_shares_b}
    \end{subfigure}
    \caption{Shares of the lifecycle patterns by the initial intensity (a) and the number of dyads in each bin (b). The dashed lines mark the bands of the initial intensity.}
    \label{fig:rq3_r0_shares}
\end{figure}

\begin{figure}[!htbp]
    \centering
    \begin{subfigure}[b]{0.32\textwidth}
        \centering
        \includegraphics[width=\textwidth]{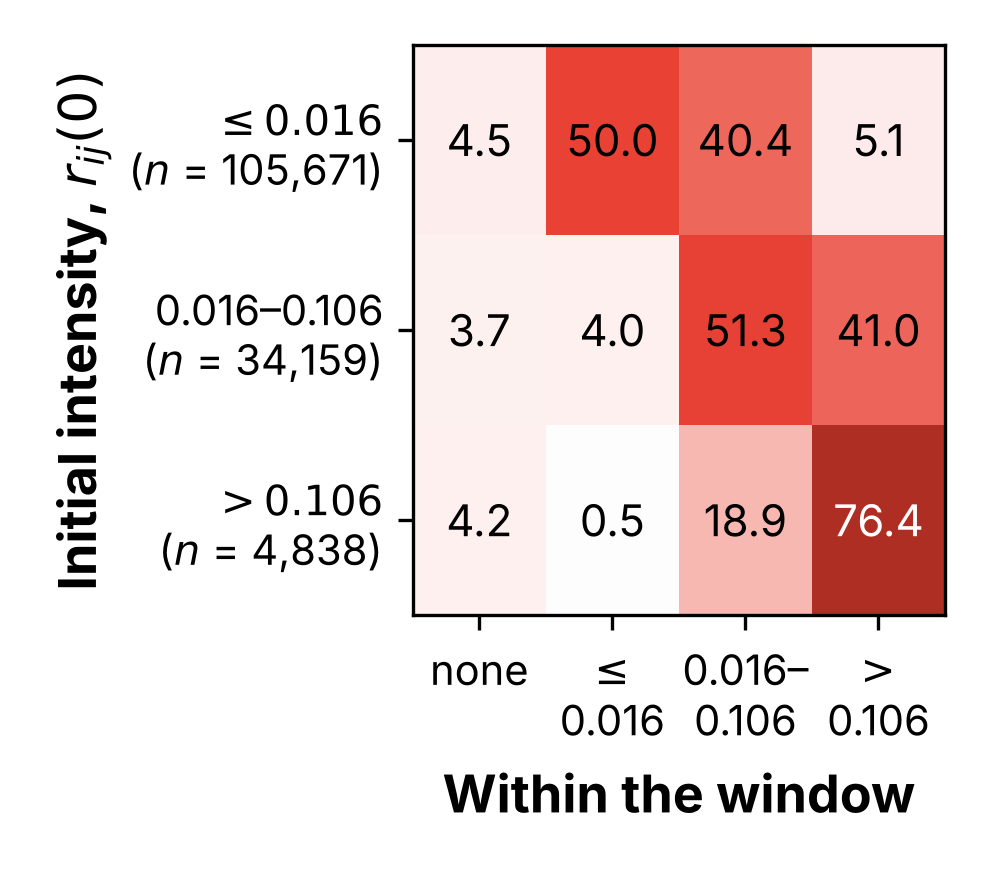}
        \caption{Years 1--4: $\rho = 0.73$ ($0.89$)}
        \label{fig:rq3_persistence_a}
    \end{subfigure}
    \hfill
    \begin{subfigure}[b]{0.32\textwidth}
        \centering
        \includegraphics[width=\textwidth]{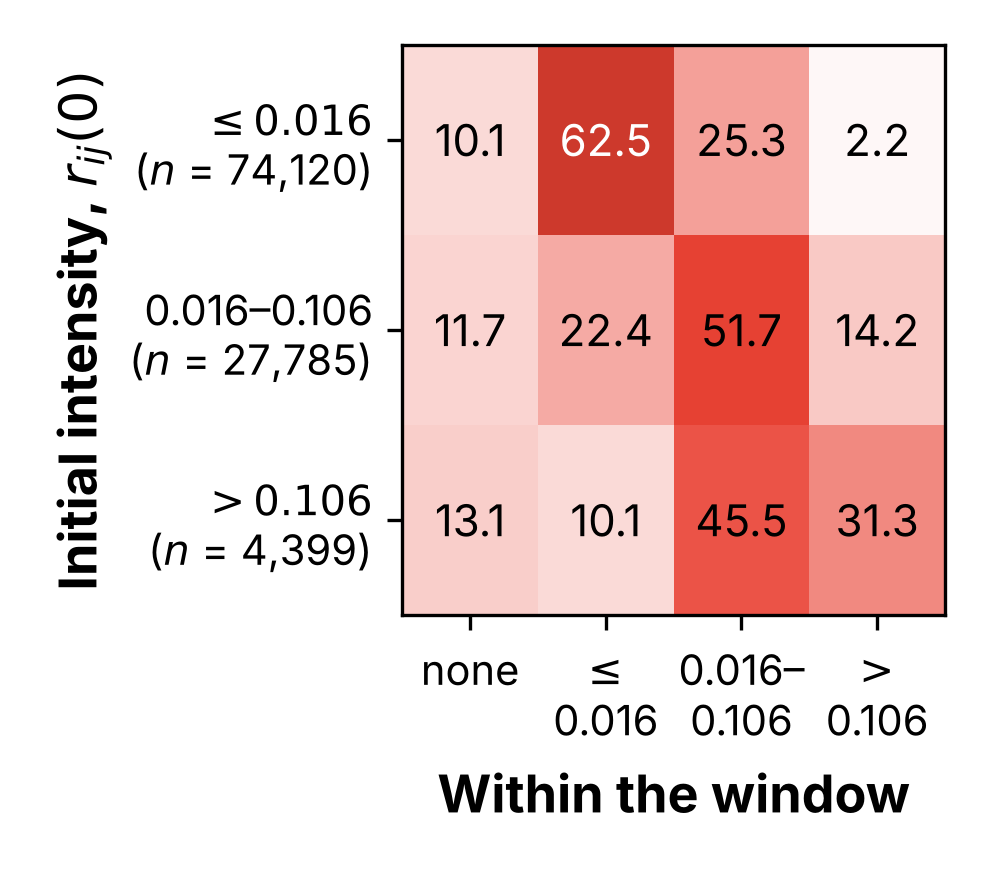}
        \caption{Years 5--9: $\rho = 0.50$ ($0.85$)}
        \label{fig:rq3_persistence_b}
    \end{subfigure}
    \hfill
    \begin{subfigure}[b]{0.32\textwidth}
        \centering
        \includegraphics[width=\textwidth]{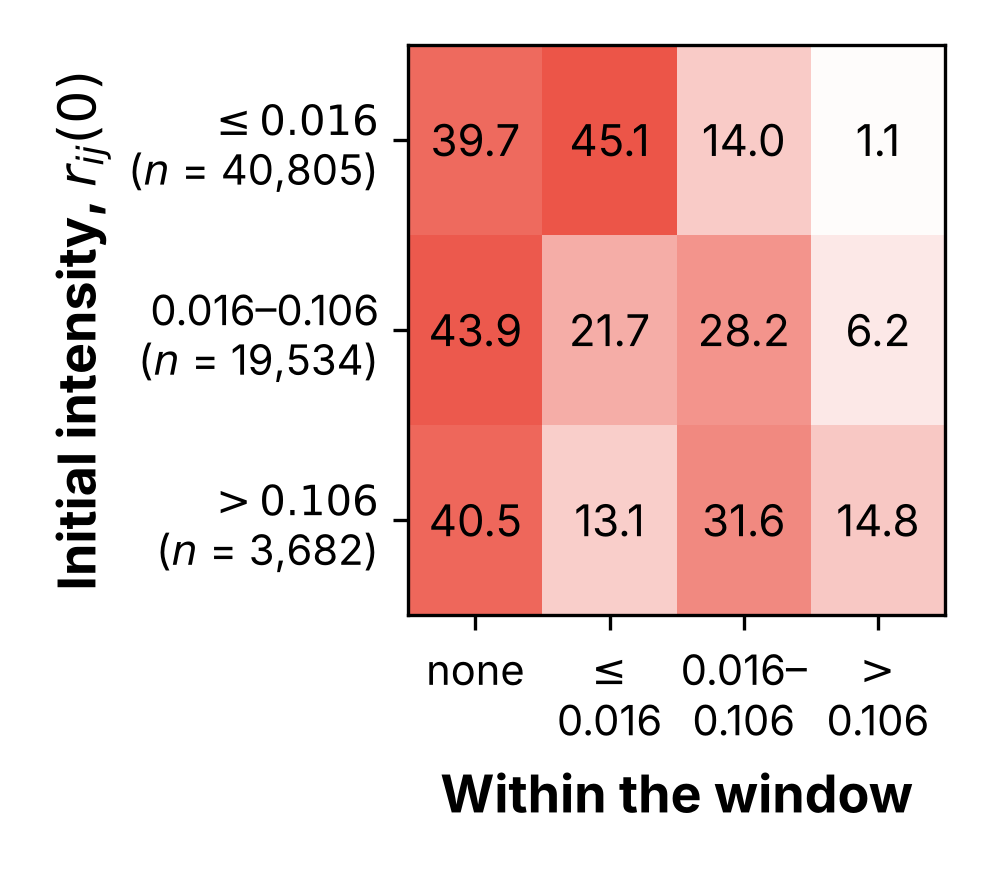}
        \caption{Years 10--14: $\rho = 0.17$ ($0.81$)}
        \label{fig:rq3_persistence_c}
    \end{subfigure}
    \caption{Band of the initial intensity (rows) against the band of the window intensity (columns), in percent of each row (``none'': no co-authored publication in the window). $\rho$: Spearman's correlation of the initial intensity with the window intensity and, in parentheses, with the cumulative intensity.}
    \label{fig:rq3_persistence}
\end{figure}

Figure~\ref{fig:rq3_importance} shows the permutation importance of the
characteristics in the trees of depth five selected by cross-validation:
with the year, without the characteristics based on the partners' output,
and without the year (test balanced accuracy $0.70$, $0.68$, and $0.65$,
respectively). Figure~\ref{fig:rq3_within} compares the associations of the
core set of characteristics across the $117{,}033$ dyads of the $12{,}786$ senior partners with at least two dyads and within the same senior partner. In the logistic regression on the
within-senior deviations (see below), the within-senior coefficients have the same sign as in the linear model
for every characteristic except the junior partner's team size, whose
association is small in both. Figure~\ref{fig:rq3_r0_shares} shows the
shares of the lifecycle patterns by the initial intensity, together
with the two thresholds of the tree that uses it alone.
Figure~\ref{fig:rq3_persistence} shows the persistence of the band of the initial intensity in the windows that exclude the start year, and Table~\ref{tab:rq3_windows} the out-of-sample prediction of the intensity within these windows.

\paragraph{Publication records.} The partners' characteristics are computed from each
researcher's own record of publications, in which entries with the same OpenAlex
identifier, and then entries with the same normalized title, are counted once, at the earliest year. Datasets, paratexts, errata, retractions, peer reviews, and supplementary materials are left out of this record. Since a researcher's record may miss some of their co-authored publications, their first year is taken as the earlier of the first year in their record and the first year with co-authored output, so that a missing publication does not make an active researcher appear to have no prior output.

\paragraph{Prediction models.} The dyads are split randomly into a training
set ($80\%$) and a test set ($20\%$, i.e., $29{,}117$ dyads), stratified by pattern, such that no
senior partner appears in both, and the predictors of the logistic
regression are standardized. The depth of each tree ($2$--$5$) and the
minimum size of its leaves ($0.5$, $1$, or $2\%$ of the training set) are
selected by five-fold cross-validation on the training set, grouped by the
senior partner, and we choose the shallowest tree whose balanced accuracy is
within $0.01$ of the best. In addition to the measures reported in
Section~\ref{sec:rq3_methods}, we report the standard deviation of the
balanced accuracy over the five folds of the cross-validation and, for the
logistic regression, the macro-averaged one-vs-rest area under the ROC curve
(AUC). The permutation importance is computed with and without the start
year and without the characteristics based on the partners' output.

\paragraph{Within the same senior partner.} In addition to the linear
probability models, we fit a logistic regression on the deviations of the
predictors from their means within the senior partner together with these
means \cite{mundlak1978pooling}. The outputs, the numbers of publications,
the academic ages, and their ratios are strongly correlated. For the core
set, we chose characteristics that are less correlated with each other: the two outputs, whether the junior partner had no prior co-authored output, the two team sizes,
the junior partner's CS-relevance score, and the start year. The senior
partner's CS-relevance score and BFS depth do not vary within a senior
partner and drop out.

\paragraph{Research fields.} Partners without topics in OpenAlex ($280$ of the $107{,}672$ partners) or whose OpenAlex record had been merged into another one by the time the topics were retrieved ($931$) are assigned to an unknown field. This applies to the senior partner of $866$ dyads ($0.6\%$) and to at least one partner of $3{,}133$ dyads ($2.2\%$). Fixed effects for the senior partner's field ($26$ fields and the unknown field) raise the $R^2$ of the linear probability models of the core set across all the dyads from $0.335$ to $0.342$ for MI or HI, and from $0.112$ to $0.114$ for HI alone. They change the coefficients of the two outputs, of the junior partner's lack of prior co-authored output, and of the start year by $0.2$--$3.8\%$, and by at most $5.4\%$ among the senior partners with at least two dyads. The coefficients that change the most are those of the senior and the junior partners' team sizes and of the senior partner's CS-relevance score, which decrease by $17\%$, $31\%$, and $36\%$, respectively, for MI or HI, as these characteristics partly reflect the field. With all the characteristics and the year, the coefficients of the senior partner's output, of the junior partner's lack of prior co-authored output, and of the year change by at most $4.2\%$. Adding the senior partner's domain to the tree of depth five selected by cross-validation leaves the tree unchanged, as no split uses the domain, and its test balanced accuracy remains $0.697$. Assigning each researcher the field with the largest number of publications over all their listed topics, instead of the field of their most frequent topic, changes the senior partner's field in $12.2\%$ of the dyads, raises Cram\'{e}r's $V$ to $0.22$, and changes neither the $R^2$ values nor the coefficients of the core set above by more than $0.001$.

The two partners share a field in $64.1\%$ of the $142{,}440$ dyads in which both fields are known, a share that rises from $62.1\%$ among LI dyads to $72.7\%$ among MI and $75.9\%$ among HI dyads (Cram\'{e}r's $V = 0.09$). Added to the linear probability models with all the characteristics and the year, together with an indicator of an unknown field, a shared field is associated with a higher probability of MI or HI by $2.15$ percentage points (standard error $0.23$) across all the dyads and by $2.36$ ($0.27$) within the same senior partner. As each partner's field reflects their entire record, including the dyad's co-authored publications, part of this association may result from the dyad itself. Among the dyads whose junior partner published at least $75\%$ of their publications outside the dyad, the association weakens to $1.05$ ($0.21$) and $1.24$ ($0.26$) percentage points, respectively, and it remains significant ($p < 0.001$), also with the alternative assignment of fields ($1.52$ and $1.31$). For HI alone, the association is weaker and does not persist when both the restriction and the alternative assignment are applied. A shared domain, which holds for $81.4\%$ of these dyads, is less strongly associated with the pattern, and its association across all the dyads disappears under the restriction.

\paragraph{The top band of the initial intensity.} Among the dyads above $0.106$, the initial intensity again separates the patterns best. Of
these $5{,}049$ dyads, $2{,}597$ are MI and $2{,}449$ HI dyads ($48.5\%$ of
the $5{,}046$; the $3$ LI dyads are left out). In nested cross-validation grouped by the senior partner (five repeats of five folds), the logistic regression distinguishes HI from MI dyads with a balanced accuracy of $0.81$ (AUC $0.88$) from the initial intensity. From the characteristics, it reaches $0.61$ ($0.65$), and with the year, $0.63$ ($0.68$). Adding the characteristics and the year to the initial intensity raises the balanced accuracy by $0.007$ (better in $88\%$ of the folds) and the AUC by $0.007$ (better in all of them). The tree selects the initial intensity alone, with a single split at $0.18$. Within this band, the senior partners of HI dyads had published less (median $7$ co-authored publications, compared with $13$; rank-biserial $r = -0.27$) and in smaller teams ($r = -0.22$). The HI dyads began earlier (median 1998, compared with 2002; $r = -0.23$), and neither partner had prior co-authored output more often ($12.1\%$, compared with $3.7\%$).

\begin{table}[!htbp]
\centering
\small
\caption{Out-of-sample $R^2$ for the rank of the window intensity, by set of predictors, with ordinary least squares (OLS) and gradient boosting.}
\label{tab:rq3_windows}
\begin{adjustbox}{max width=\textwidth}
\begin{tabular}{lrrrrrr}
\hline
 & \multicolumn{2}{c}{\textbf{Years 1--4}} & \multicolumn{2}{c}{\textbf{Years 5--9}} & \multicolumn{2}{c}{\textbf{Years 10--14}} \\
\textbf{Predictors} & \textbf{OLS} & \textbf{Boosting} & \textbf{OLS} & \textbf{Boosting} & \textbf{OLS} & \textbf{Boosting} \\
\hline
Dyads                                       & \multicolumn{2}{c}{144{,}668} & \multicolumn{2}{c}{106{,}304} & \multicolumn{2}{c}{64{,}021} \\
Initial intensity                      & 0.523 & 0.533 & 0.248 & 0.251 & 0.028 & 0.026 \\
Prior output                                & 0.211 & 0.222 & 0.109 & 0.112 & 0.016 & 0.016 \\
Characteristics + year                      & 0.435 & 0.492 & 0.221 & 0.252 & 0.030 & 0.049 \\
Initial intensity + characteristics + year & 0.574 & 0.601 & 0.272 & 0.288 & 0.036 & 0.053 \\
\hline
\end{tabular}
\end{adjustbox}
\end{table}

\end{document}